\documentclass[11pt,a4paper]{article}
\usepackage{lmodern}
\usepackage{xeCJK}
\setCJKmonofont{FandolKai-Regular.otf}
\usepackage{amsmath,amssymb,amsthm,graphicx,tikz,array}
\usepackage[textwidth=16.4cm,top=23mm,bottom=25mm,footskip=12mm]{geometry}
\usetikzlibrary{arrows.meta,calc}
\definecolor{ink}{RGB}{19,64,100}
\definecolor{sea}{RGB}{0,103,101}
\definecolor{copper}{RGB}{161,70,12}
\definecolor{slate}{RGB}{77,96,117}
\tikzset{box/.style={line width=.48pt,draw=ink!72,fill=ink!6},
  mark/.style={draw=#1,line width=1pt,fill=#1!8,text=#1,font=\small\bfseries},
  ghost/.style={draw=slate!70,densely dotted,line width=.65pt},
  lbl/.style={text=slate,font=\footnotesize},
  top/.style={text=ink,font=\small\bfseries},
  link/.style={-Stealth,line width=.85pt,draw=ink}}

\newcommand{\markedcell}[4]{%
  \begin{scope}[shift={#2},scale=#3]
    \path[#1,draw=none] (0,0) rectangle (1,1)
      node[midway,inner sep=0pt]{#4};
    \draw[#1,fill=none,line cap=butt,line join=miter]
      (.10,0)--(0,0)--(0,.10)     (.90,0)--(1,0)--(1,.10)
      (.10,1)--(0,1)--(0,.90)     (.90,1)--(1,1)--(1,.90)
      \foreach \a/\b in {.20/.33,.43/.57,.67/.80}{
        (\a,0)--(\b,0) (\a,1)--(\b,1) (0,\a)--(0,\b) (1,\a)--(1,\b)
      };
  \end{scope}}

\usepackage[unicode,colorlinks,linkcolor=blue!50!black,citecolor=blue!50!black,urlcolor=blue!50!black,bookmarksnumbered,linktoc=all]{hyperref}
\hypersetup{pdftitle={Transposing an Unknown Unitary Takes Theta(d log d) Queries},pdfauthor={Yu-Ao Chen}}
\theoremstyle{remark}

\theoremstyle{plain}
\newtheorem{theorem}{Theorem}
\newtheorem{definition}[theorem]{Definition}
\newtheorem{lemma}[theorem]{Lemma}
\newtheorem{corollary}[theorem]{Corollary}
\newcommand{\tr}{\operatorname{Tr}}
\newcommand{\cont}{\operatorname{cont}}
\newcommand{\SU}{\mathrm{SU}}
\newcommand{\cl}{\mathrm{cl}}
\newcommand{\norm}[1]{\lVert #1\rVert}
\newcommand{\ket}[1]{\lvert #1\rangle}
\newcommand{\T}{\mathsf T}
\newcommand{\arx}[1]{\href{https://arxiv.org/abs/#1}{arXiv:#1}}
\makeatletter
\newenvironment{localfigure}{\par\addvspace{\intextsep}\noindent
 \begin{minipage}{\linewidth}\def\@captype{figure}}{\end{minipage}\par\addvspace{\intextsep}}
\newenvironment{localtable}{\par\addvspace{\intextsep}\noindent
 \begin{minipage}{\linewidth}\def\@captype{table}}{\end{minipage}\par\addvspace{\intextsep}}
\makeatother
\hypersetup{bookmarksdepth=2}
\begin{document}
\begin{center}
  {\fontsize{15.5}{19}\selectfont\bfseries
   Transposing an Unknown Unitary Takes \(\boldsymbol{\Theta(d\log d)}\) Queries\par}
  \vspace{.85em}
  {\large Yu-Ao Chen\par}
  \vspace{3pt}
  {\small{School of Software, Beihang University}\\
   \href{mailto:chenyuao@buaa.edu.cn}{{\texttt{chenyuao@buaa.edu.cn}}}\par}
  \vspace{.75em}
  {\small 又值元旦，谨以此文，寄我对姥姥的思念。\par}
  {\itshape In loving memory of my maternal grandmother on this New Year's Day\par}
\end{center}

\begin{abstract}
How many forward queries to an unknown unitary \(U\in\SU(d)\) does
it take to apply \(U^\T\) to an arbitrary input? Previous bounds
ranged from linear to quadratic in \(d\). We construct an exact
circuit that uses \(\mathcal O(d\log d)\) queries and resets every
ancilla. In fixed causal order, even a fixed positive Haar-average
Choi fidelity requires \(\Omega(d\log d)\) queries, regardless of
whether the discarded environment depends on \(U\).

For each query budget, we show that maximizing the Choi fidelity
over circuits is equivalent to optimizing over flows on marked
Young diagrams. Every feasible flow yields a circuit, and every
unattainable fidelity target can be ruled out by a dual potential.
For a unitary circuit that transposes exactly and resets every ancilla, the query count must be
congruent to \(1\) modulo \(d\). We show that the minimum is
\(3d+1\) throughout \(3\le d\le18\) and reaches the next allowed
value, \(4d+1\), at \(d=19\).
\end{abstract}
\section{Introduction}\label{sec:intro}
One forward query to an unknown unitary \(U\in\SU(d)\) prepares the
Choi state of its transpose. In the computational basis, where we
take all transposes and entrywise complex conjugates, the normalized Bell state
\(\ket{\Phi}=d^{-1/2}\sum_{j=1}^d\ket{j,j}\) satisfies
\[
 (U\otimes I)\ket{\Phi}=(I\otimes U^\T)\ket{\Phi}.
\]
Can we use this state to apply \(U^\T\) to an arbitrary input?
Teleportation gives a first attempt. The Bell outcome corresponding
to \(\ket{\Phi}\) gives the desired output with probability \(1/d^2\).
For the other outcomes the error acts \emph{before} \(U^\T\), so the
correction we would have to apply afterwards generally depends on \(U\).
How many forward queries suffice to implement the gate with certainty,
even on inputs entangled with a reference?

Two closely related operations have very different costs. Entrywise
conjugation \(U\mapsto U^*\) takes \(d-1\) queries~\cite{msm,qds},
whereas inversion \(U\mapsto U^{-1}\) takes \(d^2+1\) for \(d\ge3\)
in fixed causal order~\cite{reset}. Where does transposition lie
between them? The identity \(U^\T=(U^*)^{-1}\) gives one approach
\cite{qds,oym}. Applied to \(U^*\), the Quantum Unitary Reversal
Algorithm (QURA) of Y.-A.~Chen et al.~\cite[Theorem~S13]{qura} uses \(\mathcal O(d)\)
queries to each of \(U^*\) and \(U\). Simulating each query to
\(U^*\) with \(d-1\) queries to \(U\) gives an \(\mathcal O(d^2)\) upper bound.

In the other direction, Odake et al.~\cite{oym} proved that exact
deterministic transposition requires at least four queries for \(d=2\), a tight bound~\cite{ysm},
and at least \(d+3\) for \(d\ge3\). In earlier work with Mo et al.~\cite{mzc}, we reported a
test-set average fidelity of \(0.994\) with seven queries for \(d=3\)
and conjectured that \(\mathcal O(d)\) queries suffice in every dimension.
Grinko et al.~\cite[Table~1]{gymo} subsequently used nonlinear
optimization to obtain lower bounds on the optimal fidelity, reporting \(0.998243\)
with six queries and \(1\) to numerical precision with seven.
We later constructed an explicit seven-query catalytic circuit
for exact qutrit transposition~\cite{qutrit}, leaving open whether six queries suffice.

Here we disprove the linear-query conjecture in fixed causal order. Even a fixed
positive Haar-average Choi fidelity requires \(\Omega(d\log d)\) queries.
At the same order of cost we can implement the gate exactly
with a unitary circuit that returns every ancilla to its initial
state. For a qutrit, we prove that seven queries are optimal in
general and ten are optimal under this additional requirement.

\subsection{Query model and main result}
Let \(V=\mathbb C^d\), \(d\ge2\). A global phase
of \(U\) affects neither the oracle channel nor the target channel,
so we take \(\det U=1\). Each query applies the same \(U\) to one
port \(Q\simeq V\). Neither \(U^\dagger\) nor \(U^*\) is supplied as an oracle. The initial
ancilla state and all other operations are \emph{known}, meaning
independent of \(U\).

Queries have a fixed causal order, but earlier measurement outcomes
may determine the next operation or when to stop. We consider finite
circuits with finite-dimensional registers and finitely many
outcomes per measurement. Averaging over the outcomes gives the
channel on the data. The query budget \(N\) is a nonnegative integer that
bounds the number of queries on every
branch, including those used to prepare a resource or reset a register.

To test an approximate implementation, we leave the reference
\(B\simeq V\) of a Bell pair untouched and run the circuit on the
other half. The joint state of \(B\) and the data output \(O\) is the
normalized Choi state of the implemented channel. Its overlap with
the target projector onto \((I\otimes U^\T)\ket{\Phi}\) is the
\emph{Choi fidelity} between the two channels~\cite[Eq.~(15)]{qe}. We write
\(F_{d,N}\) for the supremum, over circuits of budget \(N\), of the
minimum of this probability over \(U\).

\begingroup
\setlength{\abovedisplayskip}{6pt}
\setlength{\belowdisplayskip}{6pt}
\setlength{\abovedisplayshortskip}{3pt}
\setlength{\belowdisplayshortskip}{4pt}
For a target Choi fidelity \(0<f\le1\), define
\[
 {T_d(f)}\mathrel{=}\min\{N:F_{d,N}\ge f\}{,}
\]
with \(T_d(1)\) abbreviated as \(T_d\). Since the optimum is attained
(Theorem~\ref{thm:flow}) and Choi fidelity one implies equality of
channels, \(T_d\) is the least budget for implementing
\(\rho\mapsto U^\T\rho U^*\) exactly and deterministically for every
\(U\). The discarded environment may depend on \(U\).

For a \emph{clean} implementation we require a unitary circuit with a fixed number of queries that, for
every \(U\in\SU(d)\) and every input \(\ket{\varphi}\), acts as
\[
 \ket{\varphi}\ket{0}\longmapsto U^\T\ket{\varphi}\ket{0}.
\]
We write \(T_d^{\cl}\) for the least number of queries in such a
circuit, so \(T_d\le T_d^{\cl}\). The vector identity fixes the phase
as well as the final ancilla state. Allowing an overall phase that
depends on \(U\) would give the same clean cost on \(\SU(d)\)
(Section~\ref{sec:decode}).

The seven-query qutrit transposition circuit~\cite{qutrit}
is exact but not clean. Like the four-query qubit inversion
circuit~\cite{ysm}, it returns a reusable \emph{catalyst}
that depends on \(U\).

\begin{theorem}[Query complexity]\label{thm:main}
Let \(C=3+2\sqrt2\). For \(d\ge2\) and \(0<f\le1\),
\begin{equation}\label{eq:threshold}
 {\frac d{18}\ln(df^3)\le T_d(f)}
 \mathrel{\le} T_d\le T_d^{\cl}\le (2\lceil\log_C d\rceil+1)d+1{.}
\end{equation}
For fixed \(f\), all three costs are \(\Theta(d\log d)\) as \(d\to\infty\).
\end{theorem}
\endgroup

Since the optimal average and worst-case fidelities
coincide for every budget (Theorem~\ref{thm:flow}), attaining even \(1\%\)
Haar-average Choi fidelity costs the same order of queries as clean exact transposition.

We define the diamond distance as half the diamond norm of the difference between
the two channels. The optimal worst-case diamond distance
is exactly \(1-F_{d,N}\)
(Section~\ref{sec:decode}).

\subsection{From circuits to flows and back}\label{sec:flow-overview}
For the analysis, we apply \(U^\dagger\) to the reference \(B\).
This turns the target Choi vector into \(\ket{\Phi}\) and the
input into \((I\otimes U^*)\ket{\Phi}\). Each query contributes
another factor of \(U\). A Young diagram labels an irreducible
representation in this product, and a marked box records how it
couples to \(B\). Each marked diagram is a node. Its weight is the
squared norm of the corresponding component, averaged over \(U\).

Each query adds one box and may move the mark. The input diagram
with the marked box removed (the \emph{left diagram}) and the full output diagram
differ by two boxes, one for \(B\) and one for the query port \(Q\).
The paths between these diagrams form a \emph{block}. If both orders
of addition are possible, the two paths can interfere at a \emph{crossing},
as in multi-copy qubit inversion~\cite[Appendix~A.3]{chen}.
A \emph{flow} records how each node's weight splits among outgoing
blocks and how the path amplitudes interfere within each block.
The terminal weights bound the circuit's Haar-average Choi fidelity
from above.

Can a circuit realize every such flow? In the two-row walk for
multi-copy qubit inversion~\cite[Appendix~D.2]{chen}, each occupied
node feeds a single block, so a phase shift suffices to prepare
the next input. Here several paths may enter and leave a node.
Yet only the total weights need to match.

Indeed, after factoring out the action of \(U\) in each representation
sector, the node weights in our construction determine the marginal
on the representation register and \(B\). The output of one query
and the desired input to the next thus purify the same marginal.
A known unitary on the auxiliary registers connects them for every
\(U\). Choosing the final purification appropriately gives a single
circuit that attains the bound for every \(U\).

As in dynamic programming, we can join two flows at any layer where
their weights agree at every node.

\subsection{Where the logarithm comes from}
The mark starts at the bottom of a single full column. A clean
circuit must bring it to the top row, just beyond a rectangle of
full columns (Corollary~\ref{cor:clean}(b) and Fig.~\ref{fig:corners}(a)).
We call the \(r\)th row from the bottom \emph{line} \(r\).

We use the first two unfinished columns of the left diagram,
counting empty columns as unfinished. A \emph{sweep} groups blocks
by the number of full columns in their input left diagram. Each
line exits one sweep and enters the next when it completes a column.
Different lines can do so at different queries (Fig.~\ref{fig:corners}(b)).

We first spread the weight from line 1. Reversing the flow would
collect it back on line 1. To collect it on line \(d\), we also
exchange each line \(r\) with line \(d+1-r\). This reflection uses
only forward queries. The two halves fit together if each line and
its mirror image have equal exit weights, as they do for a uniform
distribution (Fig.~\ref{fig:corners}(c)).

\begin{localfigure}
\centering
\begin{tikzpicture}[font=\small,text=ink,
    panel/.style={top,anchor=west,inner sep=0pt},
    split/.style={link,rounded corners=3pt,draw=#1},
    value/.style={font=\footnotesize\bfseries,inner sep=0pt,above=2pt}]
  \node[panel] at (0,3.32) {(a)};
  \node[top] at (1.74,3.32) {Initial node};
  \node[top] at (5.58,3.32) {Clean endpoint};
  \begin{scope}[shift={(1.49,.79)},x=.50cm,y=.50cm]
    \foreach \y in {1,2} \draw[box] (0,\y) rectangle ++(1,1);
    \markedcell{mark=sea}{(0,0)}{1}{}
    \fill[sea] (.5,.5) circle (2pt);
    \node[anchor=east,text=sea] at (-.08,.5) {\((3,1)\)};
  \end{scope}
  \draw[link] (2.21,1.54)--node[above=2pt]{10 queries}
    node[below=2pt,lbl]{\(d=3\)}(4.12,1.54);
  \begin{scope}[shift={(4.33,.79)},x=.50cm,y=.50cm]
    \foreach \x in {0,1,2,3} \foreach \y in {0,1,2}
      \draw[box] (\x,\y) rectangle ++(1,1);
    \markedcell{mark=copper}{(4,2)}{1}{}
    \fill[copper] (4.5,2.5) circle (2pt);
    \node[anchor=west,text=copper] at (5.08,2.5) {\((1,5)\)};
  \end{scope}
  \node at (1.74,.28) {\(\lambda=(1,1,0)\)};
  \node at (5.58,.28) {\(\lambda=(4,4,4)\)};
  \draw[ink!24] (8.12,-.02)--(8.12,3.51);
  \node[panel] at (8.46,3.32) {(b)};
  \node[top] at (9.93,3.32) {Query 1};
  \node[top] at (12.98,3.32) {Query 2};
  \begin{scope}[shift={(9.72,.84)},x=.42cm,y=.42cm]
    \foreach \y in {1,2} \draw[box] (0,\y) rectangle ++(1,1);
    \markedcell{mark=sea}{(0,0)}{1}{}
    \fill[sea] (.5,.5) circle (1.8pt);
  \end{scope}
  \draw[ink,line width=.85pt] (10.30,1.47)--(10.76,1.47);
  \foreach \h/\tone/\wt/\s/\shape in
    {2.24/sea/{8/9}/0/{2,1,0},.70/copper/{1/9}/1/{1,1,1}}{
    \draw[split=\tone] (10.76,1.47) |- (12.40,\h);
    \node[text=\tone,above=1pt] at (11.58,\h) {\(\wt\)};
    \begin{scope}[shift={(12.56,\h)},x=.42cm,y=.42cm]
      \foreach \y in {-.5,.5} \draw[box] (0,\y) rectangle ++(1,1);
      \ifnum\s=0
        \draw[box] (1,.5) rectangle ++(1,1);
        \markedcell{mark=sea}{(0,-1.5)}{1}{}
        \fill[sea] (.5,-1) circle (1.8pt);
      \else
        \draw[box] (0,-1.5) rectangle ++(1,1);
        \markedcell{mark=copper}{(1,.5)}{1}{}
        \fill[copper] (1.5,1) circle (1.8pt);
      \fi
    \end{scope}
    \node[text=\tone,font=\small\bfseries] at (14.88,\h+.22) {Sweep \s};
    \node at (14.88,\h-.22) {\(\lambda=(\shape)\)};
  }
  \draw[ink!24] (0,-.28)--(16.20,-.28);
  \node[panel] at (0,-.65) {(c)};
  \node[top] at (8.1,-.65) {Equal weights};
  \draw[link,draw=ink!65] (2.60,-.65)--node[fill=white]{Spreading} (6.65,-.65);
  \draw[link,draw=ink!65] (9.55,-.65)--node[fill=white]{Collection} (13.60,-.65);
  \begin{scope}[shift={(0,-2.62)}]
    \foreach \k/\lab in {0/Initial,1/{After sweep 0},2/{After sweep 1},
                         3/{After sweep 2},4/{After sweep 3}}{
      \draw[ink!55] (1.7+3.2*\k-1.02,0)--++(2.04,0);
      \node at (1.7+3.2*\k,-.30) {\lab};
    }
    \foreach \k/\r/\w/\tone in {
      0/-1/18/sea,0/0/0/slate,0/1/0/slate,
      1/-1/12/sea,1/0/4/ink,1/1/2/copper,
      2/-1/6/ink,2/0/6/ink,2/1/6/ink,
      3/-1/2/copper,3/0/4/ink,3/1/12/sea,
      4/-1/0/slate,4/0/0/slate,4/1/18/sea}{
      \ifnum\w>0
        \fill[\tone] (1.7+3.2*\k+.59*\r-.21,0) rectangle ++(.42,.078*\w);
      \fi
      \node[value,text=\tone] at (1.7+3.2*\k+.59*\r,.078*\w) {\w};
    }
  \end{scope}
\end{tikzpicture}
\caption{The ten-query clean circuit for a qutrit.
(a) Solid boxes form \(\lambda\), whose row lengths are listed from the top.
The dashed box marks the reference and is labeled by (row, column).
(b) Query 2 serves sweeps 0 and 1, with zero and one full column, respectively.
(c) Each group shows the weights on the bottom, middle and top lines in units
of \(1/18\). The lines can exit a sweep at different queries.
Reflection reverses both the groups and the lines within each group.
}
\label{fig:corners}
\end{localfigure}

In a full sweep each pair of lines meets once. Pairs with the same
sum of line numbers share a query, so a sweep costs \(\mathcal O(d)\)
queries. After sweep 0, the ratio of the mean weights below and
above any cut between consecutive lines is \(d+1\). Each spreading
update reduces its excess over one by a factor greater than \(C\).
After \(\mathcal O(\log d)\) updates, one final sweep makes the weights
uniform. Reflection doubles the number of sweeps.

Could we save queries by discarding the environment or accepting
lower fidelity? For a mark \(X\) in row \(j\), column \(k\), we track its \emph{height},
given by \(h(X)=\sqrt[3]{d+k-j}\). The quantity under the cube root
is one plus the number of steps up and to the right from the
starting corner. A Haar-average Choi fidelity of \(f\) requires
a final mean height of at least \(f\sqrt[3]d\), wherever the
weight ends up.

Building on the potential method for multi-copy qubit
inversion~\cite[Eqs.~(14)--(16) and Appendix~B]{chen}, we bound
how fast this mean can grow. Both outputs of a crossing have the
same total diagram. Each input reaches it by extending one column.
We weight successive height increments by factors that decrease
as the columns grow, so the loss from adding a box offsets the gain
from moving weight to a higher mark. The resulting mean potential
starts at one and never increases. After \(N\) queries the potential
is at least \(e^{-6N/d}\) times the height, giving
\(f\sqrt[3]d\le e^{6N/d}\).

\subsection{Related work}
\paragraph{Inversion.}
For qubits, \(U^\T=\sigma_y U^{-1}\sigma_y\), with \(\sigma_y\) the
Pauli \(Y\) matrix, makes transposition and inversion equivalent
without additional queries.
For \(d\ge3\), R.~Chen et al.~\cite[Supplemental Material, Theorems~1.1, 2.4 and B.3]{reset}
proved that exact inversion takes \(d^2+1\) queries, or \(d^2+d-1\)
if the memory must be reset. Their concurrent work also
characterized the reachable weights on marked Young diagrams
and determined the optimal fidelity at each positive query count.
Their fidelity formula and Theorem~\ref{thm:flow} both group marks
by a common diagram. A query block can mix up to \(d\) paths for
inversion and at most two for transposition.
We read their paper after establishing the flow characterization
and the matching asymptotic bounds for transposition, and found
it helpful in organizing our proofs.

Applying a transposition circuit to \(U^*\) inverts \(U\).
Since each call to \(U^*\) costs \(d-1\) queries to \(U\), the
inversion lower bound gives \((d-1)T_d\ge d^2+1\) for \(d\ge3\).

\paragraph{Approximate transposition.}
The same reduction preserves Haar-average Choi fidelity because
complex conjugation preserves Haar measure. In the
\href{https://cccorn.github.io/publications/Approximation_does_not_help_in_quantum_unitary_time-reversal.pdf\#page=18}{full version}
of their work, K.~Chen et al.~\cite{cyz} bound this fidelity for
\(N\)-query inversion by \((N+1)/d^2\). An \(N\)-query transposition
circuit therefore has average fidelity at most
\(((d-1)N+1)/d^2\), giving a linear lower bound at fixed positive fidelity.

Quintino and Ebler~\cite[Theorem~1]{qe} proved that optimal
average and worst-case fidelities coincide for transformations
including transposition. Yoshida et al.~\cite{ysm} used representation
and multiplicity spaces to reduce the inversion semidefinite program.
For sequential transposition, Grinko et al.~\cite[Appendix~B.1, Eqs.~(131)--(132)]{gymo}
index the rows and columns of each block by pairs of paths. Here a real Gram matrix
of order at most two captures the interference in each block.
Matching node weights between successive queries then suffices
to construct a circuit attaining the flow's score for every \(U\).

\paragraph{Other query models.}
Parallel transposition and inversion have the same optimal
Haar-average Choi fidelity~\cite[proof of Theorem~5]{qe}.
By the inversion bound~\cite{cyz}, attaining fidelity \(f\) with
\(N\) parallel queries requires \(f\le(N+1)/d^2\), hence
\(N\ge fd^2-1\). For fixed \(f>0\), parallel circuits thus require
\(\Omega(d^2)\) queries, whereas interleaving queries with known
operations takes only \(\Theta(d\log d)\).

With heralded failure, the optimal uniform success probability for
exact parallel transposition is \(N/(N+d^2-1)\)~\cite[Theorem~2]{qds}.
Even adaptive protocols need \(\Omega(d\log d)\) queries to transpose
exactly with success probability at least a fixed \(f>0\) for every \(U\).
Returning any output on failure and ignoring the flag gives Choi
fidelity at least \(f\), so Theorem~\ref{thm:main} applies.

\clearpage
\begingroup
\pdfbookmark[1]{Contents}{contents}
\tableofcontents
\endgroup
\medskip
\noindent For the query bounds, read the flow rules in Section~\ref{sec:walk}
and the statements of Theorem~\ref{thm:flow}, Corollary~\ref{cor:clean}
and Lemma~\ref{lem:synthesis}. You can then go directly to the construction
in Section~\ref{sec:upper} and the lower bound in Section~\ref{sec:lower}.
Section~\ref{sec:circuits} proves that the rules characterize physical circuits.
\clearpage
\section{Flows on marked Young diagrams}\label{sec:walk}

A marked Young diagram records a representation of \(U\) and how
it couples to the reference \(B\). We describe how one query
redistributes weight among these diagrams. Theorem~\ref{thm:flow}
then gives the best attainable
fidelity in terms of the final weights.

\subsection{Nodes and layers}

We specify a Young diagram \(\lambda=(\lambda_1,\ldots,\lambda_d)\)
by its weakly decreasing row lengths, padding with zeros.
We write \((k^j)\) for a rectangle of \(j\) rows of length \(k\)
and \((\lambda^\T)_k\) for the length of column \(k\) in \(\lambda\).
We number the \(|\lambda|=\sum_j\lambda_j\) boxes by row and column,
both starting at one. A box \(X=(j,k)\) has \emph{content}
\(\cont(X)=k-j\). A box \(X\) is \emph{addable} to \(\lambda\)
if adding it gives a Young diagram with at most \(d\) rows. We write
\(\lambda\to\lambda+X\) for this step.

The diagram \(\lambda\) labels an irreducible representation of
\(\mathrm U(d)\) in \(V^{\otimes|\lambda|}\). We write \(V_\lambda\)
for its space, \(D_\lambda(U)\) for its action and \(d_\lambda\)
for its dimension. A single row gives the symmetric subspace and
a single column the antisymmetric subspace. We compute dimensions
by Weyl's formula~\cite[Eq.~(20)]{gbo},
\[
 d_\lambda=\prod_{1\le j<j'\le d}
 \frac{\lambda_{j}-\lambda_{j'}+j'-j}{j'-j}.
\]
Tensoring with one more copy of \(V\) gives the one-box branching
rule~\cite[Eqs.~(79)--(80), for ordinary tensor powers]{gbo},
\begin{equation}\label{eq:branch}
 V_\lambda\otimes V\simeq\bigoplus_{X:\,\lambda\to\lambda+X}V_{\lambda+X},
 \qquad p_\lambda(X)=\frac{d_{\lambda+X}}{d\,d_\lambda}.
\end{equation}
Each summand occurs once and occupies a fraction \(p_\lambda(X)\)
of the total dimension. We call \(p_\lambda(X)\) the
\emph{branching probability}, since a maximally mixed state on
\(V_\lambda\otimes V\) lies in this summand with that probability.
Coupling \(V\) to \(V_\lambda\) means decomposing their tensor
product in this way.

Take the extra factor in \eqref{eq:branch} to be the reference
\(B\). We call \((\lambda,X)\) a \emph{node}. Its \emph{left
diagram} \(\lambda\) labels the left factor of \(V_\lambda\otimes B\),
and its \emph{mark} \(X\) selects the summand with \emph{total diagram}
\(\lambda+X\). Let \(\Pi_\lambda(X)\) project \(V_\lambda\otimes B\)
orthogonally onto this summand.

By the cofactor formula, on \(\SU(d)\) the action \(U^*\) in the corrected
input \((I\otimes U^*)\ket{\Phi}\) is equivalent to the action on
\(\bigwedge^{d-1}V\), with left diagram \((1^{d-1})\).
Since \(U\otimes U^*\) fixes \(\ket{\Phi}\), coupling to \(B\)
selects the invariant line, the full column \((1^d)\).

Each query adds one box to the left diagram, so on \emph{layer}
\(c\), after \(c\) queries, \(|\lambda|=d-1+c\). We keep full
columns to retain this count. Distinct left diagrams on the same
layer remain inequivalent on \(\SU(d)\). Every unitary is a phase times
a special unitary, and \(zI\) acts on each such diagram by the same scalar
\(z^{d-1+c}\). Hence any intertwiner on \(\SU(d)\) would also
intertwine the two actions on \(\mathrm U(d)\).

Once we fix the purified circuit and any padding queries (Section~\ref{sec:extract}),
each node has a weight \(w_\lambda(X)\ge0\).
It is the squared \(L^2\) norm of the corresponding component of
the corrected state, viewed as a function of \(U\) with normalized
Haar measure (Section~\ref{sec:circuits}). We call a node \emph{occupied}
if its weight is positive. Initially the mark completes the column, so
\begin{equation}\label{eq:start}
 w_{(1^{d-1})}((d,1))=1.
\end{equation}

\subsection{Local interference and conservation}\label{sec:blocks}

The query port \(Q\) brings in another copy of \(V\). To identify
the input mark, we first couple \(V_\lambda\) to \(B\), then to
\(Q\). The query introduces the action \(D_\lambda(U)\otimes U_Q\).
To identify the new left diagram, we therefore couple \(V_\lambda\)
to \(Q\) first. Coupling the result to \(B\) gives the output mark.

A node is one edge of the Young graph, from a left diagram
to its total diagram. For a query, fix the input left diagram
\(\lambda\) and the output total diagram \(\nu\). They differ by
two boxes. In either coupling order, applying \eqref{eq:branch} twice gives paths
\(\lambda\to\lambda+X\to\nu=\lambda+X+Y\). All two-step
paths from \(\lambda\) to \(\nu\) form a \emph{block}. If \(X,Y\) lie in the
same row or column, they admit only one order and give a
\emph{single path}. Otherwise both orders are possible and
the block is a \emph{crossing}.

\par\smallskip\noindent\begin{minipage}{\linewidth}
The arrows below show the two orders of adding \(X=(3,1)\)
and \(Y=(1,2)\) for \(d=3\). Each edge on the left represents
an input node and each edge on the right an output node.
\begin{center}
\begin{tikzpicture}[font=\small,>=Stealth,
  original/.style={draw=ink!80,fill=ink!5,line width=.55pt},
  added/.style={draw=#1,fill=#1!8,text=#1,line width=.7pt},
  addbox/.style={->,draw=ink!70,line width=.72pt}]
  \foreach \x/\y in {0/0,5.35/1.29,5.10/-1.09,10.45/.25}{
    \draw[original] (\x,\y) rectangle ++(.5,.5);
    \draw[original] (\x,\y) rectangle ++(.5,-.5);
  }
  \foreach \x/\y in {5.35/.79,10.45/-.25}
    \draw[added=sea] (\x,\y) rectangle ++(.5,-.5) node[midway]{\(X\)};
  \foreach \x/\y in {5.60/-1.09,10.95/.25}
    \draw[added=copper] (\x,\y) rectangle ++(.5,.5) node[midway]{\(Y\)};
  \node[ink] at (.25,-.87) {\(\lambda=(1,1,0)\)};
  \node[ink] at (5.60,-.05) {\(\lambda+X=(1,1,1)\)};
  \node[ink] at (5.60,-1.96) {\(\lambda+Y=(2,1,0)\)};
  \node[ink] at (10.95,-1.12) {\(\nu=(2,1,1)\)};
  \draw[addbox] (.77,.13) -- node[above,sea]{\(+X\)} (5.07,1.03);
  \draw[addbox] (.77,-.13) -- node[below,copper]{\(+Y\)} (4.83,-1.02);
  \draw[addbox] (6.13,1.03) -- node[above,copper]{\(+Y\)} (10.18,.13);
  \draw[addbox] (6.37,-1.02) -- node[below,sea]{\(+X\)} (10.18,-.13);
\end{tikzpicture}
\end{center}
\end{minipage}\par\smallskip

The space of a crossing has the form
\(V_\nu\otimes\mathbb C^2\), with the group acting only on \(V_\nu\).
The two coupling orders give two bases of the multiplicity space
\(\mathbb C^2\). Changing between these bases is where the paths
interfere.

The coefficient of a path's basis vector in the multiplicity
space is its \emph{amplitude}, whose squared norm gives the path weight.
The amplitude can itself be a vector carrying
the indices of \(V_\nu\) and the other registers.

The same intermediate diagram plays two roles. On the upper path through
\(\lambda+X\), coupling \(B\) first makes \(\lambda+X\)
the input total diagram, with mark \(X\) at node \((\lambda,X)\). Coupling \(Q\) first makes \(\lambda+X\)
the new left diagram, so \(B\) now marks \(Y\) at node
\((\lambda+X,Y)\). Writing the mark first, we denote these amplitudes
by \(\alpha_\lambda^{\rm in}(X,Y)\) and
\(\alpha_\lambda^{\rm out}(Y,X)\), respectively.

On a single path the basis change is a phase, so
\(\norm{\alpha_\lambda^{\rm in}(X,Y)}
=\norm{\alpha_\lambda^{\rm out}(Y,X)}\).
At a crossing, interchanging \(X\) and \(Y\) gives the other
input and output. In particular, the output
\(\alpha_\lambda^{\rm out}(X,Y)\) reaches \((\lambda+Y,X)\).
Choose \(X\) to be the lower box. It lies
strictly to the left of \(Y\), so \(\delta=\cont(Y)-\cont(X)\ge2\).
Ordering both inputs and outputs by increasing content of the mark
gives, in a suitable phase convention,
\newcommand{\crossingmatrix}{\frac1\delta
 \begin{pmatrix}\sqrt{\delta^2-1}&-1\\1&\sqrt{\delta^2-1}\end{pmatrix}}
\begin{equation}\label{eq:rotation}
 \begin{pmatrix}\alpha_\lambda^{\rm out}(X,Y)\\
                 \alpha_\lambda^{\rm out}(Y,X)\end{pmatrix}
 = S_\delta
 \begin{pmatrix}\alpha_\lambda^{\rm in}(X,Y)\\
                 \alpha_\lambda^{\rm in}(Y,X)\end{pmatrix},
 \qquad
 S_\delta=\crossingmatrix.
\end{equation}
To derive \eqref{eq:rotation}, order both bases by the intermediate
diagrams \(\lambda+X,\lambda+Y\). Choose the output basis vectors
by exchanging \(B\) and \(Q\) in the input basis vectors. The
change of coordinates is then the matrix of this swap in the input
basis, since the swap is self-adjoint. Fix a path from the empty
diagram to \(\lambda\), numbering the boxes in order of addition to
form a standard Young tableau. Its two extensions have content
differences \(\delta\) and \(-\delta\) for the last two boxes.
Young's orthogonal form~\cite[Eq.~(28)]{gbo} thus gives the matrix
\(\delta^{-1}\bigl(\begin{smallmatrix}1&\sqrt{\delta^2-1}\\
\sqrt{\delta^2-1}&-1\end{smallmatrix}\bigr)\).
The input marks are \(X,Y\), but the output marks are \(Y,X\).
Exchanging the rows therefore gives \eqref{eq:rotation}.

The same row exchange gives \(S_3\) and \(S_2\) in the qutrit
circuit of~\cite[Eqs.~(S66) and (S84)]{qutrit}, respectively.
For \(d=2\), the paths through \(\lambda+X\) and \(\lambda+Y\)
are the low and high spin channels of single-copy qubit
inversion~\cite[Appendix~A.3]{chen}, with
\(\delta=\lambda_1-\lambda_2+1\). Exchanging the output rows and
changing the sign of the second column in~\cite[Eq.~(A.18)]{chen}
gives \eqref{eq:rotation}. In the scattering picture of a quantum
walk~\cite{fh}, \(S_\delta\) is the scattering matrix of the two paths.

The same matrix works for every copy of \(V_\lambda\).
Indeed, a unitary intertwiner between two copies of \(V_\lambda\),
tensored with the identity on \(B\otimes Q\), preserves both
coupling decompositions. By Schur's lemma
the isometric intertwiner identifying each path copy with \(V_\nu\)
is unique up to phase. We can absorb these row and column phases
into the amplitudes.

\paragraph{The first query.}
The mark \(X=(d,1)\) in \eqref{eq:start} completes a full column,
to which only \(Y=(1,2)\) can be added. All the weight thus enters
one crossing with \(\delta=1-(1-d)=d\). By the first column of
\(S_d\), weight \(1-1/d^2\) keeps the mark \(X\) and weight \(1/d^2\)
moves to \(Y\) (Fig.~\ref{fig:first}). Only one input is occupied,
so there is no interference yet.

\begin{localfigure}
\centering
\begin{tikzpicture}[>=Stealth,font=\small,
   cell/.style={draw=ink!80,fill=ink!5,line width=.55pt}]
  \foreach \x/\titletext in {.65/Left diagram,4.32/{Input\enspace \(B\) then \(Q\)},7.75/Query 1,11.05/{Output\enspace \(Q\) then \(B\)},14.22/Left diagram}
    \node[font=\small\bfseries,ink] at (\x,2.32) {\titletext};
  \draw[ink!20] (-.55,2.01)--(15.45,2.01);
  \foreach \x/\y in {.38/0,3.53/1.25,3.26/-.98,11.20/1.25,11.20/-.71}{
    \draw[cell] (\x,\y) rectangle ++(.54,.54);
    \draw[cell] (\x,\y) rectangle ++(.54,-.54);
  }
  \node[ink] at (.65,-.91) {\(\lambda=(1,1,0)\)};
  \draw[ink!65,->,semithick,rounded corners=3pt] (1.17,0)--(1.78,0)--(1.78,.7) |- (2.96,.98);
  \draw[black!65,->,semithick,rounded corners=3pt] (1.78,0) |- (2.96,-.98);
  \foreach \x/\y/\shadecol/\letter in {3.53/.17/sea/X,3.80/-.98/copper/Y,11.20/.17/sea/X,11.74/-.71/copper/Y}
    {\markedcell{mark=\shadecol,line width=.9pt,font=\small}{(\x,\y)}{.54}{\(\letter\)}}
  \draw[cell] (11.74,1.25) rectangle ++(.54,.54) node[midway,ink]{\(Y\)};
  \draw[cell] (11.20,-1.79) rectangle ++(.54,.54) node[midway,ink]{\(X\)};
  \draw[ink!60,fill=ink!4,rounded corners=5pt,semithick] (6.18,-1.24) rectangle (9.32,1.24);
  \node[ink] at (7.75,.69) {\large \(S_3\)};
  \node[ink] at (7.75,-.28) {\(\displaystyle\frac13
       \begin{pmatrix}\sqrt8&-1\\[1pt]1&\sqrt8\end{pmatrix}\)};
  \foreach \x/\xx/\y/\shadecol/\wt in {4.55/6.18/.98/sea/1,4.55/6.18/-.98/black!78/0,9.32/10.98/.98/sea/{8/9},9.32/10.98/-.98/copper/{1/9}}
    \draw[\shadecol,->,line width=.85pt] (\x,\y)--node[above]{\(\wt\)} (\xx,\y);
  \node[ink] at (14.22,.98) {\(\lambda+Y=(2,1,0)\)};
  \node[ink] at (14.22,-.98) {\(\lambda+X=(1,1,1)\)};
\end{tikzpicture}
\caption{The first query for \(d=3\). Solid boxes form the left
diagram, and the dashed box is the mark, \(X=(3,1)\) or \(Y=(1,2)\).
On input \(B\) marks the first box added. On output \(Q\)
adds a box to the left diagram and \(B\) marks the other,
giving the same total diagram \((2,1,1)\). The matrix \(S_3\) acts
on amplitudes, while the arrows show weights. Since only \(X\) is
occupied on input, the output weights \(8/9\) and \(1/9\) are the
squared entries of the first column.
}
\label{fig:first}
\end{localfigure}

\paragraph{Feasible weights at a crossing.}
To prescribe weights directly, we express the four path weights
as linear functions of one real Gram matrix. Solving the first row of
\eqref{eq:rotation} for the input marked \(X\) and substituting
into the second gives
\[
 \begin{pmatrix}
 \alpha_\lambda^{\rm in}(X,Y)\\ \alpha_\lambda^{\rm out}(Y,X)
 \end{pmatrix}
 =\frac{1}{\sqrt{\delta^2-1}}
 \begin{pmatrix}\delta&1\\1&\delta\end{pmatrix}
 \begin{pmatrix}
 \alpha_\lambda^{\rm out}(X,Y)\\ \alpha_\lambda^{\rm in}(Y,X)
 \end{pmatrix}.
\]
The two amplitudes on the right have real Gram matrix
\begin{subequations}\label{eq:gram-pair}
\begin{equation}\label{eq:gram-matrix}
 G=
 \begin{pmatrix}
 \norm{\alpha_\lambda^{\rm out}(X,Y)}^2 &
 \operatorname{Re}\langle\alpha_\lambda^{\rm out}(X,Y),\alpha_\lambda^{\rm in}(Y,X)\rangle\\
 \operatorname{Re}\langle\alpha_\lambda^{\rm in}(Y,X),\alpha_\lambda^{\rm out}(X,Y)\rangle &
 \norm{\alpha_\lambda^{\rm in}(Y,X)}^2
 \end{pmatrix}{}\succeq0,
\end{equation}
where \(\operatorname{Re}\) denotes the real part.
Taking squared norms gives the following weights, where
\(\Delta w\) is the signed net transfer from \(X\) to \(Y\).
\begin{equation}\label{eq:gram}
 \begin{array}{c|cc}
 \text{Mark}&\text{Input weight}&\text{Output weight}\\ \hline
 X&G_{11}+\Delta w&G_{11}\\
 Y&G_{22}&G_{22}+\Delta w
 \end{array}
 \qquad
 \Delta w=\frac{1}{\delta^2-1}\tr\!\left[G\begin{pmatrix}1&\delta\\\delta&1\end{pmatrix}\right].
\end{equation}
\end{subequations}
Conversely, every real \(2\times2\) matrix \(G\succeq0\) is the
Gram matrix of two vectors in the real plane. Taking these vectors
as complex amplitudes for the output marked \(X\) and the input
marked \(Y\) preserves their real inner products and hence all four
path weights.

Equivalently, the input and output weights must have the same
total, and the magnitudes of the two terms in the first row of
\eqref{eq:rotation} and of their sum must form the sides of a
possibly degenerate triangle, as in~\cite[Eq.~(D.6)]{chen}.

How much weight can a crossing transfer? With only one occupied
input, a fraction \(1/\delta^2\) changes marks. With two coherent
inputs the largest possible net fraction is \(1/\delta\). Indeed,
the change in the weight marked \(Y\) is the quadratic form of
\(S_\delta^\T\operatorname{diag}(0,1)S_\delta-\operatorname{diag}(0,1)\)
on the input amplitudes. The two eigenvalues of this matrix are \(\pm1/\delta\), so
{
\[
 |\Delta w|\le
 \frac{\norm{\alpha_\lambda^{\rm in}(X,Y)}^2+
       \norm{\alpha_\lambda^{\rm in}(Y,X)}^2}{\delta},
\]}
with equality for either eigenvector.

\paragraph{Joining the blocks.}
The two outputs in Fig.~\ref{fig:first} share the total diagram
\((2,1,1)\) but have different marks and left diagrams. Known gates
preserve their weights separately (Section~\ref{sec:extract}), so each
node must pass on its own weight to the next query.

\begin{definition}[Flow]\label{def:flow}
For an integer \(N\ge0\), a \emph{flow} of length \(N\) assigns
a weight \(w_\lambda(X)\ge0\) to each node on layers \(0,\ldots,N\)
and an input and an output amplitude to each path of every block
between consecutive layers. Within each block the amplitudes lie
in a common finite-dimensional complex Hilbert space. We impose
three conditions.
\begin{enumerate}
\item On layer \(0\), \(w_{(1^{d-1})}((d,1))=1\)
and all other nodes have weight zero.
\item At each crossing, let \(X\) be the lower box and put
\(\delta=\cont(Y)-\cont(X)\). The amplitudes satisfy
{
\[
 \begin{pmatrix}\alpha_\lambda^{\rm out}(X,Y)\\
                 \alpha_\lambda^{\rm out}(Y,X)\end{pmatrix}
 =\crossingmatrix
 \begin{pmatrix}\alpha_\lambda^{\rm in}(X,Y)\\
                 \alpha_\lambda^{\rm in}(Y,X)\end{pmatrix}.
\]}
On each single path, \(\norm{\alpha_\lambda^{\rm out}(Y,X)}
=\norm{\alpha_\lambda^{\rm in}(X,Y)}\).
\item Each node receives and passes on its own weight,
\begin{equation}\label{eq:balance}
 \sum_{Y:\,\lambda-Y\to\lambda}
 \norm{\alpha_{\lambda-Y}^{\rm out}(X,Y)}^2
 =w_\lambda(X)=
 \sum_{Y:\,\lambda+X\to\lambda+X+Y}
 \norm{\alpha_\lambda^{\rm in}(X,Y)}^2 .
\end{equation}
On the left \(Y\) runs over boxes removable from \(\lambda\),
and on the right over boxes addable to \(\lambda+X\).
Omit the left sum on layer \(0\) and the right sum on layer \(N\).
\end{enumerate}
We call the nodes and left diagrams on layer \(N\) \emph{terminal}.
\end{definition}

Each block preserves total weight, so summing \eqref{eq:balance}
shows that every layer has weight one. On a single path we
choose a scalar input of the prescribed modulus and obtain the
output by the one-dimensional change of basis. At a crossing the
Gram construction following \eqref{eq:gram-pair} reproduces all
four path weights. Since \eqref{eq:balance} couples blocks only
through their weights, we can make these choices independently.
Section~\ref{sec:circuits} shows how a circuit can set the phases
afresh by acting on its auxiliary registers.

For \(d=2\), \eqref{eq:balance} recovers the conservation law
for single-copy qubit inversion~\cite[Eq.~(A.20)]{chen}.

\subsection{Optimal fidelity and exact transposition}

Contracting the corrected output with \(\langle\Phi|_{BO}\) leaves
an environment vector whose squared norm is the Choi fidelity.
The component at \((\lambda,X)\) has \(L^2\) norm \(\sqrt{w_\lambda(X)}\),
and the contraction on this node has operator norm
\(\sqrt{p_\lambda(X)}\) by \eqref{eq:belltrace}. Contributions from
marks on the same left diagram can add coherently, whereas distinct
left diagrams remain orthogonal in the Haar inner product.
This explains the order of summation and squaring in the following
result, proved in Section~\ref{sec:decode}.

\begin{theorem}[Fixed-budget characterization]\label{thm:flow}
For \(d\ge2\) and every integer \(N\ge0\), the optimal worst-case
and optimal Haar-average Choi fidelities for transposition with at
most \(N\) queries coincide. Their common value is
\begin{equation}\label{eq:score}
 F_{d,N}=\max_w\sum_{|\lambda|=d-1+N}
 \left(\sum_{X:\,\lambda\to\lambda+X}
       \sqrt{w_\lambda(X)p_\lambda(X)}\right)^2,
\end{equation}
where \(w\) ranges over the node weights of flows of length \(N\).
For each such flow, a single circuit with \(N\) queries attains the
corresponding sum for every \(U\in\SU(d)\).
\end{theorem}

For a given flow, its \emph{score} is the sum in \eqref{eq:score}
before maximization.
Its inner sum fixes the smaller diagram \(\lambda\) and runs over
ways to add a box. In the inversion formula of
R.~Chen et al.~\cite[Supplemental Material, Theorem~B.3 and Eq.~(B.17)]{reset},
the inner sum fixes the larger diagram and runs over ways to
remove a box.

\begin{corollary}[Exact transposition]\label{cor:exact}\label{cor:clean}
(a) Exact transposition with at most \(N\) queries is possible
(\(T_d\le N\)) if and only if some flow of length \(N\)
satisfies, on each terminal left diagram \(\lambda\),
\begin{equation}\label{eq:end}
 w_\lambda(X)=p_\lambda(X)\sum_Y w_\lambda(Y)
 \quad\text{for every addable }X.
\end{equation}
(b) A clean circuit with exactly \(N\) queries exists if and only if
some flow of length \(N\) ends with all its weight on a left diagram
\((b^d)\) consisting of \(b\) full columns. In particular, every
such circuit satisfies \(N\equiv1\pmod d\).
\end{corollary}
\begin{proof}[Proof of (a)]
Unit fidelity fixes the Choi state and hence the channel on every
input. By Theorem~\ref{thm:flow}, \(T_d\le N\) is therefore equivalent
to the existence of a flow of length \(N\) with score one. Since
\(\sum_Xp_\lambda(X)=1\), Cauchy--Schwarz bounds the contribution
of \(\lambda\) to \eqref{eq:score} by \(\sum_X w_\lambda(X)\).
These bounds sum to one, so the score is one precisely when
equality holds for every \(\lambda\), or equivalently, when
\(\sqrt{w_\lambda(X)}\) is proportional to
\(\sqrt{p_\lambda(X)}\) as a function of \(X\). The squared proportionality constant is
\(\sum_Y w_\lambda(Y)\), giving \eqref{eq:end} even for diagrams
of weight zero.
\end{proof}

For an exact circuit, tracing out \(O\) from the corrected Bell pair
leaves \(B\) maximally mixed and independent of \(V_\lambda\) on each
occupied terminal left diagram. Simultaneous rotations of \(V_\lambda\)
and \(B\) preserve the mark probabilities. Averaging over these rotations
makes \(V_\lambda\) maximally mixed by irreducibility and leaves \(I_B/d\)
unchanged. The probability
of \(X\) is therefore the dimension fraction \(d_{\lambda+X}/(d\,d_\lambda)=p_\lambda(X)\).
For \(d=2\) this conditional distribution already appears in the
single-copy case of qubit inversion~\cite[proof of Lemma~A.3]{chen}.

A rectangle \((b^d)\) has only one addable box, so a flow ending
there satisfies \eqref{eq:end} automatically. For (b) we must also
track the final environment and phase. We give the proof in
Section~\ref{sec:decode}.

The congruence follows from \(bd=d-1+N\). Gavorov\'a et al.\
proved the same congruence for clean algorithms with postselection
and trace-norm error below one on the joint output, including the
ancillas \cite[Definition~9 and Corollary~2]{gst}.

\begingroup
\setlength{\abovedisplayskip}{5pt}
\setlength{\belowdisplayskip}{5pt}
\setlength{\abovedisplayshortskip}{3pt}
\setlength{\belowdisplayshortskip}{4pt}
\paragraph{One query.}
After one query, the left diagrams have dimensions \(d^2-1\) and
\(1\), and their common total diagram has dimension \(d\).
Substituting the weights from the first column of \(S_d\)
into \eqref{eq:score} gives
\[
 F_{d,1}=\left(1-\frac1{d^2}\right)\frac{1}{d^2-1}
          +\frac1{d^2}\cdot 1=\frac2{d^2},
\]
in agreement with~\cite[Eq.~(55)]{qe}.
In particular, \(F_{3,1}=2/9\) (Fig.~\ref{fig:first}).

\paragraph{Two queries.}
For \(d=3\), both output nodes in Fig.~\ref{fig:first} have total diagram
\((2,1,1)\). At either node, the second query can add \((2,2)\) or \((1,3)\).
In this order, we split the weights at \(X\) and \(Y\) as
{
\[
 \frac89(x,1-x),\qquad \frac19(y,1-y),
 \qquad 0\le x,y\le 1.
\]}
We can choose \(x\) and \(y\) independently at the two nodes.
Since their left diagrams differ, the two nodes feed disjoint sets of
blocks at the second query. Each new box forms a crossing with
\(X\), but neither new box is marked at the input. Only the \(X\)
input can therefore carry weight at each crossing, and the squared
entries of the first column of \(S_\delta\) fix the output fractions.
Each single path from \(Y\) carries its full share to one node.
\par\endgroup

\begingroup
\setlength{\abovedisplayskip}{5pt}
\setlength{\belowdisplayskip}{5pt}
\setlength{\intextsep}{8pt}
\begin{localfigure}
\centering
\newcommand{\routenode}[8]{
  \begin{scope}[shift={(#1,#2)},x=.40cm,y=-.40cm]
    \pgfmathsetmacro{\routeleft}{-(#3+(\ifnum#6=1 1\else 0\fi))/2}
    \begin{scope}[shift={(\routeleft,-1.5)}]
      \foreach \row/\nn in {1/#3,2/#4,3/#5}{
        \ifnum\nn>0
          \foreach \k in {1,...,\nn}
            \draw[box] (\k-1,\row-1) rectangle ++(1,1);
        \fi
        \ifnum\row=#6
          \markedcell{mark=#7,fill=#7!6,line width=.85pt,font=\footnotesize}%
            {(\nn+.045,\row-.955)}{.91}{\(#8\)}
        \fi
      }
    \end{scope}
  \end{scope}}
\begin{tikzpicture}[x=1cm,y=1cm,text=ink,font=\small,
    head/.style={font=\footnotesize\bfseries,inner sep=0pt},
    route/.style={draw=#1,line width=.95pt,line cap=round,
      -{Stealth[length=4.1pt,width=3.8pt]}},
    ratio/.style={font=\footnotesize,inner sep=0pt},
    split/.style={font=\footnotesize,inner sep=0pt}]
  \fill[sea!5,rounded corners=3pt] (8.23,-1.64) rectangle (16.24,1.64);
  \foreach \xx/\heading in {
    1.68/{After query 1},3.90/Allocation,5.77/{Query 2},7.58/Ratio,
    8.99/Output,11.03/{Left diagram \(\lambda\)},13.37/{Weight \(w\)},
    15.33/{\shortstack{Branching\\probability}}}
    \node[head] at (\xx,3.90) {\heading};
  \foreach \yy in {3.42,-3.42}
    \draw[ink!30,line width=.5pt] (.03,\yy) -- (16.24,\yy);

  \node[lbl] at (1.72,2.97) {Total diagram \((2,1,1)\)};
  \routenode{.86}{0}{2}{1}{0}{3}{sea}{X}
  \routenode{2.69}{0}{1}{1}{1}{1}{copper}{Y}
  \node[sea,split] at (.86,.85) {\(X=(3,1)\)};
  \node[copper,split] at (2.69,.85) {\(Y=(1,2)\)};
  \node[sea] at (.86,-.88) {\(8/9\)};
  \node[copper] at (2.69,-.88) {\(1/9\)};

  \foreach \xx/\yy/\source in {1.73/2.17/sea,3.55/.65/copper}{
    \draw[\source,line width=.95pt] (\xx-.32,0) -- (\xx-.12,0);
    \fill[\source] (\xx-.12,0) circle[radius=1.35pt];
    \foreach \sgn in {-1,1}{
      \draw[route=\source] (\xx-.12,0)
        .. controls (\xx,0) and (\xx,\sgn*.07) .. (\xx,\sgn*.19)
        [rounded corners=5pt] -- (\xx,\sgn*\yy) -- (4.73,\sgn*\yy);
    }
  }
  \node[sea,split] at (3.90,2.65) {\(\dfrac{8x}{9}\)};
  \node[sea,split] at (3.90,-2.65) {\(\dfrac{8(1-x)}{9}\)};
  \node[copper,split] at (4.18,1.11) {\(\dfrac{y}{9}\)};
  \node[copper,split] at (4.18,-1.11) {\(\dfrac{1-y}{9}\)};

  \foreach \yy/\coord/\kind/\source in {
    2.17/{2,2}/{\(\delta=2\)}/sea,
     .65/{2,2}/{same column}/copper,
    -.65/{1,3}/{same row}/copper,
   -2.17/{1,3}/{\(\delta=4\)}/sea}{
    \fill[\source!9,rounded corners=3pt] (4.83,\yy-.47) rectangle (6.71,\yy+.47);
    \node[\source] at (5.77,\yy+.18) {\(+( \coord )\)};
    \node[\source,font=\scriptsize] at (5.77,\yy-.20) {\kind};
  }
  \draw[route=sea] (6.81,2.28) to[out=0,in=180] (8.51,2.53);
  \draw[route=sea] (6.81,2.06) to[out=0,in=180] (8.51,1.14);
  \draw[route=copper] (6.81,.65) -- (8.51,.65);
  \draw[route=copper] (6.81,-.65) -- (8.31,-.65);
  \draw[route=sea] (6.81,-2.06) to[out=0,in=180] (8.31,-1.14);
  \draw[route=sea] (6.81,-2.28) to[out=0,in=180] (8.31,-2.53);
  \foreach \xx/\yy/\mult/\source in {
    7.61/2.74/{3/4}/sea,7.99/1.95/{1/4}/sea,
    7.58/.88/1/copper,7.58/-.42/1/copper,
    7.23/-1.12/{1/16}/sea,7.55/-2.77/{15/16}/sea}
    \node[ratio,\source] at (\xx,\yy) {\(\times\,\mult\)};

  \routenode{9.03}{2.53}{2}{2}{0}{3}{ink}{\bullet}
  \routenode{9.03}{.91}{2}{1}{1}{2}{ink}{\bullet}
  \routenode{9.03}{-.91}{2}{1}{1}{1}{ink}{\bullet}
  \routenode{9.03}{-2.53}{3}{1}{0}{3}{ink}{\bullet}
  \draw[sea,line width=.85pt,line join=round]
    (9.73,.91) -- (9.87,.91) -- (9.87,.21)
    .. controls (9.87,.06) and (9.95,0) .. (10.08,0)
    .. controls (9.95,0) and (9.87,-.06) .. (9.87,-.21)
    -- (9.87,-.91) -- (9.73,-.91);
  \node at (11.03,2.53) {\((2,2,0)\)};
  \node[sea] at (11.03,.14) {\((2,1,1)\)};
  \node[sea,font=\footnotesize] at (11.03,-.25) {shared};
  \node at (11.03,-2.53) {\((3,1,0)\)};
  \node[sea] at (13.37,2.53) {\(\dfrac{2x}{3}\)};
  \node at (13.28,.91) {\(\textcolor{sea}{\dfrac{2x}{9}}
                            +\textcolor{copper}{\dfrac{y}{9}}\)};
  \node at (13.37,-.91) {\(\textcolor{sea}{\dfrac{1-x}{18}}
                            +\textcolor{copper}{\dfrac{1-y}{9}}\)};
  \node[sea] at (13.37,-2.53) {\(\dfrac{5(1-x)}{6}\)};
  \foreach \yy/\num/\den in {2.53/1/6,.91/1/3,-.91/2/3,-2.53/2/15}
    \node[slate] at (15.33,\yy) {\(\dfrac{\num}{\den}\)};

  \node[sea,split] at (.96,-3.77) {\(0\le x\le 1\)};
  \node[copper,split] at (2.87,-3.77) {\(0\le y\le 1\)};
  \draw[ink!30] (3.85,-3.60) -- (3.85,-3.94);
  \node[lbl,anchor=west,inner sep=0pt] at (4.15,-3.77) {Weights add at each node.};
  \node[sea,font=\footnotesize,anchor=east,inner sep=0pt] at (16.22,-3.77)
    {The decoder aligns amplitudes for each left diagram.};
\end{tikzpicture}
\caption{Second query for \(d=3\). Teal and orange trace the weights
from \(X\) and \(Y\), respectively. For each arrow, multiply the
allocated weight by the indicated factor. Add the weights reaching
the same node. Each left diagram \(\lambda\) has its own branching
distribution \(p_\lambda\). The last column lists the probabilities of
the marks shown. The two bracketed nodes have different marks on the
same left diagram, so their contributions appear inside the same
square in \eqref{eq:score}.
}
\label{fig:routes}
\end{localfigure}

Grouping the four outputs in Fig.~\ref{fig:routes} by their three
left diagrams, we obtain from \eqref{eq:score}
{
\[
 \begin{aligned}
 F_{3,2}=\max_{0\le x,y\le1}\Bigg\{&
 \underbrace{\left(\sqrt{\frac{2x}{3}\cdot\frac16}\right)^2}_{\lambda=(2,2,0)}
 +\underbrace{\left(\sqrt{\frac{5(1-x)}6\cdot\frac{2}{15}}\right)^2}_{\lambda=(3,1,0)}
 \\[4pt]
 &+\underbrace{\left(
   \sqrt{\left(\frac{2x}{9}+\frac y9\right)\cdot\frac13}
  +\sqrt{\left(\frac{1-x}{18}+\frac{1-y}{9}\right)\cdot\frac23}
  \right)^2}_{\lambda=(2,1,1)}\Bigg\}.
 \end{aligned}
\]}

The first two terms sum to \(x/9+(1-x)/9=1/9\).
For \(\lambda=(2,1,1)\), the decoder in Section~\ref{sec:decode}
aligns the two environment vectors left by the Bell contraction for
every \(U\), so their norms add before squaring.
By Cauchy--Schwarz,
{
\[
 27F_{3,2}
 =3+\max_{0\le x,y\le1}
 \left(\sqrt{2x+y}+\sqrt{3-x-2y}\right)^2
 \le 3+2\max_{0\le x,y\le1}(3+x-y)=11.
\]}
At \((x,y)=(1,0)\) the last expression is maximal and both roots equal
\(\sqrt2\), so the bound is tight. The left diagram \((2,1,1)\)
contributes \(8/27\), half of which comes from constructive
interference. Thus \(F_{3,2}=11/27\), which rounds to
the value \(0.4074\) certified for sequential circuits in~\cite[Fig.~8]{qe}.
\endgroup

\clearpage
\begin{localtable}
\small
\phantomsection\addcontentsline{toc}{subsection}{Notation}
\noindent\textbf{Notation}\par
\smallskip
\setlength{\tabcolsep}{5pt}
\renewcommand{\arraystretch}{1.29}
\noindent\begin{tabular}{@{}>{\raggedright\arraybackslash}p{.274\linewidth}%
 >{\raggedright\arraybackslash}p{\dimexpr.726\linewidth-2\tabcolsep\relax}@{}}
\hline
\multicolumn{2}{@{}l}{\textbf{Queries and registers}}\\
\(d,\ V=\mathbb C^d\) & Dimension and state space of one qudit.\\
\(N,\ c\) & Query budget (actual count for cleanliness) and queries completed.\\
\(F_{d,N},\ f\) & Optimal worst-case Choi fidelity at budget \(N\) and target fidelity.\\
\(T_d(f),\ T_d{}=T_d(1)\) & Minimum query costs for fidelity at least \(f\) and for exact transposition, respectively.\\
\(T_d^{\cl}\) & Minimum query cost of clean exact transposition.\\
\(B,\ Q,\ O\) & Bell reference, query port and data output, each a copy of \(V\).\\
\(\ket{\Phi},\ \ket{\Phi_\lambda}\) & Normalized Bell states on two copies of \(V\) and of \(V_\lambda\), respectively.\\
\hline
\multicolumn{2}{@{}l}{\textbf{Young diagrams and nodes}}\\
\(\lambda_j,\ (\lambda^\T)_k,\ |\lambda|\) & Length of row \(j\), length of column \(k\) and number of boxes. Full columns count, so \(|\lambda|=d-1+c\) for a left diagram.\\
\(X=(j,k),\ \cont(X)\) & Box in row \(j\), column \(k\), with content \(k-j\).\\
\(\lambda\to\mu\) & The diagram \(\mu\) is obtained by adding one box to \(\lambda\).\\
\(V_\lambda,\ D_\lambda(U),\ d_\lambda\) & Representation space, action of \(U\) and dimension.\\
\((\lambda,X)\) & Node with left diagram \(\lambda\), mark \(X\) and total diagram \(\lambda+X\).\\
\(\Pi_\lambda(X)\) & Orthogonal projector onto the \(\lambda+X\) summand of \(V_\lambda\otimes B\).\\
\(p_\lambda(X)\) & Branching probability \(d_{\lambda+X}/(d\,d_\lambda)\) at fixed \(\lambda\), as in~\eqref{eq:branch}.\\
\(w_\lambda(X)\) & Node weight. In a flow the weights on each layer sum to one.\\
\hline
\multicolumn{2}{@{}l}{\textbf{A query block from \(\lambda\) to \(\nu=\lambda+X+Y\)}}\\
\(\alpha_\lambda^{\rm in}(X,Y)\) & Input from \((\lambda,X)\). In both amplitudes the first argument is the mark.\\
\(\alpha_\lambda^{\rm out}(X,Y)\) & Output reaching \((\lambda+Y,X)\) when \(\lambda+Y\) is a diagram.\\
\(\delta,\ S_\delta\) & Content gap \(\cont(Y)-\cont(X){}\ge2\) at a crossing with \(X\) below \(Y\), and crossing matrix in~\eqref{eq:rotation}.\\
\(G,\ \Delta w\) & Real Gram matrix of the \(X\) output and \(Y\) input at a crossing~\eqref{eq:gram-matrix}, and net transfer from \(X\) to \(Y\) in~\eqref{eq:gram}.\\
\hline
\multicolumn{2}{@{}l}{\textbf{Circuit realization}}\\
\(W_c(U),\ \ket{\Psi_c(U)}\) &  Circuit isometry and corrected state at layer \(c\), as in~\eqref{eq:frame}.\\
\(\mathcal H_n\) &  Span of the matrix entries of \(U^{\otimes n}\) as functions of \(U\), with \(n=d-1+c\) at layer \(c\).\\
\(\mathcal R_g\) & Right translation by \(g\in\SU(d)\), \((\mathcal R_g\varphi)(U)=\varphi(Ug)\).\\
\(A_\lambda,\ \ket{\psi_\lambda}\) &  Auxiliary space of sector \(\lambda\) and the fixed vector in \(V_\lambda\otimes B\otimes A_\lambda\) from~\eqref{eq:normal}.\\
\(\mathcal M_\lambda\) &  Multiplicity space outside the prepared query port \(Q\).\\
\(W_\lambda\) &  Known auxiliary unitary that prepares \(Q\) in sector \(\lambda\) (Fig.~\ref{fig:slot}).\\
\hline
\multicolumn{2}{@{}l}{\textbf{Sweeps, potentials and duality}}\\
\(r,\ (x,y)\) & Line number counted from below, and vacancies in the two active columns (Section~\ref{sec:twocolumns}).\\
\(P_u(r),\ \Delta P_u(r)\) & Cumulative weight through line \(r\) and weight on line \(r\) at a sweep boundary (Section~\ref{sec:sweep-distribution}).\\
\(h(X),\ E_\lambda(X)\) & Height of the marked box and potential of the node (Section~\ref{sec:lower}).\\
\(g_{k,s}(j),\ a_s(\nu)\) & Contribution of a column \(k\) of length \(j\) and attenuation factor for height increment \(s\) on total diagram \(\nu\) (Section~\ref{sec:columns}).\\
\(\Gamma_\lambda\) & Terminal matrix with diagonal \(p_\lambda(X)w_\lambda(X)\) indexed by addable boxes (Section~\ref{sec:dual}).\\
\hline
\end{tabular}
\end{localtable}
\clearpage

\section{Circuits and flows}\label{sec:circuits}

The two directions of Theorem~\ref{thm:flow} use different
realizations of \(V_\lambda\). We extract a flow by decomposing
functions of \(U\), then build a circuit by storing each
\(V_\lambda\) in a physical register. This lets us prepare the
next query without disturbing the action of \(U\) already stored.

\subsection{Extracting a flow from a circuit}\label{sec:extract}

For the fidelity bound, fix \(N\ge1\) and a circuit using at most \(N\) queries on each
branch. We purify its initial ancillas and dilate its operations to
isometries, keeping orthogonal records of the measurement outcomes.
At each query the records route a register to the common port
\(Q\). On a branch that has stopped, we query a fresh ancilla
and keep it in the environment
\cite[Appendix~A.1]{chen}. Thus every branch makes exactly \(N\)
queries, each applying \(U\) unconditionally. Tracing out the
environment recovers the original data channel. Padding can leave
a \(U\)-dependent environment, so when testing cleanliness we
take \(N\) to be the actual query count.

Let \(W_c(U)\) be the isometry from the data input to all circuit
registers after \(c\) queries. For \(c<N\) we take the state before
preparation for the next query, so \(W_0=I\) when \(N>0\).
The terminal isometry \(W_N(U)\) includes all postprocessing.
To compare the output with a fixed Bell state, define the corrected state
\begin{equation}\label{eq:frame}
 \ket{\Psi_c(U)}=(U_B^\dagger\otimes W_c(U))\ket{\Phi}.
\end{equation}
Taking the inner product with the Bell state on \(B\) and
the data output \(O\) leaves an environment vector. Since
\((U^\dagger\otimes U^\T)\ket{\Phi}=\ket{\Phi}\), the Choi
fidelity with the target channel at \(U\) is the squared norm of this vector,
\[
 \norm{(\langle\Phi|_{BO}\otimes I)\ket{\Psi_N(U)}}^2.
\]

\paragraph{Node weights.}
To average over \(U\), we regard
\(\ket{\Psi_c}\colon U\mapsto\ket{\Psi_c(U)}\)
as a vector in the tensor product of \(L^2(\SU(d))\) with the
register spaces, using normalized Haar measure. For \(g\in\SU(d)\),
right translation acts on \(L^2(\SU(d))\) by
\((\mathcal R_g\varphi)(U)=\varphi(Ug)\) and as the identity on
the registers. Thus \eqref{eq:frame} gives
\[
 \bigl[\mathcal R_g\ket{\Psi_c}\bigr]\!(U)
 =\ket{\Psi_c(Ug)}
 =(g_B^\dagger U_B^\dagger\otimes W_c(Ug))\ket{\Phi}.
\]

Each query contributes one factor of \(U\). Since \(\det U=1\), the entries of
\(U^\dagger\) are cofactors of degree \(d-1\).
Thus, after \(c\) queries, each component of \(\ket{\Psi_c(U)}\) in
\eqref{eq:frame} is a linear combination of products of \(n=d-1+c\)
entries of \(U\). These products are precisely the matrix entries of
\(U^{\otimes n}\). As functions of \(U\), they span
\[
 \mathcal H_n
 =\operatorname{span}_{\mathbb C}
 \{U\mapsto(U^{\otimes n})_{jk}:1\le j,k\le d^n\}
 \subset L^2(\SU(d)).
\]
Under right translation, \(\mathcal H_n\) decomposes into orthogonal copies of
\(V_\lambda\) with \(|\lambda|=n\), as we verify below.
To select node \((\lambda,X)\), we apply \(\Pi_\lambda(X)\) from Section~\ref{sec:walk}
to every copy of \(V_\lambda\) coupled to \(B\), extending it by zero on
other left diagrams and by the identity on circuit registers. Define
\[
 w_\lambda(X)=\norm{\Pi_\lambda(X)\ket{\Psi_c}}_{L^2}^2
        \mathrel{=}\int_{\SU(d)}
        \norm{\bigl[\Pi_\lambda(X)\ket{\Psi_c}\bigr]\!(U)}^2\,dU .
\]
Fixing \(\lambda+X\) alone could also admit paths from other
left diagrams. Here we first select all copies of \(V_\lambda\)
under \(\mathcal R_g\), then all copies of \(V_{\lambda+X}\) within them
coupled to \(B\) under \(\mathcal R_g\otimes g_B\).
The weight is therefore independent of how the copies are chosen.
The norm in the integrand is the vector norm on \(B\) and the circuit registers.
We project the whole function before evaluating it at \(U\), so the
integrand need not be a probability at that \(U\).

\begin{lemma}[From a circuit to a flow]\label{lem:extract}
For every circuit of this form with \(N\) queries, the weights
\(w_\lambda(X)\) on layers \(0,\ldots,N\) are the node weights of a
flow of length \(N\).
\end{lemma}
\begin{proof}
\emph{Normalization and known gates.}
Since \((Ug)^{\otimes n}=U^{\otimes n}g^{\otimes n}\), right translation
acts on the column index of each row by \(g^{\otimes n}\).
In a basis decomposing the tensor power, repeated
copies of \(D_\lambda(U)\) give the same functions. By the Schur
orthogonality relations, each row of \(D_\lambda(U)\) spans one copy
of \(V_\lambda\), orthogonal to those from all other rows.
Hence \(\mathcal H_n\) contains \(d_\lambda\) copies for each
\(|\lambda|=n\).

The node projections now resolve the identity, so the weights sum
to one by pointwise normalization of \(\ket{\Psi_c(U)}\). Since a known
isometry acts only on circuit registers, we can first project onto
the node in \(\mathcal H_n\otimes B\) and then apply the isometry
without changing the norm of the projected component.

\emph{The starting node.}
At the input, \(\ket{\Psi_0(U)}=(I\otimes U^*)\ket{\Phi}\), so \((Ug)^*=U^*g^*\) gives the conjugate representation,
equivalent on \(\SU(d)\) to \(\bigwedge^{d-1}V\). This fixes the
left diagram to be \((1^{d-1})\). Since
\(g_B\ket{\Psi_0(Ug)}=\ket{\Psi_0(U)}\), coupling to the reference
selects the invariant line \(\bigwedge^d V\). The mark therefore
completes the column, as required by \eqref{eq:start}.

\emph{One query.}
For \(0\le c<N\), preparing the port \(Q\) for query \(c+1\) leaves
the node weights of \(\ket{\Psi_c}\) unchanged. The query itself acts
on the resulting function by pointwise multiplication by \(U_Q\).
Denote this map by \(\Xi\). It contributes one factor of \(U\) and
preserves the norm at each \(U\), so it maps \(\mathcal H_n\otimes Q\)
isometrically into \(\mathcal H_{n+1}\otimes Q\), with all other
registers suppressed.

To track the total diagram, we use the intertwining relation
\[
 (\mathcal R_g\otimes g_B)\Xi=\Xi(\mathcal R_g\otimes g_Q\otimes g_B).
\]
Both sides act on the input function at \(Ug\) by the same
operator, since \((Ug)_Q=U_Qg_Q\).
Thus coupling the old total diagram
\(\lambda+X\) to \(Q\) gives the new total diagram \(\nu\).
Omitting the action on \(B\) gives
\(\mathcal R_g\Xi=\Xi(\mathcal R_g\otimes g_Q)\), so coupling
the old left diagram \(\lambda\) to \(Q\) gives the new left diagram.
For \(\nu=\lambda+X+Y\), the path through
\(\lambda+X\) thus appears in two coupling orders.
\[
 \underbrace{\big[(V_\lambda\otimes B)_{\lambda+X}
           \otimes Q\big]_\nu}_{\alpha_\lambda^{\rm in}(X,Y)}
 \qquad\text{and}\qquad
 \underbrace{\big[(V_\lambda\otimes Q)_{\lambda+X}
           \otimes B\big]_\nu}_{\alpha_\lambda^{\rm out}(Y,X)} .
\]
The subscripts select irreducible summands. The first argument
gives the mark in either basis. Thus the intermediate diagram
\(\lambda+X\) labels the input \((X,Y)\) and the output \((Y,X)\).
In either order there is a second
path precisely when \(Y\) can be added first. The change of basis
in Section~\ref{sec:walk} applies to each copy of \(V_\lambda\),
giving \(S_\delta\) in \eqref{eq:rotation} at a crossing and a
phase on a single path. The indices of each vector amplitude are the
basis index of \(V_\nu\), the copy of \(V_\lambda\), and the basis indices
of all circuit registers other than \(Q\).

\emph{Contributions to a common node.}
To see why different old left diagrams contribute without
interference, fix the new left diagram \(\mu\) and total diagram
\(\nu\). By the two intertwining identities, we can perform both projections before
applying \(\Xi\), separately in each old copy of \(V_\lambda\).
For the new left diagram we select \(V_\mu\) in \(V_\lambda\otimes Q\),
and for the new total diagram we select all copies of \(V_\nu\)
in \(V_\lambda\otimes Q\otimes B\).
The first projection commutes with the joint group action, so it
preserves the span of all copies of \(V_\nu\) and commutes with
the second projection.

Their product selects the path through \(\mu\) separately in each
old copy. Contributions from distinct copies therefore remain
orthogonal after projection and application of the isometry \(\Xi\).
Summing their squared norms gives the incoming sum in
\eqref{eq:balance}. The intervening known isometry preserves the
node weight. Resolving that node by the total diagram at the next
query gives the outgoing sum, completing the flow conditions.
\end{proof}

\subsection{Building a circuit from a flow}\label{sec:synthesis}

At each intermediate node, \eqref{eq:balance} equates the total
incoming and outgoing weights. Yet the next crossing may require
input amplitudes with a specific relative phase. How can we
prepare these amplitudes without knowing \(U\)?

We use the workspace
\(\bigoplus_\lambda V_\lambda\otimes A_\lambda\)
and store the entire dependence of the corrected state on \(U\)
in the action of \(D_\lambda(U)\) on \(V_\lambda\). After factoring
out this action, we choose the vector in each sector so that its
reduced state on \(V_\lambda\otimes B\) depends only on the node weights.
The current vector and the one we need for
the next query thus purify the same reduced state. A known unitary
on the auxiliary space \(A_\lambda\) can take one to the other
without disturbing \(D_\lambda(U)\).

Since the gates and queries leave \(B\) untouched, they act
in the same way on the corrected state~\eqref{eq:frame} and on the
physical state \(U_B\ket{\Psi_c(U)}\). The circuit never applies
\(U_B^\dagger\).

\begin{lemma}[From a flow to a circuit]\label{lem:synthesis}
For every flow of length \(N\), there is a circuit with \(N\) queries
that has the same node and path weights. At each layer
\(c=0,\ldots,N\), its corrected
state \eqref{eq:frame} has the following form, where
\(\ket{\psi_\lambda}\) is a subnormalized
vector in \(V_\lambda\otimes B\otimes A_\lambda\)
independent of \(U\) and \(A_\lambda\) is an auxiliary space.
\begin{equation}\label{eq:normal}
 \ket{\Psi_c(U)}=\bigoplus_\lambda (D_\lambda(U)\otimes I)\ket{\psi_\lambda},
 \qquad
 \tr_{A_\lambda}\ket{\psi_\lambda}\langle\psi_\lambda|
   =\sum_X w_\lambda(X)\frac{\Pi_\lambda(X)}{d_{\lambda+X}} .
\end{equation}
For any prescribed terminal purifications \(\ket{\psi_\lambda}\)
of these reduced states, one per \(\lambda\), a single circuit
satisfies \eqref{eq:normal} with those vectors at \(c=N\)
for every \(U\).
\end{lemma}

\begin{proof}
\emph{Reading the weights.}
The map \(\xi\mapsto[U\mapsto D_\lambda(U)\xi]\) preserves the norm
because each \(D_\lambda(U)\) is unitary and Haar measure is normalized.
It intertwines \(D_\lambda(g)\) with right translation since
\(D_\lambda(Ug)\xi=D_\lambda(U)D_\lambda(g)\xi\). Extending
it by the identity on \(B\) and \(Q\) also intertwines the node and
path projections in both coupling orders. Thus the trace of the
summand marked \(X\) in \eqref{eq:normal} is exactly the weight in
Lemma~\ref{lem:extract}, and we can compute the path weights from
the fixed vectors as well.

\emph{Layer~\(0\).}
Identify the \(j\)th data basis vector with the normalized wedge
of all basis vectors except the \(j\)th, in increasing order and
with sign \((-1)^{j-1}\). The cofactor formula then gives
\(D_{(1^{d-1})}(U)=U^*\). Before preprocessing, the corrected input
\((I\otimes U^*)\ket{\Phi}\) has the required
form since \(\ket{\Phi}\) spans the invariant line identified in
Lemma~\ref{lem:extract}.

\emph{Choosing the state before a query.}
Suppose \eqref{eq:normal} holds at the current layer.
Choose scalar amplitudes for each block as described after
Definition~\ref{def:flow}.
To make the marginal invariant while retaining coherence between
paths, we mix uniformly within each irreducible representation.
In the basis that couples \(V_\lambda\) to \(B\) first, with phases chosen as in
\eqref{eq:rotation} at crossings, we prescribe the following marginal of the
fixed vector on \(V_\lambda\otimes B\otimes Q\).
\begin{equation}\label{eq:port}
 \rho_\lambda=
 \bigoplus_{\nu}\frac{I_{V_\nu}}{d_\nu}
 \otimes\ket{\alpha_{\lambda,\nu}}\langle\alpha_{\lambda,\nu}|.
\end{equation}
Here \(\nu\) runs over the two-box extensions of \(\lambda\).
The column \(\ket{\alpha_{\lambda,\nu}}\) lists the input amplitudes
in order of increasing mark content, as in \eqref{eq:rotation}.
Its squared norm is the weight entering that block, so
\(\tr\rho_\lambda=\sum_X w_\lambda(X)\) by \eqref{eq:balance}.
At the first query the only occupied input path couples \(V_{(1^{d-1})}\)
and \(B\) to the invariant line. Thus
\(\rho_{(1^{d-1})}=\ket{\Phi}\langle\Phi|\otimes I_Q/d\), and we can send
half of a fresh Bell pair through \(U\).

\emph{Matching the reduced states.}
In \eqref{eq:port} the group acts on \(V_\nu\) and leaves the
path index untouched. Hence \(\rho_\lambda\) is invariant, and
so is \(\tr_Q\rho_\lambda\). By Schur's lemma and the multiplicity-one
decomposition~\eqref{eq:branch}, this marginal is a linear
combination of the projectors \(\Pi_\lambda(X)\). Since \(\Pi_\lambda(X)\)
selects exactly the input paths marked \(X\), the outgoing sum in \eqref{eq:balance}
gives \(\tr[(\Pi_\lambda(X)\otimes I_Q)\rho_\lambda]=w_\lambda(X)\).
Dividing each trace by \(d_{\lambda+X}\) gives exactly the marginal
in \eqref{eq:normal}. The relative phases that govern interference
at a crossing enter the off-diagonal entries of the path matrix in
\eqref{eq:port} and disappear from this marginal.

\emph{Preparing the port.}
For the next query we need a purification with auxiliary space
\(Q\otimes\mathcal M_\lambda\),
where \(\mathcal M_\lambda\) is the multiplicity space of the
remaining auxiliary registers. In the following purification and
dimension count, we omit blocks with zero input weight.
Write \(\ket{\Phi_\lambda}\) for the normalized maximally
entangled state on \(V_\lambda\) and a copy \(V'_\lambda\) in
matching bases. In \eqref{eq:port} we purify \(I_{V_\nu}/d_\nu\)
with \(\ket{\Phi_\nu}\). Placing the copies \(V'_\nu\) in orthogonal
summands of \(\mathcal M_\lambda\) gives the purification
\[
 \ket{\eta_\lambda}=
 \bigoplus_\nu\ket{\Phi_\nu}\otimes\ket{\alpha_{\lambda,\nu}}.
\]
Here \(\dim\mathcal M_\lambda=\sum_\nu d_\nu\), exactly the rank of \(\rho_\lambda\).

The current vector \(\ket{\psi_\lambda}\) and the desired vector
\(\ket{\eta_\lambda}\) purify the same marginal on \(V_\lambda\otimes B\).
Their auxiliary spaces \(A_\lambda\) and \(Q\otimes\mathcal M_\lambda\)
may differ in dimension. We embed them in a common space and match
the auxiliary Schmidt vectors for the same eigenbasis of the marginal,
extending this map to a unitary \(W_\lambda\)
\cite[unitary equivalence of purifications]{watrous}.

Both purifications are known. We obtain \(\ket{\eta_\lambda}\)
from the amplitudes chosen for the flow, and \(\ket{\psi_\lambda}\)
by setting every query so far to \(I\) in \eqref{eq:normal}.
Since \(W_\lambda\) commutes with \(D_\lambda(U)\), the same gate
works for every \(U\) simultaneously,
\[
 (I\otimes W_\lambda)(D_\lambda(U)\otimes I)\ket{\psi_\lambda}
   =(D_\lambda(U)\otimes I)\ket{\eta_\lambda}.
\]
In \(I\otimes W_\lambda\), \(I\) acts on \(V_\lambda\otimes B\).
We control these gates by \(\lambda\), with arbitrary choices on
unoccupied summands.

\emph{Updating the representation.}
The query produces the action \(D_\lambda(U)\otimes U_Q\) on
\(V_\lambda\otimes Q\). We apply the known branching transform
\eqref{eq:branch} to these registers and group the summands by
the new left diagram \(\mu\) as in Fig.~\ref{fig:slot}.
\begin{equation}\label{eq:change}
 \bigoplus_\lambda V_\lambda\otimes Q\otimes\mathcal M_\lambda
 \simeq \bigoplus_\mu V_\mu\otimes
 \left(\bigoplus_{\lambda\to\mu}\mathcal M_\lambda\right).
\end{equation}
We identify the copies of \(V_\mu\) from different \(\lambda\)'s
by fixed intertwiners, so the same \(D_\mu(U)\) acts in each copy.
After factoring it out, we can read off the new marginal by
expressing \eqref{eq:port} in the basis that couples \(V_\lambda\)
to \(Q\) first. At a crossing, we transform the amplitude
column by \eqref{eq:rotation}. On a single path, the change of
basis leaves the weight unchanged.

Tracing out \(\mathcal M_\lambda\) removes cross terms between
different total diagrams because their purifying copies
\(V'_\nu\) are orthogonal.
For fixed \(\lambda\) and total diagram \(\mu+X\), restricting to
\(\mu\) selects a single path with output mark \(X\). Its diagonal
entry in the transformed path matrix is the squared modulus of
its output amplitude. Different old labels \(\lambda\) occupy
orthogonal summands of \(A_\mu=\bigoplus_{\lambda\to\mu}\mathcal M_\lambda\)
in \eqref{eq:change},
so their weights add under the partial trace. By the left side
of \eqref{eq:balance}, the coefficient of
\(\Pi_\mu(X)/d_{\mu+X}\) is therefore \(w_\mu(X)\).
This restores \eqref{eq:normal} at the next layer and completes
the induction. We used partial traces to compute the weights,
while the circuit itself keeps the registers coherent.

\begin{localfigure}
\centering
\begin{tikzpicture}[x=1cm,y=1cm,>=Stealth,font=\small,
   fixed/.style={draw=ink,fill=ink!5,rounded corners=1.5pt,thick}]
 \node[left] at (0,.68) {\(B\)};
 \draw[dashed,black!65,->] (0,.68)--(12.6,.68)
    node[midway,above]{Untouched reference};
 \node[left,ink] at (0,0) {\(\lambda\)};
 \node[left] at (0,-.70) {\(V_\lambda\)};
 \node[left] at (0,-1.78) {\(A_\lambda\)};
 \node[font=\scriptsize,text=slate,anchor=west] at (-1.06,-2.33){Incoming};
 \node[font=\scriptsize,text=slate] at (11.34,-2.27){Regrouped};
 \draw[ink] (0,0)--(8.82,0);
 \draw (0,-.70)--(5.22,-.70);
 \draw (0,-1.78)--(.61,-1.78);
 \draw[fixed] (.61,-2.41) rectangle (2.23,-1.13)
    node[midway,align=center,text=ink]{Prepare\\\(W_\lambda\)};
 \fill[ink] (1.42,0) circle (2pt);
 \draw[ink,preaction={draw=white,line width=3pt}] (1.42,-.06)--(1.42,-1.13);
 \draw (2.23,-1.42)--(5.22,-1.42);
 \node[above] at (2.78,-1.42) {\(Q\)};
 \draw (2.23,-2.14)--(8.82,-2.14) node[pos=.105,above]{\(\mathcal M_\lambda\)};
 \draw[thick,sea,fill=sea!8,rounded corners=1.5pt]
    (3.48,-1.72) rectangle (4.36,-1.12) node[midway]{\(U_Q\)};
 \fill[ink] (6.35,0) circle (2pt);
 \draw[ink] (6.35,0)--(6.35,-.36);
 \draw[fixed] (5.22,-1.76) rectangle (7.48,-.36)
    node[midway,align=center,text=ink]{Branching\\transform};
 \draw (7.48,-1.06)--(8.82,-1.06);
 \draw[fixed] (8.82,-2.41) rectangle (9.63,.27)
    node[midway,rotate=90,text=ink]{Regroup};
 \draw[ink,->] (9.63,0)--(12.6,0) node[right]{\(\mu\)};
 \draw[->] (9.63,-.70)--(12.6,-.70) node[right]{\(V_\mu\)};
 \draw[->] (9.63,-1.78)--(12.6,-1.78) node[right]{\(A_\mu\)}
    node[midway,above]{\(\bigoplus_{\lambda\to\mu}\mathcal M_\lambda\)};
\end{tikzpicture}
\caption{One query in the circuit.
Both purifications are fixed, so we can choose \(W_\lambda\)
independently of \(U\). Acting only on the auxiliary registers,
it leaves \(D_\lambda(U)\) on \(V_\lambda\) undisturbed.
Only \(Q\) undergoes \(U\). The branching transform~\eqref{eq:branch}
decomposes \(V_\lambda\otimes Q\) into the spaces \(V_\mu\).
At a crossing, \(S_\delta\) relates the path amplitudes in the two
coupling orders and requires no separate gate.
After regrouping, the old label
\(\lambda\) is part of the auxiliary register \(A_\mu\) for the next query.
}
\label{fig:slot}
\end{localfigure}

\emph{The last layer.}
The same Schmidt construction yields a known auxiliary unitary
for any prescribed terminal purifications in \eqref{eq:normal}.
For \(N=0\) the marginal in \eqref{eq:normal} is the pure
Bell state. We keep the input register as \(V_{(1^{d-1})}\)
and prepare the prescribed auxiliary vector on fresh registers.
We include this preparation in \(W_0\) in \eqref{eq:frame}.
All layers, including the output, fit in a common finite
workspace with one port \(Q\). At each step we extend the
isometry on the occupied subspace to a unitary by completing bases.
\end{proof}

\subsection{Optimal decoding and the clean endpoint}\label{sec:decode}

\begin{proof}[Proof of Theorem~\ref{thm:flow}]
We first bound the Haar-average Choi fidelity of any circuit
with at most \(N\) queries by the score of its flow in \eqref{eq:score}.
Conversely, for each flow of length \(N\), we construct a single
\(N\)-query circuit that attains its score for every \(U\).

Recall from \eqref{eq:branch} that the branching probability is
\(p_\lambda(X)=d_{\lambda+X}/(d\,d_\lambda)\).
For \(N=0\), the only occupied node gives
\(p_{(1^{d-1})}((d,1))=1/d^2\) in \eqref{eq:score}.
Averaging the target Choi projector over \(U\) gives \(I/d^2\)
by irreducibility, so every fixed channel has average fidelity
\(1/d^2\). The completely depolarizing channel attains this value
for every \(U\).

\emph{(a) Bounding the fidelity.}
For \(N\ge1\), consider the flow in Lemma~\ref{lem:extract}.
We suppress identity factors. On each copy of \(V_\lambda\),
the partial trace \(\tr_B\Pi_\lambda(X)\) commutes with
every \(D_\lambda(g)\). By Schur's lemma it is therefore a
scalar multiple of the identity on \(V_\lambda\). Its trace
\(d_{\lambda+X}\) fixes the scalar at \(d_{\lambda+X}/d_\lambda\).
Since the Bell state on \(B,O\) has marginal \(I_B/d\), we obtain
\begin{equation}\label{eq:belltrace}
 {}_{BO}\langle\Phi|\Pi_\lambda(X)\ket{\Phi}_{BO}
 =\frac1d\tr_B\Pi_\lambda(X)
 \mathrel{=}\frac{d_{\lambda+X}}{d\,d_\lambda}I_{V_\lambda}
 =p_\lambda(X)I_{V_\lambda}.
\end{equation}
Since \(\Pi_\lambda(X)\) is an orthogonal projector,
the left-hand side is the product of
\({}_{BO}\langle\Phi|\Pi_\lambda(X)\) and its adjoint.
Hence the operator norm of this contraction is
\(\sqrt{p_\lambda(X)}\).
The coefficient in Grinko et al.~\cite[Eqs.~(60)--(62)]{gbo}
is \(\sqrt{d_{\lambda+X}/d_\lambda}\). Normalizing the Bell
vector divides this coefficient by \(\sqrt d\), giving the same
factor \(\sqrt{p_\lambda(X)}\).

By Section~\ref{sec:extract}, the component at node \((\lambda,X)\)
has \(L^2\) norm \(\sqrt{w_\lambda(X)}\), so its norm after Bell
contraction is at most \(\sqrt{w_\lambda(X)p_\lambda(X)}\).
For a fixed \(\lambda\), the contracted components for different marks
can overlap. The triangle inequality therefore bounds the
\(L^2\) norm of their sum by
\(\sum_X\sqrt{w_\lambda(X)p_\lambda(X)}\).

Contracting on \(B,O\) commutes with the substitution \(U\mapsto Ug\),
so it preserves the decomposition by left diagram under right
translation \(\mathcal R_g\). Components from distinct left diagrams
thus remain orthogonal in the Haar inner product.
Squaring the bound for each \(\lambda\) and summing over \(\lambda\)
gives the score in \eqref{eq:score} as an upper bound on the
Haar-average Choi fidelity.

\emph{(b) Attaining the bound.}
By Lemma~\ref{lem:synthesis}, we may choose any terminal
purification of the marginal in \eqref{eq:normal} for each \(\lambda\).
We choose one so that, after Bell contraction, each mark attains
its norm bound and the contributions from all marks on \(\lambda\)
add in phase.

Take \(A_\lambda=V'_\lambda\otimes O\)
and start with Bell pairs on \(V_\lambda,V'_\lambda\) and \(B,O\).
The projector \(\Pi_\lambda(X)\) acts on \(V_\lambda,B\).
By \eqref{eq:belltrace}, the projected component
has squared norm \(p_\lambda(X)\).
Rescaling it to weight \(w_\lambda(X)\) for each \(X\) gives
\begin{equation}\label{eq:decoder}
 \ket{\psi_\lambda}
 =\sum_X\sqrt{\frac{w_\lambda(X)}{p_\lambda(X)}}\,
    \Pi_\lambda(X)
    \big(\ket{\Phi_{\lambda}}\otimes\ket{\Phi}_{BO}\big).
\end{equation}
R.~Chen et al.~\cite[Supplemental Material, Appendix~B.7]{reset}
likewise rescale orthogonal projections to attain the analogous
bound for inversion, grouping the marks by the larger diagram.

Tracing out \(V'_\lambda,O\) from the two Bell pairs leaves
\(I/(d\,d_\lambda)\) on \(V_\lambda\otimes B\). Since the projectors
act only on these retained registers, we can pull them outside the
partial trace. Their product vanishes for distinct marks, so
\eqref{eq:branch} gives
\[
 \tr_{V'_\lambda O}\bigl(\ket{\psi_\lambda}\langle\psi_\lambda|\bigr)
 =\frac1{d\,d_\lambda}
   \left(\sum_X\sqrt{\frac{w_\lambda(X)}{p_\lambda(X)}}\,\Pi_\lambda(X)\right)^2
 =\sum_X\frac{w_\lambda(X)}{d\,d_\lambda\,p_\lambda(X)}\Pi_\lambda(X)
 =\sum_X w_\lambda(X)\frac{\Pi_\lambda(X)}{d_{\lambda+X}}.
\]
This is precisely the marginal in \eqref{eq:normal}, so
Lemma~\ref{lem:synthesis} lets us realize \eqref{eq:decoder}
with a known unitary on the auxiliary registers. Since the cross
terms vanish, changing the relative phases in \eqref{eq:decoder}
would leave this marginal unchanged. To see why we chose
nonnegative coefficients, apply \eqref{eq:belltrace} to each term.
\[
 {}_{BO}\langle\Phi|\psi_\lambda\rangle
 =\sum_X\sqrt{\frac{w_\lambda(X)}{p_\lambda(X)}}\,
       p_\lambda(X)\ket{\Phi_{\lambda}}
 =\left(\sum_X\sqrt{w_\lambda(X)p_\lambda(X)}\right)\ket{\Phi_{\lambda}} .
\]
Each term attains its norm bound, and all nonzero terms are
positive multiples of \(\ket{\Phi_\lambda}\), so the triangle
inequality is tight. Restoring \(D_\lambda(U)\) rotates
them all together. The decoder stores distinct labels
\(\lambda\) in orthogonal subspaces of the environment, so
contributions from different left diagrams are orthogonal for each \(U\),
even before Haar averaging. Thus the same circuit attains the
flow's score for every \(U\).

As shown after Definition~\ref{def:flow}, scalar amplitudes suffice.
Unit total weight bounds all variables, and the finitely many flow
constraints are closed. The score is continuous, so a maximizing
flow exists. Since the worst-case fidelity of any circuit is at most
its Haar average, the circuit attaining this maximum for every \(U\)
optimizes both fidelities.
\end{proof}

\begin{proof}[Proof of Corollary~\ref{cor:clean}(b)]
We show that a clean \(N\)-query circuit exists precisely when
some flow of length \(N\) places all its terminal weight on a
rectangular left diagram \((b^d)\).

Suppose a clean circuit makes exactly \(N\) queries. The zero-query bound gives \(N>0\). Cleanliness makes
the corrected output in \eqref{eq:frame} \(\ket{\Phi}\ket{0}\) for every \(U\).
As a constant function of \(U\), it transforms trivially under
right translation.

By Lemma~\ref{lem:extract}, the terminal left diagrams have
\(d-1+N\) boxes. A central element \(\zeta I\) with \(\zeta\) a
primitive \(d\)th root of unity acts on each by \(\zeta^{d-1+N}\).
Triviality forces \(d-1+N=bd\) for some integer \(b\), hence
\(N\equiv1\pmod d\). At this size the rectangle \((b^d)\) carries
\((\det U)^b=1\), and distinct diagrams of the same size remain
inequivalent on \(\SU(d)\). Thus the entire terminal weight of the
extracted flow lies on this rectangle.

Conversely, a rectangle \((b^d)\) has only one addable box, so a
flow ending there satisfies \eqref{eq:end} in Corollary~\ref{cor:exact}(a).
For any flow satisfying that condition, the coefficient of
every projector on \(\lambda\) in \eqref{eq:decoder} reduces to
\(\sqrt{\sum_Y w_\lambda(Y)}\).
The projectors sum to the identity, leaving the Bell pair on \(B,O\)
unentangled with the environment. Undoing the correction in
\eqref{eq:frame} gives
\[
 \begin{aligned}
 (I\otimes W_N(U))\ket{\Phi}
 &=(I\otimes U^\T)\ket{\Phi}\otimes\ket{e(U)},\\
 \ket{e(U)}&=\bigoplus_\lambda
 \sqrt{\sum_Y w_\lambda(Y)}\,(D_\lambda(U)\otimes I)\ket{\Phi_{\lambda}} .
 \end{aligned}
\]
Comparing coefficients in the basis of \(B\) gives
\(W_N(U)\ket{\varphi}=U^\T\ket{\varphi}\otimes\ket{e(U)}\)
for every input \(\ket{\varphi}\). In general \(\ket{e(U)}\) may
depend on \(U\). If the flow ends on \((b^d)\), the sole action
in \(\ket{e(U)}\) is \((\det U)^b=1\). One known unitary therefore
resets this fixed vector to \(\ket{0}\) without changing the phase
or the query count.
\end{proof}

\paragraph{The phase of a clean circuit.}
If a unitary circuit makes a fixed number of queries, returns its
ancillas to their initial state, and implements \(e^{\mathrm i\phi(U)}U^\T\),
then the phase factor
\(e^{\mathrm i\phi(U)}\) is constant. Indeed, the data matrix
\(A(U)=e^{\mathrm i\phi(U)}U^\T\) between the initial and final
ancilla states has polynomial entries in \(U\). Therefore
\(e^{\mathrm i\phi(U)}=\tr[(U^\T)^\dagger A(U)]/d\) is a Laurent polynomial
in \(z\) along each translated circle
\[
 U=U_0 g\,\operatorname{diag}(z,z^{-1},1,\ldots,1)\,g^\dagger,
 \qquad |z|=1,\quad U_0\in\SU(d),\quad g\in\mathrm U(d).
\]
A Laurent polynomial of constant modulus one on the unit circle
has just one nonzero term. Otherwise the two extreme powers give a
nonzero Fourier coefficient of its squared modulus at a positive
frequency. For fixed \(U_0\), each Laurent coefficient has modulus
zero or one. Since the coefficients vary continuously with \(g\)
and \(\mathrm U(d)\) is connected, the exponent of the surviving
term is constant as \(g\) varies. Swapping the first two columns
of \(g\) negates that exponent, so it is zero.

Hence right multiplication by any conjugate of
\(\operatorname{diag}(z,z^{-1},1,\ldots,1)\) preserves the phase factor.
These matrices generate \(\SU(d)\), since in an eigenbasis every
special unitary is a product of opposite phase shifts on pairs of
coordinates.
It follows that \(e^{\mathrm i\phi(U)}=e^{\mathrm i\phi(I)}\)
throughout \(\SU(d)\), so multiplying by the known factor
\(e^{-\mathrm i\phi(I)}\) removes the phase.

The phase factor is likewise constant for clean inversion on
\(\SU(d)\)~\cite[Supplemental Material, Proposition~3.4]{reset}.
For the central element \(\zeta I\) in the proof of
Corollary~\ref{cor:clean}(b), replacing \(U\) by \(\zeta U\) multiplies
the \(N\)-query circuit by \(\zeta^N\) and the target \(U^{-1}\) by
\(\zeta^{-1}\). Thus \(N\equiv-1\pmod d\) for inversion.
Both congruences hold under
the more general assumptions of Gavorov\'a et al.~\cite[Corollary~2]{gst}.

\paragraph{Diamond distance.}
Among circuits with budget \(N\), the minimum worst-case
diamond distance to the target channel is \(1-F_{d,N}\).
Indeed, testing the output on half a Bell pair against the ideal
Choi state gives an acceptance gap of one minus the Choi fidelity.
The diamond distance bounds this gap from above, so its worst
case over \(U\) is at least \(1-F_{d,N}\) for every circuit.

For the reverse inequality, suppose \(N\ge1\) and take the
decoder~\eqref{eq:decoder} for a maximizing flow.
For \(U=I\), the final state \(\ket{\Psi_N(I)}\) is the direct sum
of the vectors \(\ket{\psi_\lambda}\) in \eqref{eq:decoder}, one for
each environment label \(\lambda\). By \eqref{eq:normal}, changing \(U\)
rotates only the environment of the corrected state, so the marginal
on \(B,O\) is unchanged.

For any \(g\in\SU(d)\), apply
\(D_\lambda(g)\otimes D_\lambda(g)^*\) on \(V_\lambda,V'_\lambda\)
and \(g_B\otimes g_O^*\) on \(B,O\) simultaneously.
This joint action fixes both Bell pairs and commutes with
each projector in \eqref{eq:decoder}, so it fixes every \(\ket{\psi_\lambda}\).
Tracing out \(V_\lambda,V'_\lambda\) in each sector therefore leaves
the corrected Choi state invariant under \(g_B\otimes g_O^*\).
For \(N=0\) the completely depolarizing channel gives the same
invariance since its Choi state is \(I/d^2\).

Quintino and Ebler~\cite[Theorem~2]{qe} showed that an optimal
transposition circuit can be chosen with white noise. For channels
covariant under all unitary conjugations, Yang et al. express the
diamond distance from the identity channel in terms of the entanglement
fidelity~\cite[arXiv v3, proof of Lemma~2, Eqs.~(B25)--(B28) and the
paragraph that follows]{yrc}. We give the short argument for our decoder.

By Schur's lemma, \(\ket{\Phi}\) spans the common fixed space of all
\(g_B\otimes g_O^*\). The corrected Choi state of the chosen circuit
therefore has \(\ket{\Phi}\) as an eigenvector with eigenvalue
\(F_{d,N}\) by Theorem~\ref{thm:flow}.
Undoing the correction and subtracting \(F_{d,N}\) times the ideal
Choi projector leaves a positive semidefinite operator with marginal
\((1-F_{d,N})I_B/d\). For \(F_{d,N}<1\), dividing by \(1-F_{d,N}\)
gives the Choi state of a channel. Convexity then bounds the diamond
distance by \(1-F_{d,N}\). If \(F_{d,N}=1\) the channels coincide.

\section{A clean transposition circuit}\label{sec:upper}

By Corollary~\ref{cor:clean}(b), it suffices to place all terminal
weight on a rectangular left diagram \((b^d)\). Its only addable box
lies in the top row. To move the weight there from the bottom row,
we spread it uniformly in \(\mathcal O(\log d)\) sweeps and then reflect the flow.

\subsection{Lines, blocks and sweeps}\label{sec:twocolumns}\label{sec:sweep-geometry}

Counting from the bottom, we call row \(d+1-r\) \emph{line} \(r\).
A node lies on this line if its mark does. On each layer
the weight of a line is the sum of the weights of its nodes.

For each occupied left diagram \(\lambda\) before a query, we
use just one block. Its two boxes are the next boxes in the first
two unfinished columns, where an empty column counts as unfinished.
The input mark is one of these boxes. The query adds one box to
the left diagram and marks the other. We group the blocks into
\emph{sweeps} numbered from zero by the number of full columns
in \(\lambda\), which equals the bottom row length \(\lambda_d\).

Within a sweep we label each block by the numbers \((x,y)\) of
vacancies in these two columns. The remaining columns are
empty, so the column lengths and box coordinates are
\[
  \underbrace{d,\ldots,d}_{\lambda_d\ \mathrm{columns}},\quad
  d-x,\quad d-y,\qquad 1\le x\le y\le d ,
\]
\[
 X=(d-x+1,\lambda_d+1),\qquad Y=(d-y+1,\lambda_d+2).
\]
Thus \(x\) and \(y\) are also the line numbers of \(X\) and
\(Y\), counted from the bottom.
For instance, when \(d=3\), the left diagram \((2,1,1)\) has
column lengths \(3,1,0\), placing it at block \((2,3)\) of sweep 1.

The paths of block \((x,y)\) go from \(\lambda\)
to \(\lambda+X+Y\).
For \(x=y\) the boxes lie in one row. The single path moves the mark from \(X\) to \(Y\)
without changing its weight. We call this block a \emph{turn}.
For \(x<y\), both orders are possible, giving a crossing with
\(\delta=\cont(Y)-\cont(X)=y-x+1\).

At any crossing the lower box lies at least one column to the left
of the upper box. For fixed lines \(x<y\), adjacent columns therefore
minimize \(\delta\) and maximize the sharp bound \(1/\delta\) on
the absolute net transfer per unit of incoming weight
(see the calculation after \eqref{eq:gram-pair}).

\begin{localfigure}
\centering
\begin{tikzpicture}[font=\small,>=Stealth,
  crossblock/.style={draw=sea,fill=sea!7,text=sea,rounded corners=1pt},
  turnblock/.style={draw=copper,fill=copper!7,text=copper,rounded corners=6pt},
  block/.style={line width=.65pt,minimum width=1.10cm,minimum height=.56cm,
                inner sep=1.4pt},
  wire/.style={draw=ink,->,line width=.75pt,>={Stealth[length=1.55mm,width=1.35mm]}},
  emphline/.style={wire,line width=1.5pt,>={Stealth[length=1.90mm,width=1.70mm]}},
  port/.style={text=ink,inner sep=1.5pt},
  head/.style={text=ink,font=\small\bfseries}]
  \node[head] at (1.97,3.98) {Block \(\boldsymbol{(2,4)}\) for \(\boldsymbol{d=5}\)};
  \node[head] at (5.45,3.98) {Crossing};
  \node[head] at (8.26,3.98) {Turn};
  \node[head] at (12.48,3.98) {One sweep for \(\boldsymbol{d=3}\)};
  \draw[ink!22,thin] (.1,3.64)--(15.9,3.64);
  \draw[ink!18,thin] (3.76,.12)--(3.76,3.43) (9.14,.12)--(9.14,3.43) (6.875,.12)--(6.875,3.43);
  \begin{scope}[shift={(.32,3.39)},x=.52cm,y=-.52cm]
    \foreach \row/\len in {0/4,1/3,2/3,3/2,4/2}
      \foreach \col in {1,...,\len}
        \draw[box] (\col-1,\row) rectangle ++(1,1);
    \foreach \col/\row in {2/4,3/2,3/3,3/4}
      \draw[ghost] (\col,\row) rectangle ++(1,1);
    \markedcell{mark=sea}{(2,3)}{1}{\(X\)}
    \markedcell{mark=sea}{(3,1)}{1}{\(Y\)}
    \foreach \r in {1,...,5}
      \node[port,right,font=\footnotesize] at (4.13,5.5-\r) {Line \r};
    \node[port,below,font=\footnotesize] at (2.5,5.08) {\(x\)};
    \node[port,below,font=\footnotesize] at (3.5,5.08) {\(y\)};
  \end{scope}
  \node[block,crossblock,minimum height=.73cm] (cross) at (5.45,1.73) {\((x,y)\)};
  \draw[wire] (5.45,3.00) node[port,above] {\(X\)} -- (cross.north);
  \draw[wire] (6.34,1.73) node[port,right] {\(Y\)} -- (cross.east);
  \draw[wire] (cross.south) -- (5.45,.46) node[port,below] {\(X\)};
  \draw[wire] (cross.west) -- (4.42,1.73) node[port,left] {\(Y\)};
  \node[block,turnblock,minimum height=.73cm] (turn) at (8.26,1.73) {\((x,x)\)};
  \draw[wire] (8.26,3.00) node[port,above] {\(X\)} -- (turn.north);
  \draw[wire] (turn.west) -- (7.41,1.73) node[port,left] {\(Y\)};
  \begin{scope}[shift={(9.38,-.66)},x=1.85cm,y=1.06cm]
    \foreach \r in {1,2,3}{
      \node[port,above] at (\r,3.58) {\(\r\)};
      \node[port,left] at (.31,\r) {\(\r\)};
    }
    \foreach \x/\y in {1/1,1/2,1/3,2/2,2/3,3/3}{
      \ifnum\x=\y \def\sty{turnblock}\else\def\sty{crossblock}\fi
      \node[block,\sty] (t\x\y) at (\x,\y) {\((\x,\y)\)};
    }
    \foreach \p/\q in {13/12,12/11,33/23,23/13}
      \draw[wire] (t\p)--(t\q);
    \foreach \r in {1,3}{
      \draw[wire] (\r,3.58)--(t\r3);
      \draw[wire] (t1\r)--(.31,\r);
    }
    \draw[emphline] (2,3.58)--(t23);
    \draw[emphline] (t23)--(t22);
    \draw[emphline] (t22)--(t12);
    \draw[emphline] (t12)--(.31,2);
  \end{scope}
\end{tikzpicture}
\caption{Crossings and turns in one sweep. On the left,
\(\lambda=(4,3,3,2,2)\) has two full columns. The next two columns
have \(x=2\) and \(y=4\) vacancies, counting the dashed boxes
\(X,Y\) on lines \(x,y\), respectively. The middle panels label
each arrow by its mark. On the right, \(x\) increases to the right
and \(y\) upwards. The numbers above and to the left
label the lines at entry and exit. The bold arrows trace line 2 from
\((2,3)\) through the turn at \((2,2)\) to \((1,2)\).
}
\label{fig:sweep}
\end{localfigure}

In Fig.~\ref{fig:sweep}, arrows between blocks represent nodes of the flow,
so a line is a chain of arrows.
At the crossing \((x,y)\), line \(x\) enters from above with mark
\(X\) and line \(y\) from the right with mark \(Y\). The first output
of \eqref{eq:rotation} marks \(X\) and adds \(Y\) to \(\lambda\),
so it continues down line \(x\) to \((x,y-1)\). The second marks
\(Y\) and adds \(X\), so it continues left along line \(y\) to
\((x-1,y)\) if \(x>1\). Along either line the mark stays in the
same row, but interference can transfer weight between the lines.

In a \emph{full sweep}, which uses all blocks \(1\le x\le y\le d\), line \(r\) enters at \((r,d)\), runs down to the turn
\((r,r)\), then runs left to its exit at \((1,r)\). It meets lines
\(d,\ldots,r+1\) on the way down and lines \(r-1,\ldots,1\) on the
way left. Thus each line passes through \(d\) blocks, meeting every
other line once. Its mark is \(X\) on the downward segment
and \(Y\) on the leftward segment.

At \((1,r)\) the leftward output adds \(X\), completing a column.
The column with \(r\) vacancies becomes the first unfinished
column, and the next column is empty. The output mark
\(Y=(d-r+1,\lambda_d+2)\) is precisely the box called \(X\) at
\((r,d)\) in the next sweep. Thus the exit and entrance
of line \(r\) agree in both the left diagram and the mark.
Writing the sweep index first, we obtain the \emph{link}
\begin{equation}\label{eq:sweep-link}
  (\lambda_d,1,r)\ \longrightarrow\ (\lambda_d+1,r,d).
\end{equation}

We call the weight entering \((r,d)\) from above the
\emph{entrance weight} of line \(r\), and the weight leaving
\((1,r)\) to the left its \emph{exit weight}. By \eqref{eq:sweep-link},
the exit weights of one sweep are the entrance weights of the next.
Different lines exit at different queries, yet their exit weights
sum to one because each block conserves weight and all internal
arrows cancel in the sum over a sweep.

Each occupied nonterminal node sends all its weight to the single
block chosen for its left diagram. At query 2 in Fig.~\ref{fig:routes},
we add \((2,2)\) to the common total diagram for the entire \(8/9\)
share and \((1,3)\) for the remaining \(1/9\).

The number of full columns identifies the sweep, whereas the
total number of boxes determines the query. Since
\(|\lambda|=(\lambda_d+2)d-x-y=d-1+c\), the block acts at query
\begin{equation}\label{eq:sweep-time}
  c+1=(\lambda_d+1)d-x-y+2 .
\end{equation}

Continuing the optimal two-query flow in Fig.~\ref{fig:routes}
without decoding brings two outputs together at the crossing
\((2,3)\) of sweep 1 (Fig.~\ref{fig:link}). The remaining weight
\(12/18\) enters the turn \((1,1)\) of sweep 0.

\begin{localfigure}
\centering
\begin{tikzpicture}[x=1cm,y=1cm,text=ink,font=\small,>=Stealth]
\path[use as bounding box](0,-4.29) rectangle (16.2,.35);
\node[top] at (1.91,.1){Query 2};
\node[top] at (8.46,.1){Shared left diagram \((2,1,1)\)};
\node[top] at (14.14,.1){Query 3};
\draw[ink!23,thin](.04,-.23)--(16.24,-.23);
\foreach \yy/\nn/\q/\col/\lab/\pair/\tag/\wt in {
-1.22/0/0/sea/{Crossing}/{1,2}/{Y=(2,2)}/{4},
-3.23/1/1/copper/{Turn}/{3,3}/{Y=(1,3)}/{2}}{
 \node[lbl,anchor=west] at (0,\yy+.31){Sweep \(\nn\)};
 \node[text=\col,anchor=west] at (0,\yy-.2){\lab\ \((\pair)\)};
 \begin{scope}[shift={(2.89,\yy+.66)},x=.44cm,y=-.44cm]
 \foreach \r in {1,2}{\draw[box] (0,\r-1) rectangle ++(1,1);}
 \ifnum\nn=0
  \draw[box] (1,0) rectangle ++(1,1);
  \draw[ghost] (1,1) rectangle ++(1,1); \draw[ghost] (1,2) rectangle ++(1,1);
  \markedcell{mark=sea,fill=white}{(0,2)}{1}{\scriptsize\(X\)}
 \else
  \draw[box] (0,2) rectangle ++(1,1);
  \foreach \r in {1,2}{\draw[ghost] (1,\r) rectangle ++(1,1);}
  \foreach \r in {0,1,2}{\draw[ghost] (2,\r) rectangle ++(1,1);}
  \markedcell{mark=copper}{(1,0)}{1}{\scriptsize\(X\)}
 \fi
 \end{scope}
 \draw[link] (4.43,\yy)--node[above,lbl]{Add to \(\lambda\)}node[below,lbl]{\(\ifnum\nn=0(3,1)\else(1,2)\fi\)}(6.68,\yy);
 \begin{scope}[shift={(7.02,\yy+.66)},x=.44cm,y=-.44cm]
 \foreach \r in {1,2,3}{\draw[box] (0,\r-1) rectangle ++(1,1);}
 \draw[box] (1,0) rectangle ++(1,1);
 \ifnum\nn=0
  \draw[fill=sea!22,draw=sea] (0,2) rectangle ++(1,1);
  \markedcell{mark=sea}{(1,1)}{1}{\scriptsize\(\bullet\)}
  \draw[ghost] (1,2) rectangle ++(1,1);
  \foreach \r in {1,2,3}{\draw[ghost] (2,\r-1) rectangle ++(1,1);}
 \else
  \foreach \r in {1,2}{\foreach \k in {1,2}{\draw[ghost] (\k,\r) rectangle ++(1,1);}}
  \draw[fill=copper!20,draw=copper] (1,0) rectangle ++(1,1);
  \markedcell{mark=copper}{(2,0)}{1}{\scriptsize\(\bullet\)}
 \fi
 \end{scope}
 \node[anchor=west,text=\col] at (8.6,\yy+.2){\(\tag\)};
 \node[anchor=west,text=ink] at (8.6,\yy-.28){\(\wt/18\)};
}
\draw[ink!15] (0,-2.23)--(10.85,-2.23);
\node[draw=sea,fill=sea!6,line width=.7pt,rounded corners=1.3pt,minimum height=.83cm,minimum width=1.27cm,inner sep=1pt] (cross) at (13.68,-2.23){\((2,3)\)};
\draw[sea,line width=1pt,->] (11.02,-1.22)--(13.68,-1.22)--(cross.north);
\node[text=sea] at (12.38,-.9){\(X=(2,2)\)};
\draw[copper,line width=1pt,->,rounded corners=2pt](11.02,-3.23)--(15.61,-3.23)--(15.61,-2.23)--(cross.east);
\node[text=copper] at (14.13,-3.6){\(Y=(1,3)\)};
\node[lbl] at (15.12,-1.23){Sweep 1};
\end{tikzpicture}
\caption{Two routes into the crossing \((2,3)\) at query 3.
The upper route completes column 1 and enters sweep 1,
where the output \(Y=(2,2)\) becomes the input \(X=(2,2)\)
with weight \(4/18\). The lower route stays in sweep 1 and
supplies the other input \(Y=(1,3)\) with weight \(2/18\).
Both marks and dotted boxes count as vacancies of the left diagram.
}
\label{fig:link}
\end{localfigure}

By \eqref{eq:sweep-time}, every step along a line advances by one
query, including the link \eqref{eq:sweep-link}. A full sweep spans
\(2d-1\) query slots, from \((d,d)\) to \((1,1)\), yet corresponding
blocks in consecutive sweeps are only \(d\) queries apart.
Thus blocks from consecutive sweeps can share a query, as at
query 2 in Fig.~\ref{fig:link}. Within a sweep, blocks with the
same \(x+y\) also share a query, as \((1,3)\) and \((2,2)\) do at
query 4 in Fig.~\ref{fig:timeline}. In both cases the blocks have distinct left diagrams, so
Lemma~\ref{lem:synthesis} lets us prepare the common port
conditionally on the left diagram and query \(U\) just once.

\subsection{Spreading the weight}\label{sec:sweep-distribution}

By \eqref{eq:start}, all the weight enters sweep 0 on line 1 at
\((1,d)\). Each step either stays on line 1 or leaves the sweep.
No weight reaches any block with \(x>1\), so we omit them.
Indeed, by \eqref{eq:sweep-time} the entrance \((r,d)\) for
\(r>1\) would act at query \(2-r\le0\), before the first query.

At each crossing \((1,y)\) of this sweep the right input is
zero. Since \(\delta=y\), the first column of \eqref{eq:rotation}
sends a fraction \(1/y^2\) of the incoming weight to the exit of
line \(y\) and the rest down line 1.
When the weight reaches \((1,r)\), all lines above \(r\)
have already left. The weight still on line 1 therefore equals
the total exit weight of lines \(1,\ldots,r\), namely
\begin{equation}\label{eq:sweepproduct}
  \prod_{y=r+1}^{d}\left(1-\frac{1}{y^2}\right)
  =\frac{r(d+1)}{d(r+1)}=\frac{1+1/d}{1+1/r}.
\end{equation}
Taking differences gives the exit weight \((d+1)/[d\,r(r+1)]\)
on line \(r\). For \(d=3\), lines \(1,2,3\) leave sweep 0 with
weights \(2/3,2/9,1/9\) at queries \(3,2,1\), respectively.

\begin{localfigure}
\centering
\begin{tikzpicture}[x=1.48cm,y=1.32cm,font=\small,>=Stealth,
  crossblock/.style={draw=sea,fill=sea!7,text=sea,rounded corners=1pt},
  turnblock/.style={draw=copper,fill=copper!7,text=copper,rounded corners=6pt},
  block/.style={line width=.65pt,align=center,minimum width=.97cm,
    minimum height=.87cm,inner xsep=.8pt,inner ysep=1.3pt,font=\fontsize{8.2}{9.4}\selectfont},
  wire/.style={draw=ink,->,line width=.7pt,>={Stealth[length=1.38mm,width=1.25mm]}},
  nextwire/.style={wire,draw=ink!80,dash pattern=on 3.2pt off 1.7pt},
  joinwire/.style={wire,draw=copper,line width=1.34pt,rounded corners=3.5pt,
     >={Stealth[length=1.9mm,width=1.64mm]}},
  wt/.style={font=\scriptsize\bfseries,text=ink,inner sep=.65pt,fill=white},
  joinwt/.style={wt,circle,minimum size=4.1mm,fill=copper,text=white,draw=white,line width=.6pt},
  keytext/.style={font=\footnotesize,text=ink,anchor=west,inner sep=1.2pt}]
  \node[ink,font=\footnotesize\bfseries] at (-.69,.74) {Query};
  \foreach \s in {1,...,10}
    \node[ink,font=\footnotesize\bfseries] at (\s-1,.74) {\s};
  \draw[ink!28,thin] (-1.12,.52)--(9.82,.52);
  \foreach \s in {1,...,9}
    \draw[ink!12,thin] (\s-.5,.52)--(\s-.5,-6.16);
  \foreach \v in {-.73,-2.84,-4.95}
    \draw[ink!15,thin] (-1.12,\v)--(9.82,\v);
  \node[ink,font=\footnotesize] at (-.94,.32) {\(\lambda_d\)};
  \foreach \r/\v in {0/0,1/-1.65,2/-4.03,3/-5.68}
    \node[ink,font=\footnotesize\bfseries] at (-.94,\v) {\r};
  \foreach \id/\pos/\v/\x/\y/\shape in {
    a1/0/0/1/3/{1,1,0},a2/1/0/1/2/{2,1,0},a3/2/0/1/1/{2,2,0},
    b1/1/-1.65/3/3/{1,1,1},b2/2/-1.65/2/3/{2,1,1},
    b3/3/-1.14/1/3/{2,2,1},b6/3/-2.16/2/2/{3,1,1},
    b4/4/-1.65/1/2/{3,2,1},b5/5/-1.65/1/1/{3,3,1},
    c1/4/-4.03/3/3/{2,2,2},c2/5/-4.03/2/3/{3,2,2},
    c3/6/-4.54/1/3/{3,3,2},c6/6/-3.52/2/2/{4,2,2},
    c4/7/-4.03/1/2/{4,3,2},c5/8/-4.03/1/1/{4,4,2},
    d1/7/-5.68/3/3/{3,3,3},d2/8/-5.68/2/3/{4,3,3},d3/9/-5.68/1/3/{4,4,3}}{
      \ifnum\x=\y \def\sty{turnblock}\else\def\sty{crossblock}\fi
      \node[block,\sty] (\id) at (\pos,\v)
        {\((\x,\y)\)\\[-2pt]\color{ink}\((\shape)\)};
  }
  \foreach \id in {b3,c3}
    \draw[ink,thin,rounded corners=2pt] ($(\id.south west)+(-1.4pt,-1.4pt)$)
      rectangle ($(\id.north east)+(1.4pt,1.4pt)$);
  \draw[wire] (-.77,0)--node[wt,above=1pt] {18} (a1.west);
  \draw[wire] (d3.east)--node[wt,above=1pt] {18} (9.8,-5.68);
  \foreach \p/\q/\w in {a1/a2/16,a2/a3/12,b1/b2/2,b4/b5/6,c1/c2/6,c4/c5/2,d1/d2/12,d2/d3/16}
    \draw[wire] (\p.east)--node[wt,above=1pt] {\w} (\q.west);
  \foreach \p/\q/\w in {a1/b1/2,a2/b2/4,a3/b3/12,c3/d1/12,c4/d2/4,c5/d3/2}
    \draw[nextwire,shorten >=.8pt,shorten <=.8pt]
      (\p.south east) .. controls +(.24,-.25) and +(-.24,.25) ..
      node[wt,left=1.3pt]{\w} (\q.north west);
  \draw[joinwire,shorten <=1.8pt] (b3.south east)--(3.5,-1.83)--(3.5,-3.33)--(c1.north west);
  \draw[joinwire] (b4.south east)--(4.5,-2.35)--(4.5,-3.33)--(c2.north west);
  \draw[joinwire,shorten >=1.8pt] (b5.south east)--(5.5,-2.35)--(5.5,-3.85)--(c3.north west);
  \foreach \pos/\r in {3.5/3,4.5/2,5.5/1}{
    \node[joinwt] at (\pos,-2.84) {6};
    \node[font=\scriptsize,text=copper,fill=white,inner sep=1.4pt,left=7pt] at (\pos,-2.84) {Line \r};
  }
  \draw[wire,shorten >=1.6pt] ($(b2.east)+(0,4pt)$)--node[wt,above=2.6pt,xshift=-5pt]{3} (b3.west);
  \draw[wire,shorten <=1.6pt] (b3.east)--node[wt,above=2.6pt,xshift=5pt]{9} ($(b4.west)+(0,4pt)$);
  \draw[wire] ($(b2.east)+(0,-4pt)$)--node[wt,below=2.7pt,xshift=-5pt]{3} (b6.west);
  \draw[wire,preaction={draw=white,line width=3.4pt,-}] (b6.east)--node[wt,below=2.7pt,xshift=5pt]{3} ($(b4.west)+(0,-4pt)$);
  \draw[wire,shorten >=1.6pt] ($(c2.east)+(0,-4pt)$)--node[wt,below=2.6pt,xshift=-5pt]{9} (c3.west);
  \draw[wire,shorten <=1.6pt] (c3.east)--node[wt,below=2.6pt,xshift=5pt]{3} ($(c4.west)+(0,-4pt)$);
  \draw[wire,preaction={draw=white,line width=3.4pt,-}] ($(c2.east)+(0,4pt)$)--node[wt,above=2.7pt,xshift=-5pt]{3} (c6.west);
  \draw[wire] (c6.east)--node[wt,above=2.7pt,xshift=5pt]{3} ($(c4.west)+(0,4pt)$);
  \fill[white] (4.44,.38) rectangle (9.74,-.46);
  \node[block,crossblock] at (5.04,-.04) {\((x,y)\)\\[-2pt]\color{ink}\(\lambda\)};
  \node[keytext] at (5.53,.11) {Vacancies in the two columns};
  \node[keytext] at (5.53,-.20) {Left diagram before the query};
  \fill[white] (-.43,-5.23) rectangle (4.68,-6.09);
  \draw[wire] (-.25,-5.40)--(.42,-5.40);
  \draw[nextwire] (-.25,-5.70)--(.42,-5.70);
  \draw[joinwire] (-.25,-6.00)--(.42,-6.00);
  \node[keytext] at (.55,-5.40) {Same sweep};
  \node[keytext] at (.55,-5.70) {Sweeps \(0\to1\) or \(2\to3\)};
  \node[keytext] at (.55,-6.00) {Sweeps \(1\to2\)};
  \draw[ink!25,thin] (2.99,-5.36)--(2.99,-6.04);
  \node[keytext] at (3.16,-5.52) {Weight unit \(1/18\)};
  \node[keytext,text=copper] at (3.16,-5.88) {\(6/18=1/3\)};
\end{tikzpicture}
\caption{The two-column construction for \(d=3\) in ten queries.
Each horizontal band represents one sweep \(\lambda_d\), and each vertical strip
one query. Arrow labels give nonzero weights in units of \(1/18\).
The three middle links (bold) carry equal weights into sweep 2 at different queries.
The double frames mark a reflected pair at queries 4 and 7
(Section~\ref{sec:sweep-reflection}).
}
\label{fig:timeline}
\end{localfigure}

All lines now carry weight. When two of them meet, we can adjust
the relative phase of their inputs to control how much weight they
exchange. To decide how much to transfer, consider \emph{cut} \(r\), which
separates lines \(1,\ldots,r\) from those above. A transfer
from line \(x\) to line \(y>x\) crosses every
cut \(x\le r<y\).
For each cut, the net upward transfer must equal the drop in total
weight below it from entrance to exit.
To satisfy all these constraints at once, we look for a property
shared by the exit distribution of sweep 0 and the uniform target.

At the exits of sweep 0 the
mean weight below the cut is \((d+1)/[d(r+1)]\), and the mean
above it is \(1/[d(r+1)]\). Their ratio is \(d+1\), whereas
for the uniform distribution it is one. In both distributions the
ratio is independent of the cut. Preserving this property lets us use the same transfer rule for every cut
(Section~\ref{sec:sweep-proof}).

To include both distributions in one family, we set the common
ratio to \(1+d/u\) for \(u>0\). Along the entrance or exit
boundary of a sweep, let \(P_u(r)\) be the total weight on lines
\(1,\ldots,r\). We require
\begin{equation}\label{eq:meanratio}
  \frac{P_u(r)}{r}=\left(1+\frac{d}{u}\right)
       \frac{1-P_u(r)}{d-r},\qquad 1\le r<d .
\end{equation}
Solving for \(P_u(r)\) and taking differences gives the weight
\(\Delta P_u(r)\) on line \(r\). With \(P_u(0)=0\), the formulas are
\begin{equation}\label{eq:sweep-family}
  P_u(r)=\frac{r(d+u)}{d(r+u)},\qquad
  \Delta P_u(r)=P_u(r)-P_u(r-1),\qquad 1\le r\le d .
\end{equation}
At the two endpoints we set \(P_0(r)=1\) and \(P_\infty(r)=r/d\)
for \(1\le r\le d\), keeping \(P_u(0)=0\).
Thus \(\Delta P_0\) puts all the weight on line 1, while
\(\Delta P_\infty\) gives every line weight \(1/d\).
At \(u=1\) we recover the exit weights of sweep 0. As \(u\) grows,
\(P_u(r)\) decreases to \(r/d\) for \(r<d\). For \(1\ll u\ll d\),
the first \(\lfloor u\rfloor\) lines carry about half the weight,
since \(P_u(\lfloor u\rfloor)\simeq 1/2\).
The next lemma, proved in Section~\ref{sec:sweep-proof}, gives
an update rule for \(u\).

\begin{lemma}[One sweep]\label{lem:sweep}
Let \(C=3+2\sqrt2\). For every \(d\ge2\) and \(0\le u<\infty\), one sweep
with entrance weights \(\Delta P_u\) can produce exit weights \(\Delta P_{1+Cu}\).
If \(u\ge(d-1)/(C-1)\), it can instead give weight \(1/d\) to
every exit. In either case the local block rules hold throughout
the sweep and adjacent blocks agree on the weights of their shared
nodes. For \(u=0\) only blocks with \(x=1\) are needed.
\end{lemma}

For \(d=100\), sweep 0 gives \(u=1\). The next two sweeps raise
\(u\) to about \(6.83\) and then \(40.80\). Since the latter exceeds
\(99/(C-1)\approx20.50\), sweep 3 can make the weights uniform.

\subsection{Reflection and the query count}\label{sec:sweep-reflection}

\paragraph{The first half.}
By \eqref{eq:sweep-link}, the exit distribution of one sweep
is the entrance distribution of the next. Starting from \(\Delta P_0\),
we iterate the update \(u\mapsto 1+Cu\) of Lemma~\ref{lem:sweep}
\(\lceil\log_C d\rceil\) times. The next sweep starts with
\[
  u=\sum_{j=0}^{\lceil\log_C d\rceil-1} C^j
    =\frac{C^{\lceil\log_C d\rceil}-1}{C-1}\ge\frac{d-1}{C-1}.
\]
The second part of Lemma~\ref{lem:sweep} now gives exactly \(1/d\)
at every exit of this sweep.
We have used \(\lceil\log_C d\rceil+1\) sweeps and will use as many
again to collect the weight. Each sweep completes one column, so
the terminal rectangle has width \(b=2\lceil\log_C d\rceil+2\).

\paragraph{The second half.}
Reversing the flow alone would return all the weight to
line 1. To collect it on line \(d\), we also exchange lines \(r\)
and \(d+1-r\). We reverse only the flow.
Every query is still a forward query to \(U\). In the coordinates of
\eqref{eq:sweep-link} we map each block of the first half to
a block of the second half by the reflection
\begin{equation}\label{eq:sweep-reflection}
  (\lambda_d,x,y)\ \longmapsto\
  (b-1-\lambda_d,d+1-y,d+1-x).
\end{equation}
Equivalently, take the complement of \(\lambda+X+Y\) in a
rectangle with \(d\) rows and \(b+1\) columns and rotate it by
\(180^\circ\). This gives the reflected left diagram, since the
two columns of lengths \(d-x+1,d-y+1\) become columns of lengths
\(y-1,x-1\). The extra column accommodates the mark beyond
the terminal rectangle. As we read the first half backwards,
\(\lambda+X+Y\) loses one box per step, so its rotated complement
gains one. R.~Chen et al.\ use rectangular complementation
to reverse feasible paths for clean inversion~\cite[Supplemental Material, Proposition~E.1]{reset}.
For transposition we must check that \eqref{eq:sweep-reflection}
preserves the local rule and that the two halves agree on their shared nodes.

The map sends every turn to a turn and preserves
\(\delta=y-x+1\) at each crossing. Reversing the arrows
interchanges downward and leftward steps. At a crossing, this
means feeding the leftward output from above and the downward
output from the right. The same rotation returns the original
inputs in reverse order, since the Pauli matrix \(\sigma_x\)
exchanges the two path indices and satisfies
\[
  \sigma_x=\begin{pmatrix}0&1\\1&0\end{pmatrix},\qquad \sigma_x S_\delta^{-1}\sigma_x=S_\delta .
\]

In units of \(1/18\), the double-framed crossing at query 4
in Fig.~\ref{fig:timeline} takes the weights \((12,3)\) to
\((9,6)\), and its reflection at query 7 takes \((6,9)\) to \((3,12)\).

The query numbers of a block and its reflection sum to
\((b-1)d+2\) by \eqref{eq:sweep-time} and
\eqref{eq:sweep-reflection}. Thus every reflected arrow still
advances by one query. The flow is specified in advance, so a
reflected block may even act before its partner. For example,
in Fig.~\ref{fig:timeline} the turn \((3,3)\) at
query 5 reflects \((1,1)\) at query 6.

\paragraph{Joining the halves.}
The exit \((1,r)\) maps to the entrance \((d+1-r,d)\), so reversing
a link yields another link of the form \eqref{eq:sweep-link} on
line \(d+1-r\). The middle links (bold in Fig.~\ref{fig:timeline})
require a separate check. Each joins line \(r\) of sweep \(b/2-1\)
to the same line of sweep \(b/2\).
The link supplies the exit weight of line \(r\), while the reflected
block requires that of line \(d+1-r\). By \eqref{eq:balance} and
Lemma~\ref{lem:synthesis}, only the weights need to match.
Thus to join a sequence of sweeps to its own reflection, any
exit distribution symmetric under \(r\mapsto d+1-r\) suffices.
Here both weights equal \(1/d\).

The catalytic qutrit circuit uses a related symmetry to start
decoding. A known unitary flips its encoding at the midpoint
by exchanging two representation actions while fixing the
seed~\cite[Proposition~S2.12]{qutrit}. Here equality of the paired
weights suffices to join the halves by known gates at different
query times.

\paragraph{The last sweep.}
Sweep 0 uses only \(x=1\), so its reflection, sweep \(b-1\),
uses only \(y=d\). Each crossing of sweep 0 has zero right input,
so its reflection has zero downward output. Starting at the turn
\((d,d)\), line \(d\) therefore collects the full weight of each
successive input from above. In particular, the last crossing
\((1,d)\) reflects the very first query. Its input amplitudes
equal the first query's output amplitudes in reverse order, giving
\[
 S_d\begin{pmatrix}1/d\\ \sqrt{d^2-1}/d\end{pmatrix}
 =\begin{pmatrix}0\\1\end{pmatrix}.
\]

The downward amplitude cancels. The surviving output fills column \(b\) and marks the top
box \((1,b+1)\) of the next column. All the weight is now on
the rectangle \((b^d)\), so Corollary~\ref{cor:clean}(b)
gives a clean circuit. Since the left diagram starts with \(d-1\)
boxes and gains one per query, the count is
\begin{equation}\label{eq:clean-upper}
  T_d^{\cl}\le bd-(d-1)\mathrel{=}(b-1)d+1
  =\big(2\lceil\log_C d\rceil+1\big)d+1 .
\end{equation}
This proves the upper bound in Theorem~\ref{thm:main} subject to
Lemma~\ref{lem:sweep}. Using \(\lceil\log_C d\rceil\le\ln d/\ln C+1\)
gives \(T_d^{\cl}\le(2/\ln C)d\ln d+3d+1\).

For \(d=3\), the last query in Fig.~\ref{fig:timeline} completes
the left diagram \((4,4,3)\) to \((4,4,4)\). Section~\ref{sec:finite} proves
that these ten queries are optimal for a clean circuit.

\subsection{Proof of Lemma~\ref{lem:sweep}}\label{sec:sweep-proof}

\begin{proof}
For \(u=0\) the product in \eqref{eq:sweepproduct}
gives \(P_1(r)\) for every \(1\le r\le d\). Now fix
\(0<u<v\le\infty\), with \(1/\infty=0\).
We first choose transfers that balance the weights at every node
and give exit distribution \(\Delta P_v\). We then verify feasibility
at each crossing for the two exits in Lemma~\ref{lem:sweep}, namely
\(v=1+Cu\) and, when \(u\ge(d-1)/(C-1)\), \(v=\infty\).

\smallskip\noindent
\emph{Transfers across a cut.}
Only crossings \((x,y)\) with \(x\le r<y\) can change the total
weight of lines \(1,\ldots,r\). To find transfers that work for all cuts at
once, divide \eqref{eq:meanratio} for \(v\) by the same equation
for \(u\). For every cut \(1\le r<d\) we obtain the same ratio
\[
 \frac{P_v(r)[1-P_u(r)]}{P_u(r)[1-P_v(r)]}
 =\frac{1+d/v}{1+d/u}.
\]
Subtracting this ratio from one and multiplying by
\(P_u(r)[1-P_v(r)]\) gives
\begin{equation}\label{eq:cutidentity}
 P_u(r)-P_v(r)
 =\frac{d(1-u/v)}{d+u}\,P_u(r)[1-P_v(r)].
\end{equation}
The common ratio in \eqref{eq:meanratio} makes the coefficient
on the right independent of \(r\). Expanding \(P_u(r)[1-P_v(r)]\)
gives one term \(\Delta P_u(x)\,\Delta P_v(y)\) for each crossing
\(x\le r<y\). Thus a crossing contributes the same term to every
cut it spans. For the net transfer \(\Delta w\) in \eqref{eq:gram}
from line \(x\) to line \(y\) we therefore set
\begin{equation}\label{eq:sweep-transfer}
 \Delta w(x,y)=\frac{d(1-u/v)}{d+u}\,\Delta P_u(x)\,\Delta P_v(y),
 \qquad 1\le x<y\le d.
\end{equation}
Summing over \(x\le r<y\) recovers the product in
\eqref{eq:cutidentity}, so \(\sum_{x\le r<y}\Delta w(x,y)=P_u(r)-P_v(r)\).
For the uniform target, \(\Delta w(x,y)=\Delta P_u(x)/(d+u)\), so
line \(x\) gives the same amount to every line \(y>x\).

\begin{localfigure}
\centering
\begin{tikzpicture}[text=ink,font=\small,yscale=.925]
\path[use as bounding box] (0,-4.56) rectangle (16.3,.77);
\foreach \xx/\id/\ttl in {.83/3/{Cut 3},6.76/2/{Cut 2},12.58/0/{Cut 3 minus cut 2}}{
 \begin{scope}[shift={(\xx,-3.85)},x=.67cm,y=.67cm]
 \node[top] at (2.5,6.44){\ttl};
 \foreach \k in {1,...,5}{
   \node[lbl] at (\k-.5,5.44){\(\k\)};
   \node[lbl] at (-.39,\k-.5){\(\k\)};
 }
 \node[lbl] at (-.41,5.53){\scriptsize \(y\backslash x\)};
 \foreach \yy in {1,...,5}{
   \foreach \xxi in {1,...,\yy}{
    \draw[ink!22,fill=ink!2] (\xxi-1,\yy-1) rectangle ++(1,1);
    \ifnum\xxi=\yy
      \ifnum\xxi=3
      \draw[ink,line width=.8pt,fill=ink!7] (2,2) rectangle ++(1,1);
      \draw[ink,-{Stealth[length=1.3mm]},line width=.75pt,rounded corners=1pt] (2.5,2.83)--(2.5,2.5)--(2.10,2.5);
      \fi
    \fi
   }
 }
 \foreach \j in {4,5}{
  \foreach \k/\w in {1/6,2/2}{
    \draw[ink!38,fill=ink!11] (\k-1,\j-1) rectangle ++(1,1);
    \ifnum\id=0
     \draw[slate!55,thin] (\k-.75,\j-.75)--(\k-.25,\j-.25) (\k-.75,\j-.25)--(\k-.25,\j-.75);
    \else
     \node[text=ink] at (\k-.5,\j-.5){\(\w\)};
    \fi}
  \ifnum\id=2\else
    \draw[draw=sea,fill=sea!12] (2,\j-1) rectangle ++(1,1) node[midway,sea]{\(\ifnum\id=0+\fi1\)};
  \fi}
 \ifnum\id=3\else
   \foreach \k/\w in {1/6,2/2}{
    \draw[draw=copper,fill=copper!10] (\k-1,2) rectangle ++(1,1) node[midway,copper]{\(\ifnum\id=0-\fi\w\)};}
 \fi
 \ifnum\id=3
   \draw[sea,line width=1.1pt] (0,3) rectangle (3,5);
   \node at (2.5,-.68){\(16+\textcolor{sea}{2}=18\)};
 \fi
 \ifnum\id=2
   \draw[copper,line width=1.1pt] (0,2) rectangle (2,5);
   \node at (2.5,-.68){\(16+\textcolor{copper}{8}=24\)};
 \fi
 \ifnum\id=0
   \node at (2.5,-.68){\(\textcolor{sea}{2}-\textcolor{copper}{8}=-6\)};
 \fi
 \end{scope}
}
\node[ink,font=\Large] at (5.21,-1.72){\(-\)};
\node[ink,font=\Large] at (11.08,-1.72){\(=\)};

\end{tikzpicture}
\caption{Transfers across adjacent cuts for \(d=5\), \(u=1\)
and \(v=\infty\), in units of \(1/60\). Each rectangle selects
the crossings \(x\le r<y\) in \eqref{eq:sweep-transfer}.
Subtracting the two cut sums cancels the four shared cells,
leaving only transfers involving line 3. Line 3 gives away \(1+1\) before the turn
and receives \(2+6\) afterwards. Its weight at the turn is
\(6-1-1=12-6-2=4\) in these units.
}
\label{fig:cuts}
\end{localfigure}

\smallskip\noindent
\emph{Matching the node weights.}
Subtracting the total transfer across cut \(r-1\) from
that across cut \(r\) leaves the crossings \((r,j)\), \(j>r\),
with a plus sign and \((j,r)\), \(j<r\), with a minus sign
(Fig.~\ref{fig:cuts}).
Both outer cuts have zero net transfer, so for \(1\le r\le d\),
\[
 \Delta P_u(r)-\sum_{j=r+1}^d\Delta w(r,j)
 =\Delta P_v(r)-\sum_{j=1}^{r-1}\Delta w(j,r).
\]
The two sides are the weights just before and just after
the turn \((r,r)\), which must agree on this single path. They are positive because
\eqref{eq:sweep-transfer} bounds the sum on the left by
\(\Delta P_u(r)d(1-u/v)/(d+u)<\Delta P_u(r)\).

At a crossing \(x<y\), the diagonal of \(G\) in \eqref{eq:gram-matrix}
records the downward output and the input from the right.
For the first weight, subtract from the entrance weight of
line \(x\) what it has given to lines \(d,\ldots,y\).
For the second, subtract from the exit weight of line \(y\)
what it has yet to receive from lines \(x,\ldots,1\).
Both sums include the current crossing.
\begin{equation}\label{eq:sweep-four}\begin{aligned}
 G_{11}=\Delta P_u(x)-\sum_{j=y}^d\Delta w(x,j)
 &=\Delta P_u(x)\left[1-\frac{d(1-u/v)}{d+u}
           \big(1-P_v(y-1)\big)\right],\\
 G_{22}=\Delta P_v(y)-\sum_{j=1}^x\Delta w(j,y)
 &=\Delta P_v(y)\left[1-\frac{d(1-u/v)}{d+u}P_u(x)\right].
\end{aligned}\end{equation}
Adding \(\Delta w(x,y)\) gives the input from above and the leftward output,
respectively. This removes the current crossing from each sum,
so adjacent blocks assign the same weight to their shared node.

\smallskip\noindent
\emph{Feasibility of each crossing.}
We now check that the required \(G\) is positive semidefinite.
Divide \(G\) by the common positive factor \(d\,\Delta P_u(x)\,\Delta P_v(y)/(d+u)\)
in \eqref{eq:sweep-transfer} and denote the result by \(\widehat G\).
Substituting \eqref{eq:sweep-family} in \eqref{eq:sweep-four} gives
\[
 \widehat G_{11}=(y-1+u)(1+y/v),\qquad
      \widehat G_{22}=(x-1+u)(1+x/v).
\]
For \(\widehat G_{22}\), the second bracket in \eqref{eq:sweep-four} equals \(u(1+x/v)/(x+u)\),
and \(\Delta P_u(x)=u(d+u)/[d(x-1+u)(x+u)]\). The transfer in the
same units is \(1-u/v\). Thus \eqref{eq:gram} fixes the
off-diagonal entry. Substituting \(\delta=y-x+1\) gives
\[
 \widehat G_{12}=
 \frac{(\delta^2-1)(1-u/v)-\widehat G_{11}-\widehat G_{22}}{2\delta}
 =\frac{y-x}{2}\left(1-\frac{u+1}{v}\right)
   -\frac{(x-1+u)(1+y/v)}{\delta}.
\]
For both choices of \(v\) in Lemma~\ref{lem:sweep} we have
\(v\ge u+1\), so the two quantities in this difference are nonnegative.
To bound \(\lvert\widehat G_{12}\rvert\) by
\(\sqrt{\widehat G_{11}\widehat G_{22}}\), it therefore suffices to show that
each is at most this large.
The subtracted term is at most \(\widehat G_{22}\le
\sqrt{\widehat G_{11}\widehat G_{22}}\)
because \(1+y/v\le\delta(1+x/v)\).

For finite \(v\), the first term is \((y-x)(v-u-1)/(2v)\).
Since \(\widehat G_{22}\ge u\) and
\(\widehat G_{11}\ge(y-x)^2/v\), it suffices that
\(0\le v-u-1\le2\sqrt{uv}\). Substituting \(v=1+Cu\) and
dividing by \(u\) gives
\[
  0\le C-1\le2\sqrt{C+1/u}.
\]
This estimate holds for all \(u>0\) if and only if \(0\le C-1\le2\sqrt C\). We take the largest such
\(C=(1+\sqrt2)^2\), for which \((C-1)/2=\sqrt C\).

For \(v=\infty\) the first term is \((y-x)/2\), and
\(\widehat G_{11}=\widehat G_{22}+(y-x)\) with \(\widehat G_{22}=x-1+u\).
Since \(y-x\le d-1\), the hypothesis \(u\ge(d-1)/(C-1)\)
implies \(u\ge(y-x)/(C-1)\).
Using the same identity for \(C\) gives
\[
  \sqrt{\widehat G_{11}\widehat G_{22}}\ge\sqrt{u(u+y-x)}
  \ge\frac{(y-x)\sqrt C}{C-1}=\frac{y-x}{2} .
\]
Thus the construction following \eqref{eq:gram-pair} gives a feasible phase at every crossing
in both cases. These phases can be chosen independently because
adjacent blocks already agree on the weights of their shared nodes.
This proves the lemma and hence the upper bound in Theorem~\ref{thm:main}.
\end{proof}

\subsection{Phases, space and limits of the transfer rule}
\paragraph{Choosing the input phases.}
Consider a feasible transfer in \eqref{eq:sweep-transfer}
at a crossing with \(0<u<v\le\infty\). The Gram matrix pairs the downward output with the right input.
To obtain the relative phase \(\theta\) between the two inputs,
take the amplitude entering from above to be real and
positive and give the amplitude entering from the right the phase \(\theta\). In the first row of \eqref{eq:rotation},
the input weights are \(G_{11}+\Delta w,G_{22}\) and the output
weight is \(G_{11}\). Solving for the cosine gives
\[
 \cos\theta=
 \frac{(\delta^2-1)\Delta w+G_{22}-G_{11}}
 {2\sqrt{(\delta^2-1)(G_{11}+\Delta w)G_{22}}}.
\]

Both input weights are positive, so the denominator is nonzero.
By \eqref{eq:gram}, the squared denominator minus the squared
numerator is \(4\delta^2\det G\ge0\), so the ratio lies in \([-1,1]\). Either sign of \(\theta\) works. The first sweep has zero right
inputs, and \eqref{eq:sweep-reflection} with the reversed
amplitudes fixes the phases in the second half.

For \(d=3\), sweep 1 in Fig.~\ref{fig:timeline} takes \(\Delta P_1\)
to \(\Delta P_\infty\). At query 3 the crossing \((2,3)\) in
Fig.~\ref{fig:link} receives weights \(2/9\) and \(1/9\).
By \eqref{eq:sweep-transfer} it transfers \((2/9)/4=1/18\) from
line 2 to line 3, leaving both outputs with weight \(1/6\).
Substituting \(G_{11}=1/6\), \(G_{22}=1/9\) and \(\delta=2\) gives
\(\cos\theta=1/(2\sqrt6)\), so the downward output has weight
\begin{equation}\label{eq:qutrit-phase}
 \left|\frac{\sqrt3}{2}\frac{\sqrt2}{3}
       -\frac12\frac{e^{\mathrm i\theta}}3\right|^2
 =\frac7{36}-\frac{\sqrt6}{18}\cos\theta=\frac16 .
\end{equation}
The crossings \((1,3)\) and \((1,2)\) each transfer \(1/6\)
from line 1, leaving all three exit weights equal to \(1/3\).

\paragraph{Space for the clean circuit.}\label{sec:space}
With arbitrary known unitaries, the circuit fits in a single
\(d\)-dimensional port and \(4d\) memory qubits. The port holds
the data at both ends, and we reuse the memory after every query.

Each occupied left diagram \(\lambda\) uses a single block
with total diagram \(\nu=\lambda+X+Y\). Thus the pre-query
marginal \(\rho_\lambda\) in \eqref{eq:port} is the tensor product
of \(I_{V_\nu}/d_\nu\) and a rank-one path matrix. Its rank
\(d_\nu\) is the dimension needed for the purifying register
\(\mathcal M_\lambda\) in Lemma~\ref{lem:synthesis}. Apart from
the port \(Q\), we store
\(\bigoplus_\lambda V_\lambda\otimes\mathcal M_\lambda\).

For the block \((x,y)\), remove from both diagrams the first \(\lambda_d\) full
columns, whose contribution to each representation is
\((\det U)^{\lambda_d}=1\). The remaining columns of \(\lambda\)
have lengths \(d-x,d-y\). By the exterior Pieri rule,
the restriction of \(V_\lambda\) to \(\SU(d)\) occurs in \(\bigwedge^{d-x}V\otimes\bigwedge^{d-y}V\).
For \(V_\nu\) both degrees increase by one. Thus
\(d_\lambda\le\binom dx\binom dy\) and
\(d_\nu\le\binom d{x-1}\binom d{y-1}\).
For fixed \(x,y\) and query number, \eqref{eq:sweep-time}
determines the sweep \(\lambda_d\). Summing over all ordered pairs
\(1\le x,y\le d\), including \(x>y\), and using
Vandermonde's identity bounds the memory dimension at each query by
\[
 \sum_{\rm blocks}d_\lambda d_\nu
 \le \left(\sum_{x=1}^{d}\binom dx\binom d{x-1}\right)^2
 =\binom{2d}{d-1}^{\!2}<2^{4d}.
\]
Embed these direct sums in the same memory. After each query,
\eqref{eq:change} regroups the port and memory within their joint
space. For each new diagram \(\mu\), matching the auxiliary Schmidt
vectors as in Lemma~\ref{lem:synthesis} gives an isometry on the
occupied auxiliary subspace. Tensoring with \(I_{V_\mu}\) and
taking the direct sum over \(\mu\) gives a single isometry for all
\(U\). It extends to a unitary on this same port and memory,
as do the initial encoding and the final reset. Counting
the port in qubit equivalents gives at most
\(4d+\lceil\log_2d\rceil\) qubits in total. We do not estimate
the number of elementary gates needed to synthesize the known unitaries.

\paragraph{Limits of the transfer rule.}
Could we use \eqref{eq:sweep-transfer} to make the distribution
uniform in sweep 1 and finish in four sweeps by reflection?
For \(u=1\) and \(v=\infty\), the rescaled Gram matrix defined
after \eqref{eq:sweep-four} has \(\widehat G_{11}=y\) and \(\widehat G_{22}=x\).
The proof of Lemma~\ref{lem:sweep} shows that \(u\ge(y-x)/(C-1)\)
suffices at each crossing \((x,y)\). Here this holds for \(y-x\le4\).
This covers every crossing for \(d\le5\) and all but \((1,6)\)
for \(d=6\). At \((1,6)\) we have
\(\det\widehat G=6-(7/3)^2=5/9>0\), so the transfer still works.
For \(d\ge7\) the crossing \((1,d)\) rules it out, since
\begin{equation}\label{eq:sweep-obstruction}
 \det\widehat G=d-\left[\frac{(d-2)(d+1)}{2d}\right]^2<0
 \qquad(d\ge7).
\end{equation}
The bracket divided by \(\sqrt d\) increases with \(d\) and
exceeds one at \(d=7\). This obstruction applies only to the
prescribed transfers from \(\Delta P_1\) to \(\Delta P_\infty\). The four-sweep
flows for \(7\le d\le18\) in Section~\ref{sec:finite} use
different transfers and have nonuniform exit weights after sweep 1.

The same crossing limits the growth of \(u\) under
\eqref{eq:sweep-transfer} to a factor of at most \(C+o(1)\)
when \(1\ll u\ll d\). Its mixing coefficient \(1/d\) in
\eqref{eq:rotation} is the smallest in the sweep. Let \(u\to\infty\) with
\(u/d\to0\) and \(u<v\le\infty\). At this crossing,
\(\widehat G_{12}\le\sqrt{\widehat G_{11}\widehat G_{22}}\)
gives, after division by \(d\),
\[
 \frac{d-1}{2d}\left(1-\frac{u+1}{v}\right)
 -\frac{u}{d^2}\left(1+\frac d v\right)
 \le
 \sqrt{\left(1+\frac1v\right)
       \left(1+\frac{u-1}{d}\right)
       \left(\frac ud+\frac uv\right)} .
\]
Since \(0\le u/v\le1\), this yields
\((1-u/v)/2\le\sqrt{u/v}+o(1)\), or
\(\sqrt{u/v}\ge\sqrt2-1-o(1)\). Thus the transfers
\eqref{eq:sweep-transfer} require \(v/u\le C+o(1)\)
in this regime, and the update \(v=1+Cu\) attains this limiting
factor. This geometric growth accounts for the \(\lceil\log_C d\rceil\)
updates in our construction.

The construction above uses only two unfinished columns at a
time and prescribes the transfer at each crossing. In
Section~\ref{sec:lower} we drop both restrictions and bound the score of every flow.

\section{Lower bound for general circuits}\label{sec:lower}

The clean circuit in Section~\ref{sec:upper} brings the mark to the
unique box addable to a rectangle of full columns.
A circuit that discards its environment,
however, may distribute the terminal weight over many left diagrams.
For approximate transposition even the conditional distribution of
the mark on each occupied diagram may differ from the branching distribution \(p_\lambda\)
in Corollary~\ref{cor:exact}(a). How far must the mark travel in this
more general setting?

From \((d,1)\) to \(X=(j,k)\) there are \(d-j\) steps up and
\(k-1\) steps to the right. We measure progress by the cube root
of one plus this distance, the \emph{height} of the mark,
\begin{equation}\label{eq:rawheight}
 h(X)=\sqrt[3]{d+\cont(X)}.
\end{equation}
The initial height is one. We will show that a score of at least
\(f\) requires a final mean height of at least \(f\sqrt[3]d\), while
\(N\) queries can raise the mean height to at most \(e^{6N/d}\).

\subsection{High fidelity requires a large mean height}\label{sec:height}

Fix a flow of length \(N\). Its \emph{final mean height} is
\(\sum_{\lambda,X}w_\lambda(X)h(X)\), summed over all nodes on layer
\(N\). To relate it to the score in \eqref{eq:score}, apply weighted
Cauchy--Schwarz on each terminal left diagram \(\lambda\),
\begin{equation}\label{eq:weightedcs}
 \left(\sum_X\sqrt{w_\lambda(X)p_\lambda(X)}\right)^2
 \le
 \left(\sum_X w_\lambda(X)h(X)\right)
 \left(\sum_X\frac{p_\lambda(X)}{h(X)}\right).
\end{equation}
The first factor already includes the weight of \(\lambda\), so
summing it over \(\lambda\) gives the final mean height. To bound
the second factor uniformly, we use the dimension ratios
\(p_\lambda(X)=d_{\lambda+X}/(d\,d_\lambda)\)
for the boxes \(X\) addable to \(\lambda\).

\begin{lemma}[A reciprocal moment]\label{lem:moment}
For every Young diagram \(\lambda\) with at most \(d\) rows,
\[
 \sum_X\frac{p_\lambda(X)}{d+\cont(X)}\le \frac1d.
\]
Equality holds if and only if \(\lambda\) has no full column.
\end{lemma}

\begin{proof}
By \eqref{eq:branch}, the ratios \(d_{\lambda+X}/d_\lambda\)
sum to \(d\). To compute the ratios for \(\mathrm U(d+1)\), append
a zero row to both diagrams in Weyl's dimension formula
\cite[Eq.~(20)]{gbo}. For \(X=(j,\lambda_j+1)\), the two diagrams
differ only in row \(j\). Thus among the new factors only the one
pairing rows \(j\) and \(d+1\) survives cancellation, multiplying
the old ratio by
\[
 \frac{\lambda_j+1+d+1-j}{\lambda_j+d+1-j}
   =1+\frac{1}{d+\cont(X)}.
\]
The new ratios sum to \(d+1\), including a possible contribution
from row \(d+1\). Grinko et al.~\cite[Eqs.~(146)--(148)]{gbo}
likewise single out the box \((d+1,1)\) when summing over addable boxes.
Summing only over the original choices of \(X\)
gives
\[
 d+d\sum_X\frac{p_\lambda(X)}{d+\cont(X)}
 =\sum_X\frac{d_{\lambda+X}}{d_\lambda}
      \left(1+\frac{1}{d+\cont(X)}\right)\le d+1 .
\]
We can compute the omitted term exactly. If \(\lambda_d>0\), adding
a box in row \(d+1\) reduces the numerator of each Weyl factor for
rows \(j,d+1\) from \(\lambda_j+d-j+1\) to \(\lambda_j+d-j\).
The omitted dimension ratio is therefore the product below. If
\(\lambda_d=0\), there is no such box and the product vanishes.
In either case,
\[
 \sum_X\frac{p_\lambda(X)}{d+\cont(X)}
 =\frac1d\left(1-\prod_{j=1}^d
     \frac{\lambda_j+d-j}{\lambda_j+d-j+1}\right).
\]
The product is positive exactly when \(\lambda_d>0\), proving the
equality condition. An equivalent product formula appears in
Yoshida et al.~\cite[Eqs.~(324)--(325)]{ysmIso}. It also follows
from the second identity in R.~Chen et al.~\cite[Eq.~(B.9)]{reset}
at \(z=-d\).
\end{proof}

Tracking \(h(X)^3=d+\cont(X)\) gives only a linear bound.
Replacing \(h(X)\) by \(h(X)^3\) in \eqref{eq:weightedcs} and applying
Lemma~\ref{lem:moment} gives a final mean of at least \(fd\) for
score \(f\). At a crossing the mean changes by \(\delta\Delta w\),
at most the block's input weight by the bound after \eqref{eq:gram}.
On a single path the content changes by \(+1\) within a row and by
\(-1\) within a column. Since the input weights sum to one, the mean
starts at one and increases by at most one per query, giving \(N\ge fd-1\).

For the logarithmic bound we keep \(h(X)\) in \eqref{eq:weightedcs}.
By concavity of the cube root and Lemma~\ref{lem:moment},
\begin{equation}\label{eq:targetmoment}
 \sum_X\frac{p_\lambda(X)}{h(X)}
 \le \sqrt[3]{\sum_X\frac{p_\lambda(X)}{h(X)^3}}
 \le \frac1{\sqrt[3]d}.
\end{equation}
Substituting into \eqref{eq:weightedcs} and summing over \(\lambda\)
shows that a score of at least \(f\) requires a final mean height
of at least \(f\sqrt[3]d\).

\subsection{A potential that compensates for interference}\label{sec:admissible}

To bound the final mean height from above, we seek a potential
whose mean starts at one and never increases. If after \(c\) queries
the potential at each node is still at least \(e^{-6c/d}\) times
the height, the mean height after \(N\) queries is at most
\(e^{6N/d}\). For multi-copy qubit inversion, the mean-height argument
\cite[Lemma~B.1]{chen} bounds from below the increase in the mean
of a corrected height. Here we must control how much interference
can raise the mean height in a single query.

At a crossing with only one occupied input, a fraction \(1/\delta^2\)
of the weight changes marks. With two coherent inputs, the eigenvalue
calculation following \eqref{eq:gram} shows that a net fraction
\(1/\delta\) can move in either direction. For inversion the corresponding
change in mean content is always nonnegative~\cite[Supplemental Material, Eq.~(3.1)]{reset}.

To offset the gain in height when weight moves to \(Y\), we let the
potential fall as the total diagram grows. The two inputs have different total diagrams,
\(\lambda+X\) and \(\lambda+Y\), but both outputs have the same
total diagram \(\lambda+X+Y\). We can therefore separate the effect
of adding a box, which lowers the potential or leaves it unchanged,
from that of moving the mark on the enlarged diagram.

\begin{definition}[Admissible potential]
A potential assigns a real number \(E_\lambda(X)\) to every node.
It is \emph{admissible} if its mean does not increase
in any block, for any input amplitudes. At a crossing ordered
as in \eqref{eq:rotation}, this is equivalent to
\begin{equation}\label{eq:localdual}
 \operatorname{diag}\bigl(E_\lambda(X),E_\lambda(Y)\bigr)
 \succeq S_\delta^{\T}
 \operatorname{diag}\bigl(E_{\lambda+Y}(X),E_{\lambda+X}(Y)\bigr)
 S_\delta .
\end{equation}
For a single path adding \(X\) and then \(Y\), the condition is
\(E_\lambda(X)\ge E_{\lambda+X}(Y)\).
\end{definition}

Evaluating the two quadratic forms in \eqref{eq:localdual} on
the input amplitudes gives the block's contributions to the mean potential before and after the
query. Summing over all blocks, including single paths, gives each
node potential the coefficient \(w_\lambda(X)\) on each layer by \eqref{eq:balance}.
Thus the mean potential cannot increase from one layer to the next.
Starting from \eqref{eq:start}, we obtain
\begin{equation}\label{eq:meandrop}
 \sum_{|\lambda|=d-1+N}\sum_X w_\lambda(X)E_\lambda(X)
 \le E_{(1^{d-1})}((d,1)).
\end{equation}

\subsection{Bounding the gain from interference}\label{sec:gain}

At a crossing, \(h(Y)^3-h(X)^3=\delta\). The net transfer
\(\Delta w\) from \(X\) to \(Y\) in \eqref{eq:gram} changes this block's contribution
to the mean height by \((h(Y)-h(X))\Delta w\).
To reach the common total diagram \(\lambda+X+Y\), the input marked
\(X\) acquires \(Y\), and the input marked \(Y\) acquires \(X\). We bound the
gain by assigning a coefficient to each input weight according
to the box it acquires. We claim that
\begin{equation}\label{eq:lossbalance}
{
 \bigl(h(Y)-h(X)\bigr)\Delta w
 \le \frac{h(X)^2}{h(Y)^4}\norm{\alpha_\lambda^{\rm in}(X,Y)}^2
    +\frac{1}{h(X)^2}\norm{\alpha_\lambda^{\rm in}(Y,X)}^2 .}
\end{equation}
To prove this, expand \(\norm{\alpha_\lambda^{\rm out}(Y,X)}^2\)
using the second row of \eqref{eq:rotation}, subtract the input
weight at \(Y\) and apply Cauchy--Schwarz to the cross term. This gives
{
\[
\begin{aligned}
 \delta\Delta w
 &\le \frac{\norm{\alpha_\lambda^{\rm in}(X,Y)}^2-
               \norm{\alpha_\lambda^{\rm in}(Y,X)}^2}{\delta}
 +2\sqrt{1-\delta^{-2}}\,
     \norm{\alpha_\lambda^{\rm in}(X,Y)}
     \norm{\alpha_\lambda^{\rm in}(Y,X)}\\
 &\le 2\left(\frac{h(X)}{h(Y)}\right)^3\norm{\alpha_\lambda^{\rm in}(X,Y)}^2
 +2\norm{\alpha_\lambda^{\rm in}(X,Y)}
     \norm{\alpha_\lambda^{\rm in}(Y,X)} .
\end{aligned}
\]}
The second inequality uses \(1/\delta\le2(h(X)/h(Y))^3\).
Indeed, \(h(Y)^3=h(X)^3+\delta\le2\delta h(X)^3\) since both
\(h(X)^3\) and \(\delta\) are at least one.
To prove \eqref{eq:lossbalance}, it suffices to show that its
right side, multiplied by
\(\delta/(h(Y)-h(X))=h(X)^2+h(X)h(Y)+h(Y)^2\),
dominates the last bound. After we subtract the first term of
that bound, the coefficients of the two squared norms are
{
\[
 \frac{h(X)^2}{h(Y)^4}\bigl(h(X)^2-h(X)h(Y)+h(Y)^2\bigr),
 \qquad
 \frac{h(X)^2+h(X)h(Y)+h(Y)^2}{h(X)^2}.
\]}
Both are positive and their product is
\(1+(h(X)/h(Y))^2+(h(X)/h(Y))^4\ge1\).
The arithmetic--geometric mean inequality thus bounds the remaining
cross term, proving \eqref{eq:lossbalance}.

On a single path in one row, the mark moves from \(X\)
to its right neighbor \(Y\) with the full input weight
\(\Delta w=\norm{\alpha_\lambda^{\rm in}(X,Y)}^2\).
Since \(h(Y)^3=h(X)^3+1\le2h(X)^3\), the gain per unit weight satisfies
\[
 h(Y)-h(X)
 =\frac{1}{h(Y)^2+h(X)h(Y)+h(X)^2}
 \le\frac{1}{2h(X)h(Y)}
 \le\frac{h(X)^2}{h(Y)^4}.
\]
This gives \eqref{eq:lossbalance} with only the first input present.

\subsection{A potential from column lengths}\label{sec:columns}

Each input in \eqref{eq:lossbalance} has coefficient
\(h(X)^2/h(Z)^4\), where \(X\) is the box of smaller height and \(Z\) is
the box added to that input's total diagram. How can we make this addition
lower the potential enough to offset the gain?

\paragraph{Attenuating the increments.}
We write the height as a sum and multiply each increment
by a positive \emph{attenuation factor} \(a_s\) that depends on
the total diagram. Here \(s\) ranges over positive integers.
\begin{equation}\label{eq:columnpotential}
{
 h(X)=\sum_{s=1}^{h(X)^3}\bigl(\sqrt[3]s-\sqrt[3]{s-1}\bigr),
 \qquad
 E_\lambda(X)=\sum_{s=1}^{h(X)^3}
 \bigl(\sqrt[3]s-\sqrt[3]{s-1}\bigr)\,a_s(\lambda+X).}
\end{equation}
We require \(a_s\) to be nonincreasing both in \(s\) and under
addition of boxes. At a crossing, first extend both input total
diagrams to \(\lambda+X+Y\), keeping the marks fixed. When weight then moves
between the marks, conservation of weight cancels the first \(h(X)^3\)
terms shared by both sums (Fig.~\ref{fig:increments}). Only the extra terms
for \(Y\) can produce a gain, and their attenuation factors are at
most \(a_{h(X)^3}(\lambda+X+Y)\). By \eqref{eq:lossbalance}, it
therefore suffices for the shared terms to lose at least
{
\[
 a_{h(X)^3}(\lambda+X+Y)\,\frac{h(X)^2}{h(Z)^4}
\]}
per unit of input weight when \(Z\) is added.

\begin{localfigure}
\centering
\begin{tikzpicture}[font=\small,text=ink,yscale=.92]
\path[use as bounding box] (0,-4.08) rectangle (16.25,.44);
\foreach \xx/\yy/\mr/\mc/\le/\clr/\formula in {
 .62/-.32/4/2/X/sea/{E_{\lambda+Y}(X)},
 .62/-2.47/1/3/Y/copper/{E_{\lambda+X}(Y)}}{
 \begin{scope}[shift={(\xx,\yy)},x=.355cm,y=-.355cm]
 \foreach \rr/\nn in {1/3,2/2,3/2,4/2,5/1}{
  \foreach \k in {1,...,\nn}{\draw[box] (\k-1,\rr-1) rectangle ++(1,1);}
 }
 \markedcell{mark=\clr,fill=\clr!10,font=\scriptsize}{(\mc-1,\mr-1)}{1}{\(\le\)}
 \end{scope}
 \node at (3.47,\yy-.885){\(\formula\)};
 \foreach \k in {1,2,3}{
  \draw[draw=sea!83,fill=sea!9,rounded corners=1.4pt] (3.58+1.48*\k,\yy-1.325) rectangle ++(1.38,.88)
    node[midway,sea]{\(\k\)};
 }
}
\foreach \k in {4,...,7}{
 \draw[draw=copper,fill=copper!10,rounded corners=1.4pt] (3.58+1.48*\k,-3.795) rectangle ++(1.38,.88)
    node[midway,copper]{\(\k\)};
}
\foreach \k in {1,...,3}
 \draw[sea!65,dashed] (4.27+1.48*\k,-1.69)--(4.27+1.48*\k,-2.87);
\node[lbl,sea] at (7.23,.05) {Shared terms};
\node[lbl,copper] at (12.41,-2.47){Additional terms for \(Y\)};
\node[copper] at (12.41,-1.21){\(h(X)^3=3,\qquad h(Y)^3=7\)};

\end{tikzpicture}
\caption{At \(d=5\), take \(\lambda=(2,2,2,1,1)\),
\(X=(4,2)\) and \(Y=(1,3)\). Both outputs have the same total
diagram \(\lambda+X+Y=(3,2,2,2,1)\).
The numbers index the terms of the two output potentials in
\eqref{eq:columnpotential}.
Both sums contain the same first three terms, so only terms 4 through 7
contribute to the change when weight moves between the marks.
}
\label{fig:increments}
\end{localfigure}

To distribute \(h(X)^2\) over the shared terms, we use
{
\[
 s^{2/3}-(s-1)^{2/3}
 \le 2\sqrt[3]s\bigl(\sqrt[3]s-\sqrt[3]{s-1}\bigr).
\]}
The left side telescopes to \(h(X)^2\) when summed from \(s=1\)
to \(h(X)^3\). This suggests decreasing each \(a_s\) by about
\(2\sqrt[3]s/h(Z)^4\) times its value after adding \(Z\).

\paragraph{One contribution per column.}
Adding \(Z=(j,k)\) extends only column \(k\), from length
\(j-1\) to \(j\). We therefore write \(\ln a_s\) as a sum over
columns. Treating the length as continuous for a moment gives
{
\[
 \frac{2\sqrt[3]s}{h(Z)^4}
 =\frac{2\sqrt[3]s}{(d+k-j)^{4/3}}
 =6\,\frac{\partial}{\partial j}\frac{\sqrt[3]s}{\sqrt[3]{d+k-j}}.
\]}
We thus take the increase in the last fraction from length
zero to \(j\). Only \(s\le h(X)^3\le d+k-j\) is needed for the
shared terms. For larger \(s\) we keep the contribution at its
value for \(s=d+k-j\), so even a full column contributes at
most one. This gives
{
\[
 g_{k,s}(j)=
 \min\left\{\sqrt[3]s
 \left(\frac1{\sqrt[3]{d+k-j}}-\frac1{\sqrt[3]{d+k}}\right),
 \ 1-\sqrt[3]{1-\frac{j}{d+k}}\right\},
 \qquad 0\le j\le d .
\]}
Both arguments are nondecreasing in \(j\) and \(s\), and an
empty column contributes zero.

For any total diagram \(\nu\) with at most \(d\) rows,
normalize the attenuation factors at the initial full column,
{
\[
 a_s(\nu)=\exp\!\left[6\left(g_{1,s}(d)-
 \sum_{k=1}^{\nu_1}g_{k,s}\bigl((\nu^\T)_k\bigr)\right)\right],
 \qquad a_s((1^d))=1 .
\]}
Every reachable total diagram retains the full first column, whose
contribution cancels the normalization term \(g_{1,s}(d)\).

\paragraph{Why a cube root?}
For a square-root height we could bound the cross term with
coefficients \(\sqrt{d+\cont(X)}/(d+\cont(Z))\) for \(Z=X,Y\).
Their geometric mean \(1/\sqrt{d+\cont(Y)}\) bounds the difference
of the two square roots divided by \(\delta\). The common numerator
is the sum of the shared increments. To distribute the required loss
over these increments using \(e^t-1\ge t\), we would decrease the
exponent by \(1/(d+k-j)\) per added box, or
\(\sum_{j=1}^d 1/(d+2-j)=\Theta(\ln d)\) for the
second column alone. With the cube root, the decrease for that column
is at most six since \(g_{2,s}(d)\le1\).

\begin{lemma}[Column potential]\label{lem:potential}
With these attenuation factors, the potential in
\eqref{eq:columnpotential} is admissible,
has initial value one and satisfies
\begin{equation}\label{eq:potentialrange}
 E_\lambda(X)\ge e^{-6c/d}h(X)\qquad (|\lambda|=d-1+c,\ c\ge0).
\end{equation}
\end{lemma}

\paragraph{The lower bound.}
Before proving the lemma, we combine \eqref{eq:meandrop} and
\eqref{eq:potentialrange} to bound the final mean height by \(e^{6N/d}\).
By \eqref{eq:weightedcs} and \eqref{eq:targetmoment}, every flow
therefore has score at most \(d^{-1/3}e^{6N/d}\). Theorem~\ref{thm:flow}
gives
\begin{equation}\label{eq:fidelitybound}
 F_{d,N}\le d^{-1/3}e^{6N/d},\qquad
 F_{d,N}\ge f>0\ \Longrightarrow\
 N\ge \frac{d}{18}\ln(df^3).
\end{equation}
Taking the least such \(N\) gives the lower bound on \(T_d(f)\) in \eqref{eq:threshold}.
For fixed \(f>0\) the last bound has leading term \(d\ln d/18\).
Together with Section~\ref{sec:upper} this proves Theorem~\ref{thm:main}
once we establish the lemma.

\begin{proof}[{Proof of Lemma~\ref{lem:potential}}]
At the initial node \eqref{eq:columnpotential} has one term,
with \(a_1((1^d))=1\). To prove \eqref{eq:potentialrange} for
every node, use
\(g_{1,s}(d)=1-1/\sqrt[3]{d+1}\) for every \(s\ge1\).
In particular the normalization is independent of \(s\), so \(a_s\)
is nonincreasing both in \(s\) and under addition of boxes.
For every column,
{
\[
 g_{k,s}(j)\le 1-\sqrt[3]{1-\frac{j}{d+1}}
 \le \frac jd\left(1-\frac1{\sqrt[3]{d+1}}\right).
\]}
The last bound is the chord joining the endpoints of a convex
function on \([0,d]\). On layer \(c\), the column lengths of
\(\lambda+X\) sum to \(d+c\). Hence
{
\[
 a_s(\lambda+X)\ge
 \exp\!\left[-6\left(1-\frac1{\sqrt[3]{d+1}}\right)\frac cd\right]
 \ge e^{-6c/d}.
\]}
Summing the increments gives \eqref{eq:potentialrange}.

To check admissibility, consider a crossing or a single
path within one row, with \(h(X)<h(Y)\). First replace the total
diagram in each attenuation factor by \(\lambda+X+Y\), keeping
the summation limit fixed. On a single path \(X\) is no longer
removable, so this gives only an intermediate sum. When we then
move weight between the marks, the first \(h(X)^3\) terms cancel
by conservation of weight (Fig.~\ref{fig:increments}). The change
in the block's contribution to the mean potential in this second
step satisfies
{
\[
\begin{aligned}
 &\Delta w\sum_{s=h(X)^3+1}^{h(Y)^3}
   \bigl(\sqrt[3]s-\sqrt[3]{s-1}\bigr)a_s(\lambda+X+Y)\\
 &\qquad\le a_{h(X)^3}(\lambda+X+Y)\,
              \bigl(h(Y)-h(X)\bigr)\max\{\Delta w,0\}.
\end{aligned}
\]}
Here we used monotonicity in \(s\). To bound the loss in
the first step, let \(Z=(j,k)\) be the box added to the input's
total diagram to obtain \(\lambda+X+Y\). Thus \(Z=Y\) for the input
\(\lambda+X\) and \(Z=X\) for the input \(\lambda+Y\). Only the first
input occurs on a single path in one row. Since \(h(X)<h(Y)\),
the first \(h(X)^3\) terms satisfy
\[
 1\le s\le h(X)^3\le h(Z)^3=d+k-j.
\]
Thus both \(g_{k,s}(j-1)\) and \(g_{k,s}(j)\) take the first
branch of the minimum. Subtracting cancels the common term
\(1/\sqrt[3]{d+k}\), giving
{
\[
 g_{k,s}(j)-g_{k,s}(j-1)
 =\sqrt[3]s\left(
 \frac1{\sqrt[3]{d+k-j}}-\frac1{\sqrt[3]{d+k-j+1}}\right)
 \ge\frac{\sqrt[3]s}{3\bigl(h(Z)^3+1\bigr)h(Z)} .
\]}
This also holds for a new column, where \(j=1\) and \(g_{k,s}(0)=0\).
The inequality follows from \(1-\sqrt[3]{1-u}\ge u/3\) at
\(u=1/(h(Z)^3+1)\). Only column \(k\) changes. For the input
marked \(X\), the added box is \(Z=Y\), so
{
\[
 \frac{a_s(\lambda+X)}{a_s(\lambda+X+Y)}-1
 =\exp\!\bigl(6[g_{k,s}(j)-g_{k,s}(j-1)]\bigr)-1
 \ge \frac{2\sqrt[3]s}{\bigl(h(Z)^3+1\bigr)h(Z)} .
\]}
The last step uses \(e^u\ge1+u\). At a crossing, the other
input acquires \(Z=X\), giving the same bound with numerator
\(a_s(\lambda+Y)\).

For these first \(h(X)^3\) terms the output attenuation factor is at least
\(a_{h(X)^3}(\lambda+X+Y)\). All later terms have nonnegative
loss. After dividing by this common lower bound, the loss per unit
weight is therefore at least
{
\[
 \frac{\sum_{s=1}^{h(X)^3}2\sqrt[3]s\bigl(\sqrt[3]s-\sqrt[3]{s-1}\bigr)}
       {\bigl(h(Z)^3+1\bigr)h(Z)}
 =\frac{h(X)^2+
       \sum_{s=1}^{h(X)^3}\bigl(\sqrt[3]s-\sqrt[3]{s-1}\bigr)^2}
       {\bigl(h(Z)^3+1\bigr)h(Z)}
 \ge \frac{h(X)^2+1}{\bigl(h(Z)^3+1\bigr)h(Z)}
 \ge \frac{h(X)^2}{h(Z)^4}.
\]}
The differences of squares telescope. The first squared increment
contributes the extra \(1\) in the numerator, compensating for
the \(+1\) in the denominator of the finite difference bound
since \(h(X)^2\le h(Z)^3\).
Multiplying each bound by the corresponding input weight and summing
gives the right-hand side of \eqref{eq:lossbalance}.
On a single path within one row, only the first term is present.
Restoring the common factor shows that the loss offsets any gain. On a
single path within one column the mark moves down, so the sum
loses one term and no remaining attenuation factor increases. This proves admissibility in every block.
\end{proof}

\section{Duality at a fixed query budget}\label{sec:dual}

\subsection{Optimizing the potential}

Theorem~\ref{thm:main} determines the asymptotic query complexity,
but the fidelity bound \eqref{eq:fidelitybound} can be loose at a
fixed budget. At zero queries it gives \(d^{-1/3}\), whereas the sole
occupied node gives \(F_{d,0}=1/d^2\) by \eqref{eq:score}.
The bound \eqref{eq:meandrop} holds for every admissible potential.
Can we recover the optimal fidelity by optimizing over all such
potentials?

\begin{theorem}[Dual formula]\label{thm:dual}
For integers \(d\ge2\) and \(N\ge0\), the optimal Choi fidelity is
\[
 F_{d,N}=\inf_E E_{(1^{d-1})}\bigl((d,1)\bigr).
\]
The infimum runs over all admissible potentials on layers \(0,\ldots,N\)
that are positive on layer \(N\) and satisfy
\begin{equation}\label{eq:dualterminal}
 \sum_{X:\,\lambda\to\lambda+X}
 \frac{p_\lambda(X)}{E_\lambda(X)}\le1
 \qquad\bigl(|\lambda|=d-1+N\bigr).
\end{equation}
Restricting \(E\) to rational values leaves the infimum unchanged.
\end{theorem}

\begin{proof}
\emph{The primal program.}
We use one real \(2\times2\)
matrix \(G\succeq0\) per crossing. By
\eqref{eq:gram}, the four weights are linear functions of
the entries of \(G\). On a single path one nonnegative weight
serves as both input and output.
For every terminal left diagram \(\lambda\), introduce a real
positive semidefinite matrix \(\Gamma_\lambda\) indexed by its marks,
with diagonal entries \(p_\lambda(X)w_\lambda(X)\).

The \emph{balance equations} set outgoing weight minus incoming
weight to one at the initial node and zero elsewhere. At a terminal
node \((\lambda,X)\), use \((\Gamma_\lambda)_{XX}/p_\lambda(X)\)
as the outgoing weight. This implements \eqref{eq:start} and
\eqref{eq:balance}, even when \(N=0\). All coefficients are rational
by \eqref{eq:branch} and \eqref{eq:gram}.

We maximize the sum of all entries of all \(\Gamma_\lambda\).
For fixed weights each entry is at most the geometric mean of its
two corresponding diagonal entries. The outer product of the vector
\(\bigl(\sqrt{p_\lambda(X)w_\lambda(X)}\bigr)_X\) with itself
attains every bound at once, giving \eqref{eq:score}.
Since the primal semidefinite program has rational data and
attains its optimum, \(F_{d,N}\) is a real algebraic
number~\cite{jpt}.

\emph{The dual program.}
Multiply the balance equations by the node values \(E_\lambda(X)\)
and sum. The right-hand side is the initial value, which the dual
minimizes. The dual requires the weighted left-hand side to dominate
the objective under the local positivity constraints alone. Without the
balance equations, the blocks and terminal matrices are independent.
By linearity, we can test each in isolation with all the others set to
zero. A block contributes nothing to the objective, so its drop in
weighted potential must be nonnegative. Since every \(G\succeq0\) is
realizable by scalar amplitudes, as shown after \eqref{eq:gram-pair},
this is precisely admissibility.

Only the diagonal of \(\Gamma_\lambda\) enters the balance equations.
Maximizing the objective at fixed diagonal as above gives the dual constraint
\[
 \left(\sum_X\sqrt{p_\lambda(X)w_\lambda(X)}\right)^2
 \le \sum_X E_\lambda(X)w_\lambda(X)
 \qquad\text{for all }w_\lambda(X)\ge0.
\]
The weights are arbitrary because we test every \(\Gamma_\lambda\succeq0\)
without imposing flow balance. Concentrating the weight on a single mark
gives \(E_\lambda(X)\ge p_\lambda(X)>0\), so we may substitute
\(w_\lambda(X)=p_\lambda(X)/E_\lambda(X)^2\) to obtain
\eqref{eq:dualterminal}. Conversely, for positive terminal values,
\eqref{eq:dualterminal} bounds the second factor in \eqref{eq:weightedcs}
by one when \(E_\lambda(X)\) replaces \(h(X)\). We then sum over \(\lambda\)
and apply \eqref{eq:meandrop} to bound the score by the initial potential.

\emph{Strong duality and rational values.}
Set the potential to \(2(N+1-c)\) on layer \(c\). Each block
contributes twice its input weight to the drop in mean potential.
This is positive for every nonzero block variable since zero inputs
force zero outputs and hence \(G=0\) at a crossing. On layer \(N\)
the sum in \eqref{eq:dualterminal} is \(1/2\), so by the same
Cauchy--Schwarz bound each nonzero \(\Gamma_\lambda\succeq0\) contributes
at most \(\sum_X w_\lambda(X)\) to the objective, strictly below its
dual contribution \(2\sum_X w_\lambda(X)\).
Thus the dual is strictly feasible. Since the primal is feasible
and bounded by one (Theorem~\ref{thm:flow}), Slater's theorem~\cite{watrous}
equates the primal maximum with the dual infimum.

For \(f>F_{d,N}\), choose a dual feasible potential with initial
value below \(f\). Mixing in a sufficiently small positive fraction
of the strictly feasible potential makes all constraints strict
while keeping the initial value below \(f\). Both properties persist
under sufficiently close rational approximation.
\end{proof}

Thus for \(0<f\le1\), \(T_d(f)>N\) if and only if some rational
potential satisfying the dual constraints has initial value below \(f\).

The column potential of Lemma~\ref{lem:potential}, multiplied by
\(d^{-1/3}e^{6N/d}\), is a dual feasible point by
\eqref{eq:targetmoment} and \eqref{eq:potentialrange}. Its initial
value recovers the fidelity bound in \eqref{eq:fidelitybound}.

R.~Chen et al.~\cite[Supplemental Material, Appendix~B.7]{reset}
optimize the fidelity of inversion using a positive semidefinite
matrix with prescribed diagonal for each terminal diagram.
They certify upper bounds on fidelity with edge potentials satisfying
analogues of \eqref{eq:localdual} and \eqref{eq:dualterminal}.
They keep the square roots of the target probabilities in the objective.
We absorb these factors into the corresponding
rows and columns to obtain \(\Gamma_\lambda\), a terminal
matrix with diagonal entries \(p_\lambda(X)w_\lambda(X)\).
The objective then sums all entries of the terminal matrices, and
the program has rational data.

\subsection{Integer certificates for exact transposition}

For general circuits, \(F_{d,N}=1\) is equivalent to \(T_d\le N\).
A clean circuit with exactly \(N\) queries requires a flow ending
entirely on the rectangle in Corollary~\ref{cor:clean}(b).
In both cases \eqref{eq:end} fixes the conditional mark distribution
on each occupied terminal left diagram. Comparing the initial potential
with its mean under each allowed \(p_\lambda\) avoids the reciprocals in
\eqref{eq:dualterminal} and allows integer potentials of either sign.
We call an admissible potential that rules out \(N\) queries for
general or clean circuits a \emph{certificate}.

\begin{corollary}[Flow or certificate]\label{cor:certificate}
For integers \(d\ge2\) and \(N\ge0\), consider integer-valued
admissible potentials on layers \(0,\ldots,N\).

(a) \(T_d>N\) if and only if some such potential satisfies
\begin{equation}\label{eq:dual}
 E_{(1^{d-1})}((d,1))<
 \min_{|\lambda|=d-1+N}
 \sum_{X:\,\lambda\to\lambda+X}p_\lambda(X)E_\lambda(X).
\end{equation}

(b) If \(N=(b-1)d+1\) for an integer \(b\ge1\), then
\(T_d^{\cl}>N\) if and only if some such potential satisfies
\begin{equation}\label{eq:cleancertificate}
 E_{(1^{d-1})}((d,1))< E_{(b^d)}((1,b+1)).
\end{equation}
\end{corollary}

\begin{proof}
(a) For a flow satisfying \eqref{eq:end}, the final mean potential
is a convex combination of the means on the right of \eqref{eq:dual},
with coefficients \(\sum_X w_\lambda(X)\). It cannot
exceed the initial value by \eqref{eq:meandrop}, so \eqref{eq:dual} is impossible.

If no such flow exists, then \(F_{d,N}<1\) by
Theorem~\ref{thm:flow} and Corollary~\ref{cor:exact}(a).
Theorem~\ref{thm:dual} gives a rational potential with initial value
below one. On every terminal left diagram its arithmetic mean under
\(p_\lambda\) is at least its harmonic mean, which is at least
one by \eqref{eq:dualterminal}. Clearing denominators preserves
admissibility and the strict comparison \eqref{eq:dual}.

(b) By Corollary~\ref{cor:clean}(b), a clean circuit with exactly
\(N\) queries exists if and only if a flow puts unit
weight on the rectangle \((b^d)\), whose only possible mark is \((1,b+1)\).
Such a flow rules out \eqref{eq:cleancertificate} by \eqref{eq:meandrop}.

Conversely, maximize the weight at this node, replacing the
terminal matrices by nonnegative terminal weights in the balance
equations. In the dual program the terminal values must now be at
least one at this node and at least zero elsewhere.
The proof of Theorem~\ref{thm:dual} applies with the same
strictly feasible potential. Thus the maximum is attained
and must be below one if no such flow exists. We can then choose
a rational dual solution with initial value below one. Clearing denominators gives \eqref{eq:cleancertificate}.

It remains to exclude shorter clean circuits. Since every
clean query count is \(1\bmod d\), a shorter clean
circuit would need a multiple of \(d\) extra queries to reach \(N\).
To add \(d\) queries, prepare the totally antisymmetric state of \(d\)
qudits, query \(U\) on each in turn and undo the preparation. The
queries multiply this state by \(\det U=1\), so excluding a clean
circuit with exactly \(N\) queries proves \(T_d^{\cl}>N\).
\end{proof}

\paragraph{Local tests.}
At a crossing, subtract the right-hand side of \eqref{eq:localdual}
from the left and multiply by \(\delta^2\). The resulting matrix
is positive semidefinite exactly when both diagonal entries and
the determinant are nonnegative. For integer potentials all three
tests use only integers because squaring the off-diagonal entry
in the determinant eliminates the radical \(\sqrt{\delta^2-1}\).

\paragraph{Omitting nodes of zero weight.}
We omit a node only when its weight vanishes in every flow
under consideration.
The initial total diagram \((1^d)\) has \(d\) rows and queries only
add boxes. Thus a left diagram with fewer than \(d-1\) rows
has zero weight. With exactly \(d-1\) rows, only the mark \((d,1)\)
can give a total diagram with \(d\) rows. At a crossing with
\(X=(d,1)\), the input marked \(Y\) has zero weight, so we need only check that
the first diagonal entry of the scaled difference is nonnegative.
Summing these restricted inequalities still gives \eqref{eq:meandrop}.
We also call the retained values a certificate if they rule out \(N\)
queries. They need not extend to an admissible potential on the full graph.

For a fidelity bound, omit the zero terms before applying Cauchy--Schwarz.
Thus \eqref{eq:dualterminal} sums over the remaining marks with
the original branching probabilities \(p_\lambda\).
At \(N=0\) the infimum \(1/d^2\) is unattained on the full graph
because the other mark on the initial left diagram contributes a positive
term to \eqref{eq:dualterminal}. Once we omit this zero-weight mark,
the initial potential can equal \(1/d^2\).

For exact transposition, \eqref{eq:end} requires the marks on each
occupied terminal left diagram to occur with probabilities
\(p_\lambda(X)\mathrel{>}0\).
We may therefore omit a terminal diagram from \eqref{eq:dual}
if even one of its marks must have zero weight.
If no terminal diagram remains, \eqref{eq:end} already
contradicts unit total weight.

\paragraph{Restricting the left diagrams.}
A flow ending on \((b^d)\) can never use a left diagram with more
than \(b\) columns, since boxes are only added. Single paths leaving
this region carry zero weight. At a crossing where adding the upper
box \(Y\) would open column \(b+1\), the output marked \(X\) must
vanish. The first row of \(S_\delta\) in \eqref{eq:rotation} then
forces the input amplitude at \(Y\) to be \(\sqrt{\delta^2-1}\)
times that at \(X\). Thus the two input weights are in the ratio
\(1:(\delta^2-1)\) whenever the block carries weight. All of it
leaves at \(Y\), so the only test needed at this crossing is
\[
 E_\lambda(X)+(\delta^2-1)E_\lambda(Y)
 \ge \delta^2 E_{\lambda+X}(Y).
\]
If either input is unavailable, both must vanish. This restriction
on the number of columns applies only to left diagrams. The mark
of the terminal rectangle itself lies in column \(b+1\).

\paragraph{The qubit case.}
For \(d=2\), we can check both a flow and a certificate by
hand. We order the marks by row, lower first.

\emph{Four queries suffice, and five suffice for a clean circuit.}
Only the input marked \(X\) is occupied at the first crossing. Applying
\(S_2\) gives
weights \(3/4\) and \(1/4\) on the lower mark of \((2,0)\) and
the upper mark of \((1,1)\), respectively. Moving each mark
one step right at the second query brings both to the left diagram
\(\lambda=(2,1)\).
Choose equal input phases for their crossing at the third query.
\[
 S_2\begin{pmatrix}\sqrt3/2\\1/2\end{pmatrix}
 =\begin{pmatrix}1/2\\\sqrt3/2\end{pmatrix}.
\]
At the fourth query both marks move one step to the right.
The two left diagrams \((3,1)\) and \((2,2)\) become the same
diagram \((3,2)\), with distinct marks \((2,3)\) and \((1,4)\) of
weights \(1/4\) and \(3/4\), respectively. By \eqref{eq:branch},
\((1/4,3/4)=p_{(3,2)}\). This satisfies
\eqref{eq:end}. To reset the ancillas, use a fifth query with
equal input phases.
\[
 S_2\begin{pmatrix}1/2\\\sqrt3/2\end{pmatrix}
 =\begin{pmatrix}0\\1\end{pmatrix}.
\]
All the weight ends on the rectangle \((3,3)\), giving a clean
circuit by Corollary~\ref{cor:clean}(b).

\emph{Three queries do not suffice.} The ten integers below
certify this bound. For each left diagram \(\lambda\), we list
\(E_j=E_\lambda((j,\lambda_j+1))\) for the lower row \(j=2\) first
and the upper row \(j=1\) second. A dash indicates an absent mark or one
whose weight must vanish.
\[
\begin{array}{c|c|cc|cc|ccc}
 c & 0 & 1 & 1 & 2 & 2 & 3 & 3 & 3\\
 \lambda &(1,0)&(2,0)&(1,1)&(3,0)&(2,1)&(4,0)&(3,1)&(2,2)\\ \hline
 E_2 &0&-1&\text{--}&-2&-1&-3&-3&\text{--}\\
 E_1 &\text{--}&\text{--}&3&\text{--}&3&\text{--}&2&1
\end{array}
\]
At \((1,0),(2,0),(3,0)\) only the input marked \(X\) can carry weight.
For \(\delta=2,3,4\) the first diagonal entries of the scaled
differences in \eqref{eq:localdual} are respectively \(0,4,11\).
The remaining crossing starts at \((2,1)\) with
\(\delta=2\). The outputs marked \(X\) and \(Y\) have left diagrams
\((3,1)\) and \((2,2)\) and potentials \(-3\) and \(1\), respectively.
Substituting these and the input potentials \(-1,3\) gives diagonal
entries \(4,12\) and determinant \(4\cdot12-3(-3-1)^2=0\).

The five single paths from \((2,0),(1,1),(1,1),(3,0),(2,1)\)
give \(-1\ge-1,\ 3\ge3,\ 3\ge-1,\ {-2}\ge-3,\ 3\ge2\), respectively.

The terminal means for \((3,1)\) and \((2,2)\) are
\((-3)/3+2\cdot2/3=1/3\) and \(1\). Both exceed the initial
value zero, and \eqref{eq:end} forces \((4,0)\) to have weight zero.
Thus \(T_2=4\), recovering the known qubit result~\cite{oym,ysm}.
Since Corollary~\ref{cor:clean}(b) requires an odd query count,
we also have \(T_2^{\cl}=5\).

\section{Exact query counts in small dimensions}\label{sec:finite}

Table~\ref{tab:small} gives the minimum query counts for exact
transposition in dimensions two through eleven. For a qutrit,
six queries do not suffice, settling the question left open by
the numerical results of Grinko et al.~\cite{gymo}. Seven queries
suffice if we may discard the environment~\cite{qutrit},
but a clean implementation requires ten.

For clean circuits, four sweeps attain the minimum
\(T_d^{\cl}=3d+1\) for every \(3\le d\le18\).
At \(d=19\) a certificate rules out \(3d+1=58\) queries.
Five sweeps attain the next allowed count,
\(T_{19}^{\cl}=4\cdot19+1=77\).

\begin{localtable}
\centering
\renewcommand{\arraystretch}{1.15}
\begin{tabular}{@{}lrrrrrrrrrr@{}}
\hline
\(d\)                    & 2 & 3 & 4 & 5 & 6 & 7 & 8 & 9 & 10 & 11\\ \hline
Odake et al.~\cite{oym}  & 4 & 6 & 7 & 8 & 9 & 10 & 11 & 12 & 13 & 14\\
\(T_d\)                  & 4 & 7 & 9 & 11 & 14 & 16 & 19 & 21 & 24 & 26\\
\(T_d^{\cl}\)            & 5 & 10 & 13 & 16 & 19 & 22 & 25 & 28 & 31 & 34\\
\eqref{eq:clean-upper}  & 7 & 10 & 13 & 16 & 31 & 36 & 41 & 46 & 51 & 56\\ \hline
\end{tabular}
\caption{Exact query counts for transposition. The first data row
gives the lower bound of Odake et al.\ on \(T_d\), and the last
evaluates the general bound \eqref{eq:clean-upper} before
the refinements for small dimensions.
}\label{tab:small}
\end{localtable}

\paragraph{How the counts are proved.}
For each minimum the supplementary files give a flow specified
by rational Gram matrices and rational single-path weights, together
with a certificate excluding a smaller query count.
All certificate tests below use the restrictions in Section~\ref{sec:dual},
with the original branching probabilities on retained marks.
For general circuits we rule out \(T_d-1\) queries using integer
potentials satisfying \eqref{eq:dual} for \(d=2,3\) and rational
potentials satisfying \eqref{eq:dualterminal} with initial value
below one for \(4\le d\le11\).
For clean circuits with \(2\le d\le19\), integer potentials satisfying
\eqref{eq:cleancertificate} rule out exactly \(T_d^{\cl}-d\)
queries, the preceding count congruent to one modulo \(d\).
The padding argument in Corollary~\ref{cor:certificate}(b) then excludes all smaller counts.
We verified all 28 pairs in exact arithmetic, ten for general circuits
and eighteen for clean circuits.

\paragraph{The qutrit.}
For the first two queries, the seven-query flow has the same path
weights as the ten-query clean flow in Fig.~\ref{fig:timeline}.
At query 3 the shorter flow uses
\(\cos\theta=3/(2\sqrt6)\) in place of \(1/(2\sqrt6)\) in
\eqref{eq:qutrit-phase}, reducing the downward output weight at
crossing \((2,3)\) from \(1/6\) to \(1/9\).
The supplement lists the flow in Fig.~\ref{fig:timeline} separately
because the ten-query flow paired with the clean certificate assigns
weights \((79,92,79)/250\) to the middle links instead of \(1/3\) each.

The seven-query flow satisfies \eqref{eq:end} on both terminal
left diagrams in Fig.~\ref{fig:endpoints}. A clean circuit with
seven queries would have to concentrate all the weight on the rectangle.

\begin{localfigure}
\centering
\begin{tikzpicture}[x=.46cm,y=.46cm,font=\small,text=ink,
    cell/.style={draw=ink!80,fill=ink!5,line width=.55pt},
    weight/.style={line width=.9pt,font=\footnotesize\bfseries}]
  \node[font=\small\bfseries] at (12,4.25) {An exact seven-query flow};
  \node[font=\small\bfseries] at (30,4.25) {Clean target (ruled out)};
  \draw[ink!25] (24.5,4.65)--(24.5,-1.55);
  \foreach \offset/\level/\wt in {0/0/1,5.6/1/2,11.2/2/5}{
    \begin{scope}[shift={(\offset,0)}]
      \foreach \row/\last in {0/1,1/2,2/3}
        \foreach \col in {0,...,\last}
          \draw[cell] (\col,\row) rectangle ++(1,1);
      \markedcell{mark=sea,weight}{({2+\level},\level)}{1}{\wt}
    \end{scope}
  }
  \foreach \offset/\wt/\tone in {18.25/10/sea,28/18/copper}{
    \begin{scope}[shift={(\offset,0)}]
      \foreach \row in {0,1,2}
        \foreach \col in {0,1,2}
          \draw[cell] (\col,\row) rectangle ++(1,1);
      \markedcell{mark=\tone,weight}{(3,2)}{1}{\wt}
    \end{scope}
  }
  \draw[sea!50] (0,-.45)--(16.2,-.45) (17.1,-.45)--(23.4,-.45);
  \draw[copper!55] (26.85,-.45)--(33.15,-.45);
  
  \node at (8.1,-1.24) {\(\lambda=(4,3,2)\quad\textcolor{sea}{8/18}\)};
  \node at (20.25,-1.24) {\((3,3,3)\quad\textcolor{sea}{10/18}\)};
  \node at (30,-1.24) {\((3,3,3)\quad\textcolor{copper}{18/18}\)};
  \node at (8.1,-3.06) {\(\textcolor{sea}{\dfrac{(1,2,5)/18}{8/18}}
    =\textcolor{sea}{\dfrac{(1,2,5)}{8}}\)};
  \node[lbl] at (8.1,-4.57) {Condition on \(\lambda=(4,3,2)\)};
\end{tikzpicture}
\caption{Terminal weights after seven queries for \(d=3\), in units of
\(1/18\) inside the dashed boxes. On the left, conditioning on
\((4,3,2)\) gives the branching probabilities in \eqref{eq:end},
listed from bottom to top. The rectangle has only one mark.
A certificate rules out the clean target on the right.
}
\label{fig:endpoints}
\end{localfigure}

To prove \(T_3\ge 7\) for general circuits and \(T_3^{\cl}\ge 10\)
for clean circuits, we use two integer certificates with 50 and 24
entries, respectively. Both start at zero. Since the total diagram retains its first full
column, a mark in the first row is unreachable on any left diagram
with fewer than three rows. By \eqref{eq:end}, only the five
three-row diagrams enter the minimum in \eqref{eq:dual} after
six queries. The first certificate has its smallest mean at \((4,2,2)\).
The marks in rows 1 and 2 have branching probabilities \(10/18\)
and \(8/18\) by \eqref{eq:branch}, and potentials \(6\) and \(-7\),
respectively. Thus the minimum is
\([10\cdot6+8(-7)]/18=2/9\). This exceeds the initial potential
of zero, so the certificate rules out exact transposition with six
queries. Together with the seven-query flow above, this proves \(T_3=7\).

The second certificate equals one at the unique mark on
\((3,3,3)\). Since this exceeds its initial value, seven queries
do not suffice for a clean circuit. Corollary~\ref{cor:certificate}(b)
also excludes every smaller count. The flow in Fig.~\ref{fig:timeline}
attains the next allowed count, so \(T_3^{\cl}=10\).

\section{Discussion}\label{sec:discussion}

In fixed causal order, transposition takes \(\Theta(d\log d)\) queries
(Theorem~\ref{thm:main}). The leading constants remain open.
For the two exact tasks our bounds give
{
\[
 \frac1{18}\le\liminf_{d\to\infty}\frac{T_d}{d\ln d}
 \le\limsup_{d\to\infty}\frac{T_d^{\cl}}{d\ln d}
 \le\frac2{\ln(3+2\sqrt2)} .
\]}
Do \(T_d/(d\ln d)\) and \(T_d^{\cl}/(d\ln d)\) both converge?
If so, do they have the same limit?

The largest \(f\) for which \(T_d(f)<T_d\) is \(F_{d,T_d-1}\).
How does the minimum loss in fidelity from saving one query, \(1-F_{d,T_d-1}\), scale with \(d\)?

The optimal clean flows supplied for \(7\le d\le18\)
(Section~\ref{sec:finite}) retain the two-column geometry but use
different transfers and nonuniform exit weights after sweep 1.
They need only four sweeps where \eqref{eq:clean-upper} uses six.
How much can we save for large \(d\) by optimizing the transfers,
or by allowing more than two unfinished columns?

How many elementary gates does the two-column construction need
between queries if we allow only \(\mathcal O(d)\) memory qubits?

Can processes of indefinite causal order, which attain higher fidelities
than fixed-order circuits for some small dimensions and budgets
\cite[Sec.~6.1]{qe}, also reduce the asymptotic query complexity of transposition?

Finally, consider repeated uses of the same gate.
For qutrits, three queries prepare a reusable catalyst
and four more suffice for each transposition, giving \(3+4m\)
queries for \(m\) uses
\cite[Theorem~1]{qutrit}. In general dimension, suppose the
circuit may consume a state prepared with any finite number of queries
before the input arrives. Exact transposition still requires at
least \(d+1\) further queries~\cite[Theorem~3]{qutrit}.
Can we prepare a catalyst once with finitely many queries
and then perform each exact transposition with only
\(\mathcal O(d)\) further queries while returning the catalyst
unchanged?

\section*{Acknowledgments}
This work was supported by the Quantum Science and Technology-National Science and Technology Major Project (Nos.~2025ZD0300600 and 2025ZD0300603). This work was also supported by the Fundamental Research Funds for the Central Universities (Grant No.~KG16-4773-01).
We thank Kun Wang and Jingbo Wang for their valuable suggestions.

\paragraph{Code and data.}
{The supplementary files contain the 28 pairs of flows
and certificates used in Section~\ref{sec:finite} and two independently
implemented programs that verify them in exact arithmetic.}
The flow shown in Fig.~\ref{fig:timeline} is supplied separately as a worked example.
A separate script solves the flow problem numerically and
compares the resulting fidelities with 63 entries for 35 distinct
pairs \((d,N)\) in Grinko et al.~\cite[Tables~1 and~2]{gymo},
distinguishing analytic values, numerical results and a heuristic
lower bound from semidefinite programming, and lower bounds from
nonlinear search.

\begin{samepage}
\paragraph{Use of AI tools.}
We used OpenAI Codex with 6.3 Astra to develop and compare proofs,
perform symbolic and numerical checks, and prepare figures.
We chose marked Young diagrams because the same local rules yield
an explicit circuit and a lower bound in fixed causal order.
Claude Opus 5.6 (Anthropic) generated the 28 pairs of flows and certificates
and helped develop one exact verifier and the numerical solver.
Both tools assisted with writing.
The author takes full responsibility for the manuscript.
\end{samepage}

\end{document}